\documentclass{aa}
\usepackage{graphicx}
\usepackage{txfonts}
\usepackage{xcolor}
\usepackage{booktabs}
\usepackage[normalem]{ulem}
\usepackage{xparse}
\usepackage{xcolor}
\usepackage[colorlinks=true,linkcolor=blue!50!black,citecolor=blue!50!black,urlcolor=blue!50!black]{hyperref}

\newcommand{\aph}{a_{\rm ph}}
\newcommand{\dBIC}{\Delta\mathrm{BIC}}
\newcommand{\Msun}{\mathrm{M}_\odot}
\newcommand{\Rsun}{\mathrm{R}_\odot}

\newcommand{\Porb}{P_{\rm orb}}
\newcommand{\ft}{f_{\rm t}}

\NewDocumentCommand{\add}{m g}{%
    \IfNoValueTF{#2} 
        {\textcolor{orange}{#1}} 
        {\textcolor{orange}{\sout{#1} #2}} 
} 

\NewDocumentCommand{\ok}{m g}{%
    \IfNoValueTF{#2} {#1} {#2} 
}

\NewDocumentCommand{\nok}{m g}{%
    \IfNoValueTF{#2} {#1} {\sout{#1} #2} 
}

\begin{document}

\title{Already eccentric on the asymptotic giant branch: Gaia DR4 orbits and convective photocentre motion of AGB stars}

\author{L. Decin\inst{1}\fnmsep\thanks{Corresponding author: \texttt{leen.decin@kuleuven.be}}\fnmsep\thanks{Shared first authorship.}
        \and J. De Ridder\inst{1}\fnmsep\protect\footnotemark[2]
        \and M. Esseldeurs\inst{1}
        \and K. Sivkova\inst{2,3}
        \and P. Kervella\inst{3,2}
        \and K. Dsilva\inst{4}
    	\and A. Jorissen\inst{4}}
\institute{Institute of Astronomy, KU Leuven, Celestijnenlaan 200D, 3001 Leuven, Belgium
           \and LIRA, Observatoire de Paris, Universit\'e PSL, Sorbonne Universit\'e, Universit\'e Paris Cit\'e, CY Cergy
           Paris Universit\'e, CNRS, 5 place Jules Janssen, 92195 Meudon, France
           \and French-Chilean Laboratory for Astronomy, IRL 3386, CNRS and U. de Chile, Casilla 36-D, Santiago, Chile
           \and Institut d'Astronomie et d'Astrophysique, Universit\'e Libre de Bruxelles (ULB), CP 226, Boulevard du
           Triomphe, 1050 Bruxelles, Belgium}

\date{Received ...; accepted ...}

\abstract
{For more than three decades, the orbits of post-AGB, barium (Ba), S and symbiotic binaries have posed a puzzle.
Tides and mass transfer on the asymptotic giant branch (AGB) should circularise them, and the few AGB binaries with known
orbits are indeed mostly nearly circular. Yet most descendants are eccentric, at periods of
$10^2$--$10^4$\,d. This has been taken to mean that the eccentricity is created only after the AGB.}
{We aim to test this view by determining, with Gaia DR4 epoch astrometry, whether eccentric binaries are indeed
absent on the AGB.}
{We modelled the DR4 astrometry of 635 AGB stars with orbital, variability-induced and convection-induced
photocentre motion, and added Hipparcos data to extend the accessible periods from $\sim$3300 to 20\,000\,d.}
{We obtained 18 orbits with periods of 834 to $\sim$$10^4$\,d. Eight of them are significantly eccentric, with
$e$ up to 0.76: the first sample of binaries still eccentric late on the AGB. The sample is bounded by
a constant periastron distance rather than by a circularisation envelope. In most single stars, we detect
convection-induced photocentre motion of typically 6\% of the stellar radius, with a correlation time mostly below
75\,d.}
{These AGB orbits already occupy the eccentricity--period ($e$--$\log_{10}\Porb$) region of their descendants: the question then shifts from
how eccentricity is created to under which conditions it survives the last thermal pulses. Orbital-evolution models show
that it survives for tidal efficiencies at the lower end of predictions for AGB stars, while the wind--companion interaction shrinks the orbits. Our long-period eccentric AGB systems ($\Porb\gtrsim3000$\,d)
can become Ba, CH and extrinsic S stars, mostly without a common envelope; the shortest shrink to
$\sim$1650\,d while staying eccentric. Eccentric descendants at shorter periods require further  shrinking by mass loss via
the outer Lagrange point during stable mass transfer. This direct route needs no common envelope or circumbinary-disc eccentricity pumping.}

\keywords{Astrometry -- binaries: general -- Stars: AGB and post-AGB -- Stars: variables: general --
          Methods: data analysis}

\titlerunning{Gaia DR4 orbits and convective photocentre motion of AGB stars}
\authorrunning{L. Decin et al.}

\maketitle

\section{Introduction}
\label{sec:intro}

Most stars with initial masses above $\sim$0.8\,$\Msun$ host at least one stellar or planetary companion
\citep{moe2017}, and most of these stars will evolve through the asymptotic giant branch (AGB) phase \citep{decin2020}.
During this phase the primary star reaches radii of several astronomical units and loses mass at rates up to
$10^{-4}\,\Msun\,\mathrm{yr}^{-1}$ \citep{decin2021}. A companion orbiting within a few tens of au shapes the stellar wind into spirals,
discs and bipolar structures \citep{decin2020}, and may accrete part of it. As a binary evolves up the AGB and beyond, its orbital elements are expected to change, be it
through tides, mass loss, mass transfer or the interaction with a circumbinary disc. 
The outcome of these processes is
imprinted in the orbits of the descendants: post-AGB binaries, barium (Ba), CH and extrinsic S stars, and symbiotic
systems \citep{jorissen2009,vanwinckel2025}. Since the orbits of these systems have been shaped not only by mass
transfer, but also by the exchange of angular momentum through tides and the wind, we refer to them as
post-interaction binaries. Comparing the orbital elements of binaries
at successive stages of this sequence, from red giants over AGB stars to their descendants, should therefore shed light
on the physical processes that acted during their evolution.

The eccentricity--period ($e$--$\log_{10}\Porb$) diagram of these post-interaction binaries has long posed a puzzle.
Standard binary-evolution theory predicts that an AGB star approaching its Roche lobe circularises the orbit through
tidal dissipation in its deep convective envelope. Once it fills its Roche lobe, mass transfer onto a less massive
companion is in most cases dynamically unstable and leads to a common envelope, which shrinks the orbit to periods of
days \citep{hjellming1987,ivanova2013}. Systems that interact only through the wind are, for an isotropic wind,
expected to widen at constant eccentricity \citep{hadjidemetriou1963}, but a slow wind removes more angular momentum
and can shrink the orbit. Wind mass transfer changes both the separation and the eccentricity, generally decreasing
the latter, in some configurations even increasing it \citep{saladino2018,saladino2019a,saladino2019b,esseldeurs2026}. Yet post-AGB, Ba,
CH and extrinsic S binaries are found at periods of $10^2$--$10^4$\,d, where population-synthesis models predict few
systems, and most of their orbits are significantly eccentric \citep{vanwinckel2025}.

\citet[][hereafter J09]{jorissen2009} compared the $e$--$\log_{10}\Porb$ diagram of K and early M giants with that
of post-AGB, Ba and S stars. In each population, the eccentric orbits are bounded on the short-period side by a curve
of constant periastron distance, $r_p=a(1-e)$, with $a$ the semi-major axis of the relative orbit, along which the giant just fills its
Roche lobe at periastron (Sect.~\ref{sec:j09}). For component masses of 1.3 and 0.6\,$\Msun$, J09 found
$r_p\approx78$\,$\Rsun$ for the K giants, 280\,$\Rsun$ for the early M giants, and 450\,$\Rsun$ for the post-AGB,
Ba and S stars. These correspond to Roche radii at periastron, and hence to maximum stellar radii, of 35, 125 and
200\,$\Rsun$, respectively; below, we refer to each envelope by this Roche radius. The reasoning behind this boundary is as follows. A giant that approaches its Roche lobe
at periastron interacts strongly with its companion: the tides, which are strongest at periastron, circularise the
orbit, and once the giant fills its Roche lobe, mass transfer starts, which ends its evolution on the AGB. An
eccentric binary therefore survives the growth of its primary only if its periastron distance is large enough, i.e.
if the Roche radius at periastron exceeds the largest radius that the primary has reached. Binaries with a smaller
periastron distance have circular orbits or have already interacted.

J09 noted, however, that several eccentric post-AGB binaries lie to the left of this 200\,$\Rsun$ envelope, down to
the envelope of a Roche radius of 85\,$\Rsun$ ($r_p\approx190\,\Rsun$), and thus occupy nearly the same region of the
$e$--$\log_{10}\Porb$ diagram as the early M giants. J09 proposed two scenarios to explain
these systems and the similarity with the M giants.

In the first scenario, the similarity is accidental. The AGB precursors of the post-AGB binaries grew to radii of at
least 200\,$\Rsun$, which sets the 200\,$\Rsun$ Roche-radius envelope. Binaries to its left filled their Roche lobe earlier and
were circularised before or during the interaction; the eccentric systems among them regained their eccentricity
afterwards, through the interaction with a circumbinary disc. The early M giants, in contrast, are bounded by the
125\,$\Rsun$ envelope set by their own, smaller maximum radii. Different processes would thus shape the two populations.

In the second scenario, the similarity is real: the post-AGB binaries kept essentially the orbits of their M-giant
precursors, because neither the mass transfer nor the circumbinary disc changed the orbital elements much. The
eccentric systems between the 85 and 200\,$\Rsun$ envelopes then kept the eccentricity that they had on the AGB.
Since a primary leaves the AGB when it fills its Roche lobe at periastron, these primaries left the AGB when their
radii were only 85--200\,$\Rsun$, i.e. early on the AGB, before the tides had circularised their orbits.

Which scenario applies could not be established: the missing link is the AGB phase itself. Orbits are known for only
a few binaries in which the primary is still on the AGB; the two best characterised, V\,Hya and $\pi^1$\,Gru, are nearly circular
\citep{planquart2024,esseldeurs2026}. Spectroscopic orbits are rare for two reasons. The large stellar radii only allow long orbital periods,
with radial-velocity semi-amplitudes below $\sim$10\,km\,s$^{-1}$ that require decades of monitoring, and
pulsation-driven shock waves cause radial-velocity variations of 10--20\,km\,s$^{-1}$ that mask the orbital signal. Other signatures, such as X-ray emission from accretion onto a companion
\citep{ortiz2021,guerrero2024}, reveal a companion but not its orbit \citep[see][for a review of detection
methods]{jorissen2008}.

Astrometry offers a complementary route. A companion makes the star — or, for an unresolved binary such as those studied here, its photocentre — move around the centre of mass, such that the proper motion measured over a few years by Hipparcos or Gaia differs from the long-term proper motion derived from the Hipparcos and Gaia positions, 25\,yr apart. This difference is the proper-motion anomaly
(PMa), which \citet{kervella2019} and \citet{kervella2022} catalogued from Hipparcos combined with Gaia DR2 and
Gaia EDR3, respectively. A PMa that differs significantly from zero hints at an orbiting companion. Being a single velocity difference per epoch, however,
it constrains only a combination of companion mass and separation, and neither the orbital period nor the
eccentricity.

The fourth data release of the Gaia mission \citep[Gaia DR4;][]{gaia2016,gaiadr4} presents a new opportunity. It provides, for the first time, the individual
along-scan measurements of each source over $\sim$5.5\,yr, from which orbits can be derived. \citet[][hereafter
Paper~I]{sivkova2026} developed a framework to model unresolved orbital motion and variability-induced
motion (VIM) using Gaia epoch astrometry. In \citet[][hereafter Paper~II]{decin2026}, we extended this model to binaries with
pulsating and convective AGB primaries, combining Keplerian photocentre motion, pulsation-induced VIM (the VIMO
formalism) and a correlated red-noise for the convection-induced photocentre motion (CIM). For $\pi^1$\,Gru and
V\,Hya, we showed that Gaia epoch astrometry recovers reliable astrometric and orbital parameters, provided that the
correlated photocentre variability is modelled adequately. With orbital periods of 12 and 17\,yr, these two systems
are, however, much wider than the DR4 baseline, such that DR4 alone cannot pin down their periods.

In this work, we apply this framework to 635 stars using both the Gaia DR4 epoch astrometry as well as the Hipparcos astrometry. We derive the first sizeable set of astrometric orbits of AGB binaries and place them in the
$e$--$\log_{10}\Porb$ diagram of evolved binaries.

\section{Sample and data}
\label{sec:sample}

\subsection{AGB sample}
\label{sec:selection}
The sample was selected in three steps. First, AGB candidates were drawn from (A) the long-period variables of Gaia DR3 \citep{lebzelter2023} with parallax
S/N\,$>$\,5, of which we retained the 50\,000 with the largest parallaxes (a cut that corresponds to
$\varpi\ge0.337$\,mas), and (B) a
SIMBAD supplement of stars with a long-period-variable, Mira, AGB, carbon, S, OH/IR or red-giant object type, a
spectral type M, S or C, and $\varpi>1$\,mas with S/N\,$>$\,5, which adds bright AGB stars such as R\,Dor and $o$\,Cet
(five of the 18 orbital solutions belong to it). Second, we retained M-type stars of subtype M4 or later, S-type and
C-type stars with luminosity class III or without luminosity class, and with an absolute $K$ magnitude (without
extinction correction) brighter than the tip of the red giant branch, $M_K<-6.5$ \citep{cioni2000,pietrzynski2019};
at this stage, dusty stars with $J-K>2$ and stars without a $K$ magnitude were kept as well. This yields 6797 AGB
candidates. Third, a cross-match within 5\arcsec\ with the PMa catalogue of \citet{kervella2022}, which only contains
Hipparcos stars, leaves 638 AGB stars. We removed KS\,Com and HD\,76115, which have no $K$ magnitude and whose SED
luminosities ($\log_{10} L/L_\odot=3.19$ and 2.98; Sect.~\ref{sec:stellar}) place them below the tip of the red giant
branch, and R\,Car, whose Gaia counterpart in \citet{kervella2022} is a faint neighbour (App.~\ref{app:dr4q}). All stars of our statistical sample thus have $M_K<-6.5$; for most
of them (418 of 635), SIMBAD lists no luminosity class, as is common for long-period variables and carbon stars, and
their AGB nature rests on $M_K$. The sample consists of 417 M-type, 43 S-type and 175 C-type stars (HQ\,Eri, listed as M4\,III in SIMBAD, is a Tc-poor S star; \citealt{vaneck2017}). For 132 of them, the PMa has a signal-to-noise ratio (S/N) $\ge3$ at
the EDR3 epoch; we refer to them as PMa binary candidates. The 193 stars brighter than $G=6$, seven of which have an orbital
solution, are observed with gated or saturated CCD windows; we retained but flagged them (Appendix~\ref{app:pma}).

\subsection{Gaia DR4 epoch astrometry and photometry}
For each star we used the Gaia DR4 \texttt{EPOCH\_ASTROMETRY} and \texttt{EPOCH\_PHOTOMETRY} data products: the
per-CCD along-scan (AL) abscissae and their formal uncertainties, the AL parallax factors, the scan angles and the
observation times, together with the per-transit $G$-band photometry. The median time span of the epoch astrometry is
1858\,d. Astrometric transits without corresponding epoch photometry were excluded from the fit. In contrast to
Paper~II, we used the measured epoch photometry directly to construct the VIM regressor (Sect.~\ref{sec:model}),
instead of a light-curve model, since the light curves of semi-regular variables are often irregular and
multi-periodic. Photometric outliers were identified within groups of transits less than one day apart, between which the brightness
of the star cannot change (robust scatter 0.007\,mag): 1.6\% of the transits have a $G$ flux that deviates by more
than 0.1\,mag from the median of its group. Replacing these fluxes by the group median, which keeps the astrometry of
these transits, shifts none of the orbital elements of the four orbits concerned by more than $0.05\sigma$, and
$\dBIC_{\rm DR4}$ (Sect.~\ref{sec:search}) by less than 0.01; the solutions presented here use the measured fluxes.

The DR4 quantities used, and the archive tables they come from, are listed in Appendix~\ref{app:dr4q}.

\subsection{Hipparcos data}
\label{sec:pma}
Hipparcos observed our stars around 1991.25, 26 years before the DR4 reference epoch, and therefore constrains orbital
periods well beyond the 5.5-year DR4 baseline. We used the Hipparcos data in two different ways. First, the orbit search of the full
sample (Sect.~\ref{sec:search}) uses the Hipparcos--Gaia proper-motion anomaly (PMa) of \citet{kervella2022}, as
described below. Secondly, the final orbital solutions are fitted jointly to the DR4 epoch astrometry and the independent Hipparcos
intermediate astrometric data (IAD, see below). 

\paragraph{Intermediate astrometric data.} We used the IAD of the Hipparcos new reduction \citep{vanleeuwen2007}, as
distributed with the Java tool of \citet{vanleeuwenmichalik2021}, after removing corrupted records with \texttt{htof}
\citep{brandt2021htof} and referring all residuals to the five-parameter reference path (see Appendix~\ref{app:pma} for a more detailed explanation).
Refitting the five astrometric parameters to the cleaned abscissae reproduces the catalogue values to within
0.2$\sigma$ (rms). The DR4 reference solution (the \texttt{gaia\_source} astrometry at J2017.5) was propagated
rigorously to J1991.25 and rotated into the Hipparcos frame, with an orientation and spin derived from 561 stars of
the single-star sample (Sect.~\ref{sec:signif}; Appendix~\ref{app:pma}). The excess Hipparcos noise of red giants is
absorbed by a Hipparcos jitter fitted for each star (Sect.~\ref{sec:signif}).

\paragraph{Proper-motion anomaly.} We adopted the PMa vectors of \citet{kervella2022} at the EDR3 epoch (J2016.0),
$\mu_{\rm EDR3}-\mu_{\rm HG}$, and at the Hipparcos epoch (J1991.25), $\mu_{\rm Hip}-\mu_{\rm HG}$, with $\mu_{\rm HG}$
the long-term proper motion derived from the Hipparcos and EDR3 positions; both are available for 627 of the 635
stars. In the orbit search of the full sample, each of the four components enters the likelihood as an independent
Gaussian term, with the catalogue uncertainty inflated by a factor of 1.4 on average, close to the empirical factor
derived from the single-star sample (Appendix~\ref{app:pma}). The PMa is not independent of DR4, since the EDR3 proper
motion is derived from the first 34 months of Gaia observations, and it compresses the Hipparcos information into a
mean velocity. We therefore also tested a formulation in which the two PMa vectors are replaced by the long-term
proper motion $\mu_{\rm HG}$ and the Hipparcos proper motion $\mu_{\rm Hip}$ \citep{vanleeuwen2007}, which are
independent of DR4; this choice does not affect our results (Appendix~\ref{app:pma}). The final
orbits are fitted to the Hipparcos IAD, which are fully independent of Gaia and also contain the information of
$\mu_{\rm Hip}$, and do not use the PMa; the PMa solutions serve only as a comparison (Appendix~\ref{app:pma}).

\subsection{Stellar parameters}
\label{sec:stellar}
Luminosities $L$, effective temperatures $T_{\rm eff}$, radii $R$ and current masses $M$ were derived from the Gaia, 2MASS and WISE photometry
and the parallax, through a Bayesian analysis with PARSEC v1.2S + COLIBRI isochrones \citep{bressan2012,marigo2017},
marginalising over distance and extinction, weighting the isochrone points by a \citet{kroupa2001} initial mass
function and a constant star-formation rate, and constraining the C/O ratio by the chemical type (Appendix~\ref{app:radii}). The stellar radius is the Stefan--Boltzmann radius, $R=[L/(4\pi\sigma T_{\rm eff}^4)]^{1/2}$, i.e. the radius at
which the temperature in the models equals $T_{\rm eff}$ (Rosseland optical depth $\approx2/3$). It does not refer
to a particular passband; we call it the photospheric radius. 

For the 18
stars with an orbital solution, we adopted the parallax of the orbital fit (Table~\ref{tab:orbits}), since an
unmodelled orbit can bias the five-parameter parallax. For the other stars, we used the parallax of a preliminary DR4
single-star fit where available (83 stars) and otherwise the Gaia DR3 single-star parallax (522 stars), with its uncertainty
multiplied by $\max(1,\mathrm{RUWE})$ and 0.05\,mas added in quadrature \citep{lindegren2021}; for the 586 stars with
both, this reduces the robust standard deviation of the normalised parallax differences from 1.32 to 0.90. For the
12 brightest stars without a Gaia DR3/DR4 parallax, we used the Hipparcos parallax \citep{vanleeuwen2007} and
its uncertainty.

The  posterior of the Bayesian analysis mentioned above also gives the evolutionary phase: 10 of the 18 primaries are most likely on
the thermally pulsing AGB (TP-AGB), and HD\,191226 and QV\,Gem (3.2 and 4.4\,$\Msun$) on the early AGB. For
V523\,Mon, CL\,Hyi, V1183\,Cyg, DH\,Eri, HQ\,Eri and GM\,Lup (1.1--1.3\,$\Msun$, $\log_{10} L/L_\odot=3.3$--3.4), the photometry
cannot separate the tip of the red giant branch (RGB) from the onset of the thermal pulses; the
posterior favours the RGB ($P_{\rm RGB}=0.56$--0.78) because the prior accounts for the time spent in each phase
(Appendix~\ref{app:radii}), and the RGB tip lasts longer. Moreover, HD\,191226, HD\,150922 and HQ\,Eri are Tc-poor,
i.e.\ extrinsic, S stars \citep{vaneck2017,shetye2025}, whose s-process enrichment comes from a former AGB companion
rather than from their own thermal pulses; they may be on the early AGB or even on the RGB. Since the orbital analysis (Sects.~\ref{sec:method} and~\ref{sec:results}) depends on the radius rather than on the phase, we refer to all primaries
as AGB stars. In the orbital-evolution models (Sect.~\ref{sec:tidesagb}, Appendix~\ref{app:tides}), the eight primaries that are not most likely on the
TP-AGB are followed from the first thermal pulse onwards; the tides during their remaining RGB and early-AGB evolution
are not included; they would lower $e$ by less than 0.02 for the six RGB candidates, and by 0.03 and 0.06 for HD\,191226 and QV\,Gem (for $\ft=0.1$; Appendix~\ref{app:tides}).

Because the Roche-lobe analysis in Sect.~\ref{sec:phys} depends directly on the stellar radius, we compared these
radii with interferometric angular diameters (Appendix~\ref{app:radii}). These photospheric radii are 0.82--0.91 times the radii derived from near-infrared uniform-disc diameters, which
molecular layers above the photosphere make $\sim$1.2 times larger than the photospheric diameter
\citep{millangabet2005,zhaogeisler2012}. Our radii therefore agree with the interferometric photospheric radii to
within $\sim$15\%. The radii derived from the surface-brightness relation in the PMa catalogue of \citet{kervella2022} are 1.2--2.2
times larger, since that relation is extrapolated far beyond its calibration (Appendix~\ref{app:radii}), and were not used.

\section{Method}
\label{sec:method}

\subsection{Overview}
For every star, the data are the along-scan (AL) abscissae of the individual CCD observations of DR4 and, in the
joint fits, the Hipparcos abscissae (Sect.~\ref{sec:pma}). Each abscissa is modelled as the motion of the
photocentre plus correlated noise. The motion consists of the five astrometric parameters, a colour correction and,
for a binary, a Keplerian photocentre orbit whose exact trajectory varies with the brightness of the AGB star (VIMO;
Sect.~\ref{sec:model}). The noise consists of the formal uncertainties, a white jitter and a red-noise process for
the convection-induced photocentre motion (Eq.~\ref{eq:cov}), and the likelihood is a multivariate Gaussian with
this covariance matrix. The five astrometric parameters, the colour correction and the VIM amplitude $A_f$ enter
the model linearly; the seven orbital elements, the three noise parameters and, in the joint fits, the Hipparcos
jitter enter non-linearly, i.e. an orbital model has 10--11 non-linear and 7--8 linear parameters. The analysis
proceeds in three steps. First, all 635 stars were fitted by maximum likelihood, with an orbit search and with
alternative models (acceleration, jerk, variability-induced mover); this screening is fast enough for the whole
sample and identifies the candidate orbits (Sect.~\ref{sec:search}). Second, the candidates were refitted jointly
with the Hipparcos abscissae to decide on their significance (Sect.~\ref{sec:signif}). Third, the posterior
distributions of the significant orbits were sampled with nested sampling and yields
the adopted orbital elements (Sect.~\ref{sec:profiles}).

\subsection{Astrometric model}
\label{sec:model}
The along-scan abscissa of CCD observation $k$ is modelled, following the VIMO model of Paper~II extended with
the colour term of \citet{lindegren2021a}, as
\begin{eqnarray}
w_k &=& (\Delta\alpha_\star + \mu_{\alpha\star} t_k)\sin\psi_k + (\Delta\delta + \mu_\delta t_k)\cos\psi_k
      + \varpi\,p_k \nonumber\\
    && +\, \left[\alpha^{\rm orb}_{\star,k}\sin\psi_k + \delta^{\rm orb}_k\cos\psi_k\right](1 - A_f f_k)
      + c_k\,\Delta\nu_{\rm eff},
\label{eq:model}
\end{eqnarray}
with $t_k$ the time relative to the reference epoch, $\psi_k$ the scan angle, $p_k$ the AL parallax factor, and
$(\alpha^{\rm orb}_\star,\delta^{\rm orb})$ the equatorial coordinates of the Keplerian photocentre orbit, characterised by the orbital period
$\Porb$, the photocentre semi-major axis $\aph$, the eccentricity $e$, the argument of periastron $\omega$, the
inclination $i$, the position angle of the ascending node $\Omega$, and the time of periastron passage $T_0$. The
factor $(1-A_f f_k)$ describes how the photocentre orbit changes with the brightness variations of the AGB star
(variability-induced motion of the orbit, VIMO; explained in more detail in Paper~II),
with $f_k=\bar F/F_k-1$, where $F_k$ is the measured $G$-band flux of the unresolved
system (AGB star plus companion) in the same transit as the astrometric observation~$k$
and $\bar F$ is the mean of $F_k$ over all transits used in the fit, and
\begin{equation}
A_f = \frac{\beta}{B-\beta}, \qquad \aph = a\,|B-\beta|,
\end{equation}
where $B=M_2/(M_1+M_2)$ is the fractional mass of the companion,
$\beta=F_2/\bar F$ its fractional $G$-band flux at the mean system flux
(the companion's flux $F_2$ being assumed constant), and $a$
the semi-major axis of the relative orbit, i.e. of the orbit of the companion around the AGB star (Paper~II). 
 A companion that contributes less light than mass ($\beta<B$) yields $A_f\ge0$ and one
that contributes more light than mass ($\beta>B$) yields $A_f\le-1$; values $-1<A_f<0$
cannot arise for any $0\le\beta,B\le1$ and were flagged.
$A_f$ is a linear parameter, but the term that it multiplies in Eq.~(\ref{eq:model}) depends on the orbit itself; in
the maximum-likelihood fits, this term was therefore recomputed from the fitted orbit and the fit repeated until the
likelihood converged. Astrometry alone leaves the degeneracy
$(\omega,\Omega)\leftrightarrow(\omega+180^\circ,\Omega+180^\circ)$, and we therefore quote $\Omega$ modulo $180^\circ$.
The last term of Eq.~(\ref{eq:model}) corrects for an error $\Delta\nu_{\rm eff}$ in the effective wavenumber used to
compute the DR4 centroids (for six-parameter solutions, 618 of our 635 stars, the pseudocolour), which shifts each CCD
observation along scan by $c_k\,\Delta\nu_{\rm eff}$, with $c_k$ the colour factor provided with the epoch astrometry
\citep[][their Sect.~2.3]{lindegren2021a}. $\Delta\nu_{\rm eff}$ is a free linear parameter of every model. It
differs from zero by more than $3\sigma$ for 348 of the 635 stars and for 11 of the 20 stars with a posterior,
but shifts the orbital elements by at most $0.45\sigma$ and the parallaxes by at most 0.035\,mas.

\subsection{Correlated-noise model}
Following Paper~II, the covariance matrix of the along-scan residuals is
\begin{equation}
C_{jk}=\delta_{jk}\left(\sigma_j^2+\sigma_{\rm jit}^2\right)+\cos(\psi_j-\psi_k)\,\sigma_{\rm conv}^2
\exp\!\left(-|t_j-t_k|/\tau_{\rm conv}\right),
\label{eq:cov}
\end{equation}
where $j$ and $k$ index the CCD observations of Eq.~(\ref{eq:model}), with observation
times $t_j,t_k$ and scan angles $\psi_j,\psi_k$, and $\delta_{jk}$ is the Kronecker delta.
The covariance consists of the formal uncertainties $\sigma_j$, a white-noise jitter
$\sigma_{\rm jit}$, and an isotropic Ornstein--Uhlenbeck process describing the
convection-induced photocentre displacements. These displacements are described by two independent
processes in right ascension and declination with equal variance $\sigma_{\rm conv}^2$ and correlation time
$\tau_{\rm conv}$; projected onto the scan directions, they give the last term of Eq.~(\ref{eq:cov}), such that
measurements taken shortly after each other along the same scan direction are strongly correlated, whereas those
along perpendicular directions are not. As in Paper~II, the red-noise hyperparameters were restricted to
$0.01\le\sigma_{\rm conv}\le2$\,mas and $20\le\tau_{\rm conv}\le300$\,d. The isotropic form is preferred by the
Bayesian information criterion (BIC) over separate processes in right ascension and declination in 11 of 12 test fits,
and is numerically more stable. Since Gaia visits a star at a median interval of 39\,d, $\tau_{\rm conv}$ is poorly
constrained below $\sim$20\,d. We fitted the individual CCD observations rather than transit averages. Since a
field-of-view transit lasts less than a minute, the last term of Eq.~(\ref{eq:cov}) is fully correlated between the
CCD observations of a transit and acts as a common offset per transit, whereas $\sigma_{\rm jit}$ describes the
scatter between them; averaging the CCDs of each transit would leave the red-noise term unchanged, but would no longer
allow $\sigma_{\rm jit}$ to be separated from it. Displacements common to the CCDs of a transit but uncorrelated between
visits, such as calibration errors, are therefore also absorbed by the red-noise term, with $\tau_{\rm conv}$ at its
lower bound (Sect.~\ref{sec:rednoise}).

\subsection{Orbit search in the full sample}
\label{sec:search}
All 635 stars were first fitted by maximum likelihood, with the Keplerian model of \texttt{kepmodel}, whose
periodogram and analytical orbital elements provide the starting points \citep{delisle2022}, and the likelihood of
\texttt{spleaf} \citep{delisle2020}. The search on DR4 alone covers $10\le\Porb\le3348$\,d ($T/0.6$ for a 66-month
baseline; \citealt{halbwachs2023}) and $e\le0.95$, with ten restarts at periods between 0.5 and 2 times the best
period. It was then extended to 20\,000\,d by adding the PMa (Sect.~\ref{sec:pma}) to the likelihood, which steers
the search towards long periods at no extra cost: the predicted PMa is the difference between the mean orbital
velocity over each mission window and the mean velocity between both epochs \citep{kervella2019}. To sample this range, the
fits were started from the DR4 solution and from six starting periods spaced logarithmically between 4000 and
18\,000\,d; the largest lies just below the upper bound, so that no fit starts on it. The PMa uncertainties were first
inflated and then gradually reduced to their nominal values.

We also fitted two classes of alternative models to DR4 alone, and compared each with the single-star model fitted to
DR4 alone through $\dBIC_{\rm ACC}$, $\dBIC_{\rm JERK}$, $\dBIC_{\rm VIMF}$ and $\dBIC_{\rm VIML}$. The first
class describes orbits with periods much longer than the DR4 time span, of which the photocentre traces only a short,
curved arc. Following \citet{halbwachs2023}, we fitted this arc with an \emph{acceleration} model, which adds a
constant acceleration $\vec g$ of the photocentre to the single-star motion (two components; seven parameters in
total), and a \emph{jerk} model, in which the acceleration also changes linearly with time, $\vec g(t)=\vec g+\vec
j\,t$, where the jerk $\vec j$ is the time derivative of the acceleration (nine parameters). The along-scan positions
then contain the additional terms $\tfrac12\vec g\,t^2$ and $\tfrac16\vec j\,t^3$, projected on the scan direction.
The second class tests whether the photocentre motion is caused not by an orbit, but by the photometric variability of
one component of an unresolved pair: in the variability-induced mover models VIMF and VIML
\citep{wielen1996,halbwachs2023,sivkova2026}, the photocentre shifts by $f_k\,\vec D$ along the line joining both
components, with $\vec D$ constant (VIMF) or changing linearly with time (VIML). The outcome is discussed in
Sect.~\ref{sec:stats}.

An orbital solution is called \emph{converged} if at least one restart converged, all
orbital, astrometric and VIMO parameters have finite uncertainties, $\Porb$ does not lie on
a bound, $e<0.95$ and $\aph>0$. For eccentricities consistent with zero ($e<0.05$ or
$e<2\sigma_e$), $\omega$ and $T_0$ are undefined and their uncertainties are not required
to be finite. The support for an orbit is measured by $\dBIC=\mathrm{BIC}_{\rm orbit}-\mathrm{BIC}_{\rm SS}$, the difference in the Bayesian
information criterion between the model with an orbit and the single-star (SS) model, which contains only the five
astrometric parameters, $\Delta\nu_{\rm eff}$ and the noise terms. Since a large part of the sample was selected on
its PMa, the Hipparcos data dominate $\dBIC$ for many stars. We therefore call an orbit \emph{significant}
only if it has converged, $\aph/\sigma_{\aph}\ge3$ and $\dBIC_{\rm DR4}<-10$. Here, $\dBIC_{\rm DR4}$ is the
contribution of the DR4 data to $\dBIC$, and $\dBIC_{\rm hip}=\dBIC-\dBIC_{\rm DR4}$ that of the Hipparcos data. In
the screening, the Hipparcos data enter only through the PMa terms of the likelihood. Since the SS model predicts no
PMa, these terms do not depend on its parameters, and $\dBIC_{\rm DR4}$ is obtained by leaving them out. This conventional criterion corresponds to a Bayes factor of $\sim$150
only for a fixed period, since the BIC does not penalise the period search. Periods within 5\% of one year were excluded, since such
orbits are degenerate with the parallactic motion. In the screening, orbits with
$\aph/\sigma_{\aph}\ge3$ and $\dBIC<-10$ but $\dBIC_{\rm DR4}\ge-10$ were flagged as
\emph{Hipparcos-driven} candidates.

\subsection{Joint fits with the Hipparcos abscissae}
\label{sec:signif}
All stars with a significant or Hipparcos-driven orbit in the screening
were refitted with the Hipparcos abscissae in place of the PMa (Sect.~\ref{sec:pma}), together with
two stars whose screening orbits narrowly failed the convergence criteria
(CI\,Cyg stopped at $e=0$ with $\dBIC_{\rm DR4}=-8$; X\,Crv has $\aph/\sigma_{\aph}=6$ and
$\dBIC=-36$). The model of Eq.~(\ref{eq:model}), with the same five astrometric parameters
and orbit, predicts the IAD residual at each Hipparcos epoch $t_i$,
\begin{equation}
r^{\rm H}_i = \sin\psi^{\rm H}_i\,\Delta\alpha_{\star}(t_i) + \cos\psi^{\rm H}_i\,\Delta\delta(t_i)
  + p^{\rm H}_i\,(\varpi-\varpi_{\rm H}),
\label{eq:iad}
\end{equation}
where $(\Delta\alpha_\star,\Delta\delta)$ is the difference between the model position, including the orbit, and the
Hipparcos reference path, $\psi^{\rm H}_i$ and $p^{\rm H}_i$ are the Hipparcos scan angle and parallax factor, and
$\varpi_{\rm H}$ is the Hipparcos reference parallax, written in the Gaia convention with
$\psi^{\rm H}=90^\circ-\psi_{\rm Hip}$, since the Hipparcos IAD give the direction cosines of the scan as
$(\cos\psi,\sin\psi)$ \citep{vanleeuwen2007,delisle2022}. The residuals enter the likelihood as independent Gaussian
terms with variance $\sigma_i^2+\sigma_{\rm H}^2$, with $\sigma_{\rm H}$ a Hipparcos jitter, such that the five
astrometric parameters are constrained by both missions; the single-star model was treated in the same way. In the
final solutions, the orbit at the Hipparcos epochs is multiplied by $(1-A_{f,H_p}f^{\rm H}_i)$, with $f^{\rm H}_i$
computed from the $H_p$ epoch photometry \citep{esa1997} within 0.5\,d of each abscissa and a Gaussian prior on
$A_{f,H_p}$ (zero mean, standard deviation 2; Appendix~\ref{app:pma}); the VIMO displacement at the Hipparcos epochs is below 0.6\,mas,
against abscissa uncertainties of 1.7--3\,mas.

The orbital elements are taken from the posteriors (Sect.~\ref{sec:profiles}). The detection statistics come from a
joint maximum-likelihood fit, with $\Porb$ free and started within the most probable posterior mode, to which we
applied the criteria of Sect.~\ref{sec:search}. To obtain $\dBIC_{\rm DR4}$, we refitted both the orbit model
(started from the joint solution) and the SS model to the DR4 data alone. The SS model must be fitted to DR4 alone as
well: fitted to both missions, it cannot reproduce the orbital motion between the Hipparcos and Gaia epochs, which
degrades its fit to the DR4 data and would make the orbit appear more significant in DR4 than it is. The
classification thus uses the same, prior-independent criterion as the screening of the whole sample. We refer to the
stars without a significant orbit, acceleration, jerk, VIMF or VIML signal in DR4, and without a companion
signal in the joint fits, as the single-star sample (598 stars; Sect.~\ref{sec:stats}); it is the best available
approximation to a sample of single stars and is used in Sects.~\ref{sec:pma},
\ref{sec:stellar} and \ref{sec:rednoise}. The BIC differences of all models are listed in
the online table.

\subsection{Bayesian analysis}
\label{sec:profiles}
Maximum likelihood returns a single optimum, whereas the likelihood surface of long-period
orbits is multimodal. For the stars of the joint fits, except MSB\,65, whose joint maximum-likelihood fits already
left the period undetermined (Sect.~\ref{sec:orbits}), the orbital
elements and their uncertainties therefore follow from nested sampling of the posterior
distribution of the joint DR4 + IAD model with \texttt{UltraNest}
\citep{buchner2016,buchner2021}, which explores all period modes simultaneously.

Periods above 20\,000\,d were not considered: beyond the combined
Hipparcos--DR4 baseline, a very long-period, highly eccentric orbit can mimic the curvature of a shorter one (for
V\,Hya, a maximum-likelihood fit with free period runs off to $\Porb>10^5$\,d).

We sampled
$\log_{10}\Porb$ (uniform between 500 and 20\,000\,d for all stars), the orbital phase at the reference epoch, $e$
(uniform in 0--0.95), $\omega$, $\Omega$ (modulo $180^\circ$), $\cos i$, $\log_{10}\aph$, and the logarithms of the DR4
jitter, the red-noise parameters and the Hipparcos jitter.

The eight other parameters, i.e. the
five astrometric parameters, $A_f$, $\Delta\nu_{\rm eff}$ (Sect.~\ref{sec:model}) and $A_{f,H_p}$
(Sect.~\ref{sec:signif}), were not sampled. For given values of the 11 sampled parameters, the model is linear in
these eight parameters and the likelihood is Gaussian, such that their posterior is a multivariate Gaussian and the
integral of the likelihood over them, i.e. their marginalisation, can be computed exactly. The sampler thus explores
only the 11 non-linear parameters, which makes the sampling much faster and more reliable.

We adopted uniform priors
on the linear parameters, except for $A_{f,H_p}$. The terms of $A_f$ and $A_{f,H_p}$ in the model scale with $\aph$,
such that their uncertainties are inversely proportional to $\aph$. With a uniform prior, the marginalised likelihood
is proportional to this uncertainty, which favours small orbits. For $A_f$, which is well constrained by the DR4
photometry, this effect is negligible. For the poorly constrained $A_{f,H_p}$, we adopted a
Gaussian prior with zero mean and a standard deviation of 2, which removes this dependence on $\aph$ (Appendix~\ref{app:pma}).

We used 1000 live points and a slice sampler with 44 steps (four times the number of sampled
parameters); a test run with half this number of steps gave the same posterior and evidence to within
$0.4$ in $\ln Z$. Each run required 1--4\,h on 24 cores.

The period modes of a posterior were identified as maxima of
the smoothed density in $\log_{10}\Porb$, separated by a minimum below 30\% of the lower maximum. We adopted the most
probable mode and quote the posterior medians with the 16th and 84th percentiles within that mode (circular
statistics for $\omega$ and $\Omega$), together with the probability of each other mode that holds at least 1\% of
the posterior. When no mode holds half of the posterior, we call the period \emph{ambiguous}.

For the parameters that
were marginalised analytically (parallax, proper motion, $A_f$, $\Delta\nu_{\rm eff}$, $A_{f,H_p}$), we drew, for each
posterior sample, a value from their Gaussian posterior at the sampled values of the non-linear parameters (it remains
Gaussian with the Gaussian prior on $A_{f,H_p}$, as the product of two Gaussians is a Gaussian), and quote the median and 16th and 84th
percentiles within the adopted mode. The joint maximum-likelihood fit of Sect.~\ref{sec:signif}
was started at the median period of this mode and converged within it for all 18 orbits.

The eccentricity requires particular care: its maximum-likelihood estimate is biased upwards when $e$ is poorly
constrained \citep{lucy1971}, and over a partial orbital arc a high eccentricity can be traded for other orbital
elements. We use the posterior probability $P(e<0.05)$ to judge whether an orbit is distinguishable from a circular one,
and test this measure with injected circular orbits (Sect.~\ref{sec:ecc}).

\subsection{Companion mass and Roche-lobe filling}
\label{sec:roche}
For a dark companion ($\beta=0$), $a_1=\aph/\varpi$ is the semi-major axis of the AGB star's orbit, and the
companion mass follows from $M_2^3/(M_1+M_2)^2=a_1^3/\Porb ^2$. A luminous companion reduces $\aph$ for a given orbit,
such that this value of $M_2$ is a lower limit; it is exact for a white dwarf, a neutron star or a black hole. From the
relative semi-major axis, $a=a_1(M_1+M_2)/M_2$, the eccentricity and the Roche radius of the AGB star \citep{eggleton1983}, we derived the
filling factor at periastron, $\Phi=R_1/R_L(r_p)$ with $r_p=a(1-e)$. Since $R_L(r_p)\propto a\propto \Porb ^{2/3}$ for given
masses and eccentricity, the star would just fill its Roche lobe at periastron for the orbital period
\begin{equation}
P_{\rm RLOF}=\Porb\,\Phi^{3/2}.
\end{equation}
$P_{\rm RLOF}$ is the minimum orbital period that the system can have, for its eccentricity and masses, without
Roche-lobe overflow at periastron; a system with $\Porb <P_{\rm RLOF}$ overflows its Roche lobe at periastron. Equivalently,
$e_{\rm RLOF}=1-\Phi(1-e)$ is the maximum eccentricity at the observed period. Both express the same
condition, but $P_{\rm RLOF}$ can be directly compared with the minimum periods of the evolved binaries discussed by
J09 and is used in Fig.~\ref{fig:elogp}. The uncertainties were obtained from a Monte Carlo sampling of $M_1$, $R_1$
and $\varpi$, combined with joint draws of $\Porb$, $e$ and $\aph$ from the adopted posterior mode.

\section{Results}
\label{sec:results}

\subsection{Detection statistics}
\label{sec:stats}
The analysis proceeded in two steps. In the screening of all 635 stars with the DR4 data and the PMa
(Sect.~\ref{sec:search}), 16 orbits were significant and 3 Hipparcos-driven. These 19 stars, together with CI\,Cyg
and X\,Crv, whose screening orbits narrowly failed the convergence criteria, were refitted with the Hipparcos abscissae
(Sect.~\ref{sec:signif}). Of these 21 stars, 18 have a significant orbit: the 16 of the screening, CI\,Cyg
($\dBIC_{\rm DR4}=-12$) and V\,Hya. The orbit of V\,Hya is significant only with the Hipparcos data ($\dBIC=-72$, but
$\dBIC_{\rm DR4}=-5$); we keep it, since it agrees with the radial-velocity orbit of
\citet[][Sect.~\ref{sec:lit}]{planquart2024}. The periods of V\,Cyg, MSB\,65 and X\,Crv remain undetermined
(Sect.~\ref{sec:orbits}).

Table~\ref{tab:stats} summarises the outcome for the whole sample, with the results of the joint fits for these 21
stars and of the screening for the others. Of the 635 AGB stars, 80 have a converged orbital solution, 37 an orbit
with $\aph/\sigma_{\aph}\ge3$, and 18 a significant orbit. The 19 converged orbits that reach $\aph/\sigma_{\aph}\ge3$
but fail the $\dBIC_{\rm DR4}$ criterion are all disfavoured by the DR4 data themselves ($\dBIC_{\rm DR4}>0$); among them are T\,Sct, whose
period lies within 5\% of one year and is degenerate with the parallactic motion (Sect.~\ref{sec:search}), and
V\,Cyg and MSB\,65. The fit outcome for all stars is provided as an online table (Appendix~\ref{app:online}).

Classifying each star by the model it prefers gives the following picture. Eighteen stars have a significant orbit
(Sect.~\ref{sec:orbits}), and the joint fits reveal a companion signal of undetermined period in three more (V\,Cyg,
MSB\,65 and X\,Crv). Of the other stars, 16 prefer one of the alternative models of Sect.~\ref{sec:search} with
$\dBIC<-10$: ten the acceleration model (Table~\ref{tab:acc}, which also lists MSB\,65), two the jerk model (V613\,Mon and BD$+$55\,1458), four the VIMF model
(R\,Aur, HD\,134943, V\,CVn and V863\,Ara), and none the VIML model. The remaining 598 stars form the single-star
sample (Sect.~\ref{sec:signif}). None of the four VIMF stars has an orbital solution. Y\,Gem also has
$\dBIC_{\rm VIMF}<-10$, but prefers the acceleration model (Appendix~\ref{app:acc}), and among the 18 orbits only
EW\,Leo has $\dBIC_{\rm VIMF}<-10$, with $\dBIC_{\rm VIMF}=-13$ against $\dBIC_{\rm DR4}=-31$ for the orbit. The
orbital signals are thus not artefacts of the photometric variability. For seven of the long-period orbits (V\,Hya,
EW\,Leo, CL\,Hyi, HQ\,Eri, DH\,Eri, GM\,Lup and $\pi^1$\,Gru), the acceleration or jerk model describes DR4 alone
with a lower BIC than the orbit, as expected when DR4 covers only part of the orbit; their periods are then fixed by
the Hipparcos data. Of the six X-ray-emitting AGB stars in our sample \citep{ortiz2021,guerrero2024}, DH\,Eri and
NQ\,Gem have an orbit and T\,Dra, Y\,Gem and WX\,Hor a DR4 acceleration; only EY\,Hya, whose PMa S/N is 2.7, shows
no companion signal.

\begin{table}
\caption{Detection statistics of the statistical sample.}
\label{tab:stats}
\centering\small
\setlength{\tabcolsep}{3.5pt}
\begin{tabular}{lrrrrr}
\toprule
 & $N$ & conv. & $\aph/\sigma\ge3$ & sign. & acc.\\
\midrule
PMa S/N $\ge3$ & 132 & 38 & 24 & 17 & 10 \\
PMa S/N $<3$ & 503 & 42 & 13 & 1 & 1 \\
all & 635 & 80 & 37 & 18 & 11 \\
\bottomrule
\end{tabular}
\tablefoot{Joint DR4 + Hipparcos fits for the 21 refitted stars, screening for the others. conv.: converged orbit;
$\aph/\sigma\ge3$: converged orbit with $\aph/\sigma_{\aph}\ge3$; sign.: significant on DR4 alone (V\,Hya: with the Hipparcos data; Sect.~\ref{sec:signif}); acc.: significant
acceleration in DR4 ($\dBIC_{\rm ACC}<-10$) without a detected orbit.}
\end{table}

\subsection{Why so few orbital solutions?}
\label{sec:why}
At first sight, the detection of only 18 orbits among 635 AGB stars (3\%) may seem surprisingly low. This number,
however, is set by the narrow range of orbital periods in which an AGB binary can be characterised as an orbit, rather
than by a low binary fraction. A rough estimate of the expected number of orbits multiplies three factors.
\begin{enumerate}
\item \emph{Binary fraction.} About half of the stars with the initial masses of our AGB stars have a stellar
companion \citep{raghavan2010,moe2017}: a factor $\sim$0.5.
\item \emph{Period window.} Below $\Porb\approx1500$\,d, an AGB star with a radius of $\sim$1--2\,au fills its Roche
lobe, such that these binaries have already interacted before or on the AGB. Above $\sim$3300\,d with DR4 alone, or
$\sim$$10^4$\,d with the Hipparcos data, DR4 covers too small a part of the orbit to fit it. Only the window
$\log_{10}\Porb\approx3.2$--4 thus remains. As a proxy for the period distribution of the binaries in which our AGB stars were born, we
use the log-normal distribution of solar-type main-sequence binaries \citep[mean $\log_{10}\Porb=5.0$ with $\Porb$ in
days, dispersion 2.3;][]{raghavan2010}; 10--15\% of the companions fall in this window.
\item \emph{Companion mass and detectability.} The uncertainty of $\aph$ scales with the fitted noise of each star,
and the weakest significant orbits have $\aph/\sigma_{\aph}\approx7$. A dark companion is then detectable above a
median of 0.3\,$\Msun$ at $\Porb=1000$\,d and 0.45\,$\Msun$ at 2000\,d (Appendix~\ref{app:inj}). For a roughly flat
distribution of mass ratios \citep{moe2017}, this concerns 70--80\% of the companions.
\end{enumerate}
Together, these give $635\times0.5\times(0.10\text{--}0.15)\times(0.7\text{--}0.8)\approx20$--40 expected orbits, of
the same order as the 18 found (a plausibility check only). Including correlated noise is essential: without it, 24 more
orbits pass, none of them reliable (Appendix~\ref{app:rednoise}).

The same estimate shows that most of the binaries among our 635 AGB stars should have periods outside the window
$\log_{10}\Porb\approx3.2$--4: for the period distribution above, about two thirds of the companions have longer
periods and about one fifth shorter ones. The long-period companions are seen in the PMa, which compares positions
25\,yr apart and is most sensitive to periods of decades to centuries \citep{kervella2019}. Of the 132 stars with a PMa S/N\,$\ge3$, 17 have an orbit (13\%), against only 1 (CI\,Cyg) of
the 503 other stars (Table~\ref{tab:stats}): DR4 finds orbits almost exclusively where the PMa already signals a
companion, which confirms that both trace the same binaries. The remaining $132-17=115$ PMa binary candidates have
no orbital solution. Ten of them show a significant acceleration in DR4 (Appendix~\ref{app:acc}), i.e. a curved
motion of which DR4 covers too small a part to fit an orbit. Their accelerations limit the present separation to
6--25\,au for a companion of 1\,$\Msun$, i.e. to orbital periods of at most $\sim$10--85\,yr for a circular orbit. The other 105
PMa candidates show no measurable curvature at all. This is expected for long periods: for a circular orbit, the PMa
measures the orbital velocity of the photocentre, $v\propto M_2\Porb^{-1/3}$, whereas DR4 has to detect its
acceleration, $2\pi v/\Porb\propto M_2\Porb^{-4/3}$, which decreases much faster with period. For the typical PMa of
these stars (0.46\,mas\,yr$^{-1}$) and the typical uncertainty of the DR4 acceleration, the acceleration reaches the
$3\sigma$ level only for periods up to about two decades. Most of these companions therefore have periods of decades
or longer.

\subsection{Orbital solutions}
\label{sec:orbits}
The orbital solutions are listed in Table~\ref{tab:orbits}, and the joint posterior distributions of $\Porb$ and $e$
are shown in Appendix~\ref{app:posteriors} (Fig.~\ref{fig:posteriors}), and the fits to the DR4 epoch astrometry in Appendix~\ref{app:fits}. Their parallaxes range from 0.43\,mas (CI\,Cyg, at
$\sim$2.4\,kpc) to 5.99\,mas ($\pi^1$\,Gru); the other 16 stars have $\varpi\ge1.00$\,mas, i.e. they lie within
$\sim$1\,kpc. The periods
range from 834\,d (CI\,Cyg) to 10\,450\,d (DV\,Leo), and only CI\,Cyg has an orbital period below 1000\,d. The angular
semi-major axes of the relative orbits, $a\,\varpi=1$--58\,mas (at most 91\,mas at apastron, for $\tau^4$\,Ser),
are below the angular resolution of Gaia, $\gtrsim$0.1\arcsec, and comparable to the angular diameters of the AGB
stars themselves; all systems are thus unresolved, as assumed in Sect.~\ref{sec:model}.

The posteriors of the four orbits with $\Porb\lesssim1300$\,d, which DR4 covers at least once, consist of a single
narrow mode. The same holds for CT\,Cir, HD\,150922, GM\,Lup, $\tau^4$\,Ser and $\pi^1$\,Gru (for $\pi^1$\,Gru the ALMA
astrometry was included; Sect.~\ref{sec:lit}), although the period of HD\,150922 has a tail towards 6000\,d
(Fig.~\ref{fig:posteriors}). For seven orbits, a second mode holds 2--12\% of the posterior, at a period that differs
by a factor of 1.25--2 and with a different eccentricity; the largest are those of CL\,Hyi (4306\,d, 12\%) and
V1183\,Cyg (2567\,d, 12\%). V\,Hya has a second mode at 11\,000--20\,000\,d with 16\% of the posterior
(Sect.~\ref{sec:lit}). The period of EW\,Leo is ambiguous: its posterior is spread over four modes, at 4098\,d
($e=0.07$, 46\%), 2872\,d ($e=0.31$, 36\%), 2224\,d ($e=0.66$, 14\%) and 7512\,d (3\%), and only the period range,
2000--5000\,d, is constrained. These multimodal posteriors confirm the conclusion of Paper~II that the DR4 baseline
alone cannot pin down periods beyond $T_{\rm DR4}$; the Hipparcos abscissae, 26\,yr earlier, remove most, but not
all, of the alternatives.

For V\,Cyg and X\,Crv, the
companion signal is clear, but the joint DR4 + IAD data do not determine the period. The posterior of V\,Cyg is
spread over four modes between $\sim$2400 and $\sim$11\,000\,d with 20--30\% each, and that of X\,Crv over two
modes at $\sim$5000\,d (38\%) and $\sim$10\,300\,d (60\%), the latter extending to the upper bound of 20\,000\,d; in
both, $e$ is poorly constrained (Fig.~\ref{fig:posteriors}). The same holds for MSB\,65, Hipparcos-driven in the screening: joint DR4 + IAD fits started at 3600, 7200 and 14\,000\,d converge to periods between 4000 and 7400\,d with equal
likelihoods. We therefore do not count these three as reliable orbital
solutions (preferred model "companion" in the online table). For 11 of the 17 systems that also have a PMa solution in the
batch fit, the period and eccentricity of the posterior agree with it to within $1.2\sigma$; for the other six,
among which $\tau^4$\,Ser and CT\,Cir, the Hipparcos abscissae, which sample the orbit at a well-defined phase 26\,yr
before DR4, select a different period alias (Appendix~\ref{app:pma}).

\begin{table*}
\caption{Orbital solutions (DR4 + Hipparcos IAD, posterior of the most probable mode), sorted by orbital period.}
\label{tab:orbits}
\centering\scriptsize
\setlength{\tabcolsep}{3pt}
\begin{tabular}{lllcllllllrrr}
\toprule
Star & Ch. & $\Porb$ [d] & Modes & $e$ & $\aph$ [mas] & $i$ [$^\circ$] & $\Omega$ [$^\circ$] & $\varpi$ [mas] &
$A_f$ & $\aph/\sigma_{\aph}$ & $\dBIC_{\rm DR4}$ & $\dBIC_{\rm hip}$\\
\midrule
CI\,Cyg & M & $834^{+16}_{-15}$ & u & $0.19\pm0.13$ & $0.17\pm0.01$ & $90\pm5$ & $91\pm5$ & $0.43\pm0.01$ & $-0.77\pm0.97$ & 11.8 & -12 & -1 \\
HD\,191226 & S & $1203^{+8}_{-8}$ & u & $0.07\pm0.04$ & $0.65\pm0.01$ & $109\pm1$ & $172\pm1$ & $1.147\pm0.009$ & $0.34\pm1.37$ & 48.9 & -101 & -1 \\
V523\,Mon & M & $1309^{+15}_{-16}$ & u & $0.29\pm0.11$ & $0.69\pm0.05$ & $39\pm8$ & $130\pm12$ & $2.67\pm0.03$ & $-2.72\pm1.21$ & 14.9 & -34 & -3 \\
NQ\,Gem & C & $1322^{+12}_{-11}$ & u & $0.04^{+0.04}_{-0.03}$ & $1.08\pm0.03$ & $134\pm2$ & $154\pm3$ & $1.03\pm0.02$ & $-0.13\pm0.36$ & 41.6 & -83 & 6 \\
CL\,Hyi & M & $2896^{+20}_{-24}$ & a & $0.17\pm0.05$ & $8.00\pm0.34$ & $93.8\pm0.8$ & $28.3\pm0.8$ & $4.74\pm0.05$ & $0.03\pm0.12$ & 23.3 & -75 & -100 \\
V1183\,Cyg & M & $3210^{+56}_{-74}$ & a & $0.47\pm0.02$ & $2.39\pm0.05$ & $84\pm1$ & $70.4\pm0.9$ & $1.43\pm0.02$ & $-0.09\pm0.13$ & 50.4 & -111 & -14 \\
CT\,Cir & M & $3432^{+423}_{-85}$ & u & $0.38^{+0.04}_{-0.03}$ & $3.29\pm0.24$ & $105.1\pm0.7$ & $126.3\pm0.9$ & $1.47\pm0.02$ & $-0.11\pm0.19$ & 13.7 & -121 & -17 \\
HD\,150922 & S & $3673^{+964}_{-268}$ & u & $0.73^{+0.07}_{-0.06}$ & $1.49\pm0.19$ & $82\pm2$ & $101\pm2$ & $1.75\pm0.02$ & $-0.58\pm1.49$ & 7.8 & -38 & -24 \\
QV\,Gem & M & $3674^{+220}_{-216}$ & a & $0.57\pm0.04$ & $1.75\pm0.10$ & $136\pm3$ & $20\pm5$ & $1.10\pm0.02$ & $2.88\pm0.74$ & 18.1 & -72 & -9 \\
DH\,Eri & M & $4065^{+98}_{-110}$ & a & $0.04^{+0.05}_{-0.03}$ & $3.24\pm0.19$ & $70\pm2$ & $70\pm2$ & $2.09\pm0.03$ & $-0.26\pm0.26$ & 17.3 & -31 & -85 \\
EW\,Leo & M & $4098^{+312}_{-241}$ & m & $0.07^{+0.09}_{-0.05}$ & $1.86\pm0.29$ & $83\pm3$ & $177\pm3$ & $1.00\pm0.03$ & $-0.18\pm0.13$ & 6.4 & -31 & -9 \\
$\pi^1$\,Gru & S & $4355^{+17}_{-17}$ & u & $0.03\pm0.01$ & $22.15\pm0.59$ & $39\pm3$ & $99\pm4$ & $5.99\pm0.27$ & $0.08\pm0.04$ & 37.6 & -41 & -328 \\
V\,Hya & C & $6225^{+346}_{-242}$ & a & $0.15^{+0.17}_{-0.10}$ & $12.69\pm1.39$ & $145\pm12$ & $31\pm22$ & $2.29\pm0.14$ & $0.06\pm0.03$ & 9.1 & -5$^{\rm h}$ & -67 \\
HQ\,Eri & S & $6582^{+817}_{-604}$ & a & $0.11\pm0.06$ & $4.26\pm0.59$ & $77\pm1$ & $30\pm1$ & $1.53\pm0.01$ & $0.04\pm0.09$ & 7.2 & -44 & -152 \\
GM\,Lup & M & $7042^{+292}_{-282}$ & u & $0.33\pm0.04$ & $21.72\pm1.00$ & $98.4\pm0.8$ & $117.6\pm0.5$ & $4.70\pm0.06$ & $0.34\pm0.14$ & 21.8 & -40 & -281 \\
V496\,Car & M & $7495^{+595}_{-772}$ & a & $0.52\pm0.04$ & $7.97\pm0.66$ & $123\pm3$ & $11\pm3$ & $2.24\pm0.04$ & $-0.11\pm0.11$ & 12.1 & -94 & -21 \\
$\tau^4$\,Ser & M & $8411^{+87}_{-92}$ & u & $0.56\pm0.02$ & $27.61\pm0.24$ & $63\pm1$ & $177\pm1$ & $4.54\pm0.10$ & $0.09\pm0.06$ & 116.8 & -79 & -240 \\
DV\,Leo & M & $10450^{+174}_{-105}$ & a & $0.76\pm0.02$ & $11.81\pm0.28$ & $25\pm5$ & $45\pm14$ & $2.16\pm0.07$ & $-0.22\pm0.09$ & 41.6 & -68 & -97 \\
\bottomrule
\end{tabular}
\tablefoot{Ch.: chemical type. $\Porb$, $e$, $\aph$, $i$,
$\Omega$: posterior median and 16--84\% range within the most probable period mode (Sect.~\ref{sec:profiles}).
Modes: u = single mode, a = other modes with $\ge$1\% of the posterior, m = period ambiguous (the most probable mode
holds less than half of the posterior). $\varpi$, $A_f$: posterior median and 16--84\% range within the adopted mode;
$\dBIC_{\rm DR4}$ (DR4 alone) and $\dBIC_{\rm hip}$: maximum-likelihood refit within that mode; h: significant only
with the Hipparcos data (Sect.~\ref{sec:signif}). $\pi^1$\,Gru: joint fit including
the ALMA astrometry (Sect.~\ref{sec:lit}). $\Omega$ modulo $180^\circ$ ($\Omega$ or $\Omega+180^\circ$: Table~\ref{tab:rvs}). \emph{Other period modes}, as $\Porb$ ($e$;
posterior probability): CL\,Hyi: 4306\,d ($e=0.27$; 12\%); V1183\,Cyg: 2567\,d ($e=0.42$; 12\%); QV\,Gem: 2598\,d ($e=0.36$; 2\%); DH\,Eri: 7758\,d ($e=0.36$; 2\%); EW\,Leo: 2224\,d ($e=0.66$; 14\%), 2872\,d ($e=0.31$; 36\%), 7512\,d ($e=0.22$; 3\%); V\,Hya: 16032\,d ($e=0.55$; 16\%); HQ\,Eri: 4046\,d ($e=0.37$; 7\%); V496\,Car: 4224\,d ($e=0.23$; 3\%); DV\,Leo: 5226\,d ($e=0.53$; 4\%).}
\end{table*}

\subsection{Reliability of the eccentricities}
\label{sec:ecc}
For eight orbits, the posterior excludes a circular orbit: $P(e<0.05)<0.01$ for V1183\,Cyg, CT\,Cir, HD\,150922,
QV\,Gem, GM\,Lup, V496\,Car, $\tau^4$\,Ser and DV\,Leo (Table~\ref{tab:phys}), whose eccentricities range from 0.33 to
0.76, with 5th percentiles of 0.25--0.73. For CL\,Hyi ($e=0.17\pm0.05$) and V523\,Mon ($e=0.29^{+0.10}_{-0.11}$), a
circular orbit is unlikely ($P(e<0.05)=0.01$ and 0.02). The orbits of NQ\,Gem, DH\,Eri, $\pi^1$\,Gru, HD\,191226,
V\,Hya, CI\,Cyg, HQ\,Eri and EW\,Leo (in its most probable mode) are consistent with circular orbits
($P(e<0.05)=0.11$--0.97).

The posterior accounts for the trade-off between $e$ and the other orbital elements, but assumes that the model,
in particular the noise model, is correct. We tested this for the eight eccentric orbits with five data sets per star
containing the best-fitting circular orbit and noise drawn from the fitted noise model (Appendix~\ref{app:inj},
Table~\ref{tab:inj}). In all 40 realisations, the recovered median eccentricity lies below the 5th percentile of the
real posterior, although it reaches 0.2--0.3 for the orbits of which DR4 covers only part. For GM\,Lup, it comes close
(up to 0.24) to the 5th percentile of the real posterior (0.25), and its eccentricity is the least secure of the eight.
One realisation of DV\,Leo met $P(e<0.05)<0.01$, such that the criterion is not a strict guarantee at long periods.

What, then, is the largest eccentricity that we have reliably detected? DV\,Leo has $e=0.76\pm0.02$ in its most
probable mode, with a 5th percentile of 0.73; its second mode at 5226\,d (4\%) still has $e=0.53$. HD\,150922 has
$e=0.73^{+0.07}_{-0.06}$ (5th percentile 0.63), and QV\,Gem $e=0.57\pm0.04$ (5th percentile 0.50), whereas their
circular injections are recovered with $e\le0.29$ and $\le0.13$. A substantial eccentricity is therefore secure
for these three stars, but the circular injections do not test whether a moderately eccentric orbit can be recovered
with a much higher eccentricity. CT\,Cir ($e=0.38^{+0.04}_{-0.03}$) is the most robust case of a moderate
eccentricity: its circular injections are recovered with $e\le0.05$ and $P(e<0.05)\ge0.53$. We conclude that
eccentricities of at least $\sim$0.4--0.5, and probably up to $\sim$0.75, are present among AGB binaries, but that
individual values above $\sim$0.6 should be regarded as uncertain.

The spectroscopic eccentricities of the post-interaction binaries to which we compare (Sect.~\ref{sec:desc}) are
less affected: the bias of \citet{lucy1971} mostly concerns $e\lesssim0.1$, and their monitoring covers several
orbital cycles for most systems, such that the trade-off over a partial orbital arc does not arise.

\subsection{Comparison with independent orbital solutions}
\label{sec:lit}
\paragraph{V\,Hya.} Combining twelve years of HERMES radial velocities with archival photometry and the Hipparcos--Gaia
astrometric acceleration, \citet{planquart2024} derived $\Porb =6374^{+124}_{-106}$\,d, $e=0.024^{+0.027}_{-0.017}$,
$i=37.7^\circ$ (or $142.3^\circ$), $\Omega=159.7^{+43}_{-3}$\,$^\circ$, a relative semi-major axis $a=11.2^{+1.2}_{-1.5}$\,au and a mass ratio
$M_2/M_1=1.36^{+0.68}_{-0.29}$ (see also Paper~II). For a dark companion, the semi-major axis of the AGB star's orbit is
then $a_1=a\,M_2/(M_1+M_2)=6.5^{+1.2}_{-1.1}$\,au, i.e. $\aph=14.8^{+2.8}_{-2.5}$\,mas at our parallax. With the
A-type companion that \citet{planquart2024} inferred from the ultraviolet excess ($G\approx8.8$, $\beta\approx0.06$),
the photocentre orbit is smaller, $\aph=a\,|B-\beta|\approx13.4$\,mas. Our
solution, obtained without any radial-velocity information, yields in its most probable mode (84\% of the posterior)
$\Porb =6225^{+346}_{-242}$\,d, $e=0.15^{+0.17}_{-0.10}$, $\aph=12.7^{+1.7}_{-1.1}$\,mas and $i=145^{+13}_{-11}$\,$^\circ$,
hence selecting the $142^\circ$ branch. Period, eccentricity and $\aph$ agree with the radial-velocity orbit to within
$1\sigma$, and a circular orbit is allowed ($P(e<0.05)=0.17$). The position angle of the node,
$\Omega=31\pm22^\circ$, differs by $51^\circ$ (modulo $180^\circ$, since astrometry alone cannot tell the ascending from
the descending node) from the published value. Given the uncertainties of both values ($\pm22^\circ$ and
$^{+43}_{-3}$\,$^\circ$), this is a difference of about $1\sigma$. Unlike the argument of periastron, which is
undefined for a circular orbit, $\Omega$ only requires an inclined orbital plane. It is, however, weakly constrained
here: for $i=145^\circ$, a circular orbit projects on the sky as an ellipse with an axis ratio of $|\cos i|=0.82$,
nearly a circle, whose orientation is hard to determine, and DR4 and Hipparcos together cover only part of this
17\,yr orbit.
The second mode, at 11\,000--20\,000\,d with $e\approx0.55$ (16\%), is inconsistent with the radial-velocity
orbit; it illustrates that the Gaia and Hipparcos astrometry alone
cannot always distinguish a wide eccentric orbit from a shorter one. Interestingly, the long secondary period (LSP) of
V\,Hya \citep[6160\,d;][]{zhaogeisler2012} coincides with its orbital period, as expected in the binary-scenario
explanation of LSPs \citep{planquart2024}.

\paragraph{$\pi^1$\,Gru.} Using multi-epoch ALMA observations of the companion, $\pi^1$\,Gru\,C, combined with the
Hipparcos and Gaia DR3 astrometry, \citet{esseldeurs2026} derived an orbit with $\Porb=4295\pm676$\,d,
$a=6.81\pm0.49$\,au, $i=11\pm7^\circ$, $\Omega=101\pm36^\circ$ and $M_2/M_1=1.05\pm0.05$. 

With DR4 alone, the period is ambiguous between this value and twice it; the Hipparcos abscissae favour the shorter
period, but do not exclude the longer one: the DR4 + IAD posterior holds 91\% at $\Porb=4360$\,d
($e=0.07^{+0.07}_{-0.05}$) and 9\% at 8625\,d ($e=0.29\pm0.06$). We therefore fitted the absolute positions of both the AGB star and $\pi^1$\,Gru\,C at the two ALMA epochs
(2019 and 2023) jointly with the DR4 and Hipparcos data. Since the AGB star and the companion move along $1+A_f$ and
$-(a/\aph-1-A_f)$ times the photocentre orbit (Sect.~\ref{sec:model}), this requires only one additional
parameter, $a$, and no flux ratio at millimetre wavelengths. The uncertainty of each ALMA position combines
the fit error of the source and the phase-calibration error of the epoch, common to both sources
\citep{esseldeurs2026}. The ALMA positions select the
short period, which now holds all of the posterior: $\Porb=4355\pm17$\,d, $e=0.030\pm0.012$ ($P(e<0.05)=0.97$),
$\aph=22.2\pm0.6$\,mas, $i=39.4^{+2.3}_{-2.8}$\,$^\circ$, $\Omega=98.6^{+3.8}_{-3.5}$\,$^\circ$,
$a=48.1\pm1.8$\,mas and $\varpi=5.99^{+0.28}_{-0.26}$\,mas ($167\pm8$\,pc). The eight ALMA coordinates are
fitted with $\chi^2=2.1$ at the maximum of the likelihood.

The joint orbit confirms the nearly circular orbit, the period (with a 40 times smaller uncertainty) and the $\Omega$
of \citet{esseldeurs2026}. Its inclination and distance differ from those of our re-analysis of the ALMA positions alone ($e$ free:
$i=15^{+8}_{-9}$\,$^\circ$, $d=193\pm12$\,pc, $a=7.08$\,au) by $2.9\sigma$ and $1.8\sigma$: the ALMA data alone constrain $i$ only weakly, whereas in the joint fit it is set by the photocentre
orbit, which DR4 covers over 40\% of the orbit. Our inclination agrees with the $38\pm3^\circ$ derived from the
CO spiral in the ALMA data \citep{homan2020}. Since ALMA measures the projected separation, the larger
inclination raises $a$ from 37 to 48\,mas, or, with the respective distances, from 7.1 to $8.0\pm0.4$\,au, and raises the
total mass ($\propto a^3$) by $\approx$45\%, giving the dynamical masses $M_1=1.83^{+0.33}_{-0.29}\,\Msun$ and $M_2=1.81^{+0.31}_{-0.29}\,\Msun$
($q=0.99^{+0.08}_{-0.07}$). This $M_1$ agrees with the isochrone mass (Sect.~\ref{sec:stellar};
$2.14^{+0.39}_{-0.56}\,\Msun$), and $M_2$ with the lower limit from the photocentre orbit
($M_2\ge1.76^{+0.28}_{-0.23}\,\Msun$, Table~\ref{tab:phys}). A companion of $1.8\,\Msun$ exceeds the Chandrasekhar mass, which supports the conclusion of \citet{esseldeurs2026}
that $\pi^1$\,Gru\,C is a main-sequence star (F6--F8) rather than a massive, hot white dwarf. The fitted
$A_f=0.08\pm0.04$ is consistent with such a companion, whereas $A_{f,H_p}=0.22\pm0.09$ may absorb residual
systematics of the Hipparcos abscissae.

\paragraph{CI\,Cyg.} This eclipsing symbiotic binary has an eclipse period of 855.25\,d \citep{kenyon1991}, and the
infrared radial velocities of the M giant yield a circular spectroscopic orbit with $\Porb=853.8\pm2.9$\,d
\citep{fekel2000}. Our solution, $\Porb=834^{+16}_{-15}$\,d and $e=0.19\pm0.13$, agrees within $1.3\sigma$
in period, and its eccentricity is consistent with a circular orbit ($P(e<0.05)=0.11$; Sect.~\ref{sec:ecc}).

\paragraph{HD\,191226.} The CORAVEL orbit of this star has $\Porb=1210\pm4$\,d and $e=0.19\pm0.02$
\citep{carquillat1998}. Our period ($1203^{+8}_{-7}$\,d) agrees, but our eccentricity ($0.07\pm0.04$) is lower by
$2.7\sigma$.

\paragraph{Gaia DR4 non-single-star catalogue.} The Gaia DR4 non-single-star (NSS) catalogue \citep{gaiadr4nssdoc,gaiadr4nss} is independent
of our analysis: it uses DR4 alone, without the Hipparcos data, and its solutions for our stars are Keplerian fits (solution types \texttt{Orbital} and \texttt{AstroSpectroSB1}) with a white jitter term, without a VIM or correlated-noise term. It lists
solutions for seven of our 18 orbits, and no astrometric orbit missed by our screening (App.~\ref{app:dr4q}). For CI\,Cyg, HD\,191226 and NQ\,Gem, its astrometric orbits ($\Porb=866\pm21$,
$1201\pm9$ and $1317\pm18$\,d; $e=0.14\pm0.16$, $0.10\pm0.04$ and $0.10\pm0.06$) agree with ours within $1.2\sigma$. For
CI\,Cyg and HD\,191226, the catalogue also gives spectroscopic orbits from the RVS radial velocities ($\Porb=879\pm7$ and
$1198\pm4$\,d) with $e=0.17\pm0.05$ and $0.150\pm0.011$. These more precise eccentricities show that both orbits are
slightly eccentric; for HD\,191226, our value is lower than the RVS one by $1.9\sigma$.

For the other four, the catalogue gives a different period: HD\,150922 ($1454\pm107$\,d), HQ\,Eri ($1865\pm252$\,d),
V496\,Car ($2082\pm397$\,d) and V1183\,Cyg ($5682\pm1158$\,d, combined with the RVS radial velocities). Refitted with our
model at these periods, all four fit the DR4 + Hipparcos data worse than our solutions, by $-2\Delta\ln L=97$, 485, 88
and 41. The first three periods are shorter than our periods by factors of 2.5--3.6, and that of HQ\,Eri is close to the
DR4 time span of this star (1933\,d): such orbits absorb the curvature of a longer one. The 1865\,d orbit of HQ\,Eri fits
the DR4 data ($\dBIC_{\rm DR4}=-193$), but its small photocentre orbit (0.45\,mas) cannot reproduce the Hipparcos
abscissae ($\dBIC_{\rm hip}=+475$); the 2082\,d orbit of V496\,Car requires $e=0.95$ and is also rejected by the
Hipparcos data ($\dBIC_{\rm hip}=+32$).

\paragraph{Gaia DR4 RVS epoch velocities.} Fourteen of our systems have at least 20 valid RVS epoch velocities, which
are not used in our astrometric fits. With the orbit fixed at the astrometric posterior, the velocity amplitude agrees within
$1.5\sigma$ with the semi-amplitude predicted from the astrometric orbit and the parallax for a dark companion for 12
of them (Appendix~\ref{app:rvs}, Table~\ref{tab:rvs}), which independently confirms the orbits and the companion
masses. CI\,Cyg exceeds the prediction by 27\%, as expected for its luminous companion, and EW\,Leo, with an ambiguous
period, falls short by a factor of two. The sign of the amplitude also decides between $\Omega$ and $\Omega+180^\circ$. A joint fit of the astrometry and
the radial velocities, which yields dynamical masses and luminosity ratios, will be presented in a forthcoming paper.

\subsection{The $e$--$\log_{10} \Porb$ diagram}
\label{sec:elogp}
\begin{figure*}
\centering
\includegraphics[width=0.92\textwidth]{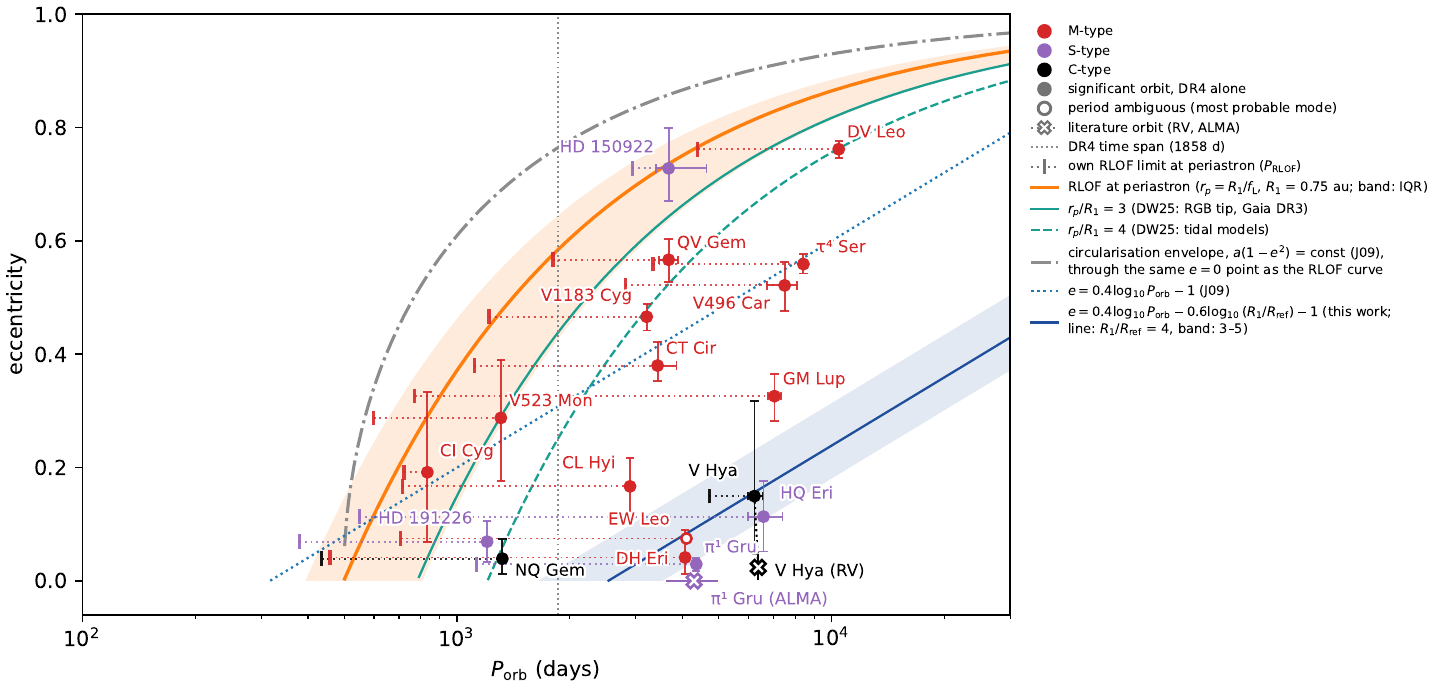}
\caption{Eccentricity--period diagram of the 18 AGB binaries with a Gaia DR4 orbital solution. Circles denote orbits
that are significant on DR4 alone (V\,Hya: with the Hipparcos data; Sect.~\ref{sec:signif}), and the open symbol the orbit of
EW\,Leo, whose period is ambiguous (most probable mode, without error bars); the colour indicates the chemical type.
The error bars give the 16--84\% range of the posterior within the most probable period mode. For each star, a short
vertical bar, connected to the star by a dotted line at the same eccentricity, marks the minimum period
$P_{\rm RLOF}$ at which it would fill its Roche lobe at periastron (Sect.~\ref{sec:roche}); a star must lie to the
right of its bar. Crosses indicate the independent orbits
derived from radial velocities \citep[V\,Hya;][]{planquart2024} and ALMA \citep[$\pi^1$\,Gru;][]{esseldeurs2026}. The
dotted vertical line marks the DR4 time span. The curves are computed for the median radius and masses of the 18
primaries ($R_1=0.75$\,au, $M_1=1.74\,\Msun$, $M_2=0.77\,\Msun$). Orange: Roche-lobe overflow at periastron (band:
interquartile range of $R_1$). Teal: constant periastron distance $r_p/R_1=3$ (solid) and 4 (dashed), the upper
envelopes of the Gaia DR3 red-giant binaries near the tip of the RGB and of the tidal models of
\citet{dewberry2025}, respectively. Grey dash-dotted: circularisation envelope of constant orbital angular momentum, $a(1-e^2)=$\,const (J09),
through the same $e=0$ point as the orange curve.
Dotted blue: $e=0.4\log_{10} \Porb -1$ (J09); solid dark blue: Eq.~(\ref{eq:line}) for $R_1/R_{\rm ref}=4$ (band: 3--5).}
\label{fig:elogp}
\end{figure*}

Figure~\ref{fig:elogp} shows the 18 orbital solutions in the $e$--$\log_{10} \Porb$ diagram, while Fig.~\ref{fig:full}
adds the other period modes and non-significant fits. The orbits fall into a short-period and a long-period group.
The four short-period systems ($\Porb=834$--1322\,d) have low eccentricities: CI\,Cyg ($e=0.19\pm0.13$),
HD\,191226 ($0.07\pm0.04$) and NQ\,Gem ($0.04^{+0.04}_{-0.03}$) are consistent with circular orbits, and V523\,Mon
($0.29^{+0.10}_{-0.11}$) is at most moderately eccentric.  The 14 long-period systems
($\Porb=2896$--10\,450\,d) have eccentricities from 0.03 ($\pi^1$\,Gru) to 0.76 (DV\,Leo): eight are significantly
eccentric ($e=0.33$--0.76; Sect.~\ref{sec:ecc}), CL\,Hyi ($e=0.17\pm0.05$) is marginally eccentric, and five
(DH\,Eri, EW\,Leo, $\pi^1$\,Gru, V\,Hya and HQ\,Eri) are consistent with circular orbits. Each star lies at a longer period than its own Roche limit at periastron, $P_{\rm RLOF}$
(Table~\ref{tab:phys}, Sect.~\ref{sec:phys}); CI\,Cyg,
HD\,150922 and V\,Hya do so by less than a factor of 1.35. Twelve orbits are located below the line
$e=0.4\log_{10} \Porb -1$, below which J09 found mainly post-interaction binaries (Sect.~\ref{sec:line}), and six
above it (CI\,Cyg, V523\,Mon, V1183\,Cyg, HD\,150922, QV\,Gem and DV\,Leo);
CI\,Cyg and V523\,Mon lie on the line within $1\sigma$, as do three of the orbits below it (CT\,Cir, V496\,Car and
$\tau^4$\,Ser).

The upper left part of the diagram, where short periods combine with high eccentricities, is empty, as for the K and
early M giants of J09 and the Gaia DR3 red-giant binaries of \citet{dewberry2025}, but at correspondingly longer
periods (Sect.~\ref{sec:j09}). What matters for the tides is not the period
but the separation in units of the stellar radius. The four short-period systems and V\,Hya, whose large radius gives
it $a/R_1=4.0$ despite its long period, have $a/R_1=2.7$--4.9 and small eccentricities, consistent with tidal
circularisation, whose rate scales as $(R_1/a)^8$, while Roche-lobe overflow at periastron excludes high
eccentricities at these separations. The other four low-eccentricity orbits ($\pi^1$\,Gru, EW\,Leo,
DH\,Eri and HQ\,Eri; $e=0.03$--0.11) have $a/R_1=6.4$--13.5, where the tides are $\sim$10--3000 times slower. Of these, only
$\pi^1$\,Gru ($e=0.030\pm0.012$) is tightly constrained to be nearly circular. Tides strong enough to circularise it at
$a/R_1=6.4$ would also have circularised our eccentric systems that nearly fill their Roche lobes at periastron; its
eccentricity was therefore probably small from the start, as concluded by \citet{esseldeurs2026}. How
tides, wind mass loss, mass transfer, the loss of orbital angular momentum and a possible interaction with a
circumbinary disc shape the orbits of the AGB binaries and of their descendants is discussed in
Sect.~\ref{sec:disc}.

\subsection{Companion masses and Roche-lobe filling}
\label{sec:phys}
Table~\ref{tab:phys} lists the stellar parameters, the dark-companion mass and the Roche-lobe filling factor at
periastron. The lower limits on $M_2$ range from 0.14 to 2.1\,$\Msun$. Three of them exceed the Chandrasekhar mass:
$\pi^1$\,Gru ($M_2\ge1.76\,\Msun$; dynamical mass $1.81\,\Msun$, Sect.~\ref{sec:lit}), $\tau^4$\,Ser ($1.90\,\Msun$) and V\,Hya ($2.12\,\Msun$). All three remain below the
initial mass of the AGB star (2.3, 2.2 and 2.7\,$\Msun$), which points to main-sequence companions that have not yet
evolved. On the mass alone, neutron stars cannot be excluded: they are dark, such that their mass would equal the
dark-companion mass. A neutron star would, however, require a progenitor of $\gtrsim$8\,$\Msun$ whose supernova left
an orbit of 10--20\,yr bound, and for V\,Hya and $\pi^1$\,Gru the companion is seen directly, in the ultraviolet
\citep{planquart2024} and at millimetre wavelengths \citep{homan2020}, respectively. For V\,Hya, our $\aph$ agrees with that of the radial-velocity orbit of \citet{planquart2024}, whose $\Porb$
and $\aph$ give $M_2\approx2.2\,\Msun$, consistent with the A-type main-sequence companion indicated by the ultraviolet
excess. For $\tau^4$\,Ser, scaling the flux of an A-type main-sequence star of $2\,\Msun$ to the $G$-band flux of the
AGB star gives $A_f\approx0.03$, consistent with the fitted $0.09\pm0.06$. 

At the other end, the dark-companion masses of
V523\,Mon ($0.14\pm0.03\,\Msun$), HD\,150922 ($0.29^{+0.06}_{-0.05}$), DH\,Eri ($0.44^{+0.07}_{-0.06}$) and CI\,Cyg
($0.49^{+0.13}_{-0.11}$) lie below the $\sim$0.5--0.6\,$\Msun$ of a carbon--oxygen white dwarf descending from an AGB
star. A white dwarf contributes no light in the $G$ band, so its mass would equal the dark-companion mass, whereas a
luminous companion would be even more massive. For V523\,Mon and HD\,150922, a carbon--oxygen white dwarf, whatever its mass, is
therefore excluded, and low-mass main-sequence stars (an M dwarf for V523\,Mon) are more likely; only a helium white
dwarf, stripped on the red giant branch, would have such a low mass. For DH\,Eri, an X-ray source \citep{ortiz2021},
and the symbiotic binary CI\,Cyg, a low-mass white dwarf remains possible within $1\sigma$.
HD\,150922 is a Tc-poor S star \citep{shetye2025}, which requires a white-dwarf companion. Its 0.29\,$\Msun$ is
exact on its nearly edge-on orbit ($i=82^\circ$) and too low for a carbon--oxygen white dwarf, such that the system
is probably a triple.

Table~\ref{tab:phys} also gives the filling factor at periastron, $\Phi=R_1/R_L(r_p)$, and the corresponding
minimum period without Roche-lobe overflow, $P_{\rm RLOF}=\Porb\,\Phi^{3/2}$ (Sect.~\ref{sec:roche}). Adopting the
photospheric radii, 15 of the 18 AGB stars fill only 19--62\% of their Roche lobe at periastron ($\Phi=0.19$--0.62).
Equivalently, their orbital periods are 2.0 to 12 times longer than $P_{\rm RLOF}$, since
$\Porb/P_{\rm RLOF}=\Phi^{-3/2}$. The other three are close to filling their Roche lobe at periastron: CI\,Cyg
($\Phi=0.91$), HD\,150922 (0.85) and V\,Hya (0.83). None of the 18 overflows it ($\Phi>1$) for its median
parameters, although for these three the posterior probability of overflow, $P(R_1>R_L)$, is 0.24--0.35. EW\,Leo is
detached in its most probable mode ($\Phi=0.31$), but would overflow its Roche lobe in its 2224\,d mode ($e=0.66$), which makes this mode unlikely. Using radii derived from
near-infrared diameters instead increases all filling factors by $\sim$15\%, but does not change their ranking.

\begin{table*}
\caption{Stellar parameters, companion masses and Roche-lobe filling at periastron.}
\label{tab:phys}
\centering\scriptsize
\setlength{\tabcolsep}{4pt}
\begin{tabular}{lcccccrc}
\toprule
Star & $M_1$ [$\Msun$] & $R_1$ [au] & $M_2$ (dark) [$\Msun$] & $R_1/R_L(r_p)$ & $P(R_1>R_L)$ & $P_{\rm RLOF}$ [d] & $P(e<0.05)$\\
\midrule
CI\,Cyg & 2.45 & 0.94 & $0.49^{+0.13}_{-0.11}$ & $0.91^{+0.26}_{-0.18}$ & 0.35 & 722 & 0.11 \\
HD\,191226 & 3.18 & 0.78 & $0.63^{+0.14}_{-0.12}$ & $0.46^{+0.07}_{-0.06}$ & 0.00 & 379 & 0.29 \\
V523\,Mon & 1.30 & 0.64 & $0.14^{+0.03}_{-0.03}$ & $0.60^{+0.14}_{-0.11}$ & 0.01 & 599 & 0.02 \\
NQ\,Gem & 1.77 & 0.66 & $0.84^{+0.09}_{-0.08}$ & $0.48^{+0.06}_{-0.05}$ & 0.00 & 435 & 0.62 \\
CL\,Hyi & 1.17 & 0.68 & $0.63^{+0.09}_{-0.08}$ & $0.39^{+0.05}_{-0.05}$ & 0.00 & 715 & 0.01 \\
V1183\,Cyg & 1.13 & 0.63 & $0.56^{+0.07}_{-0.06}$ & $0.53^{+0.07}_{-0.06}$ & 0.00 & 1218 & $<0.01$ \\
CT\,Cir & 1.91 & 0.81 & $1.04^{+0.16}_{-0.14}$ & $0.46^{+0.07}_{-0.06}$ & 0.00 & 1113 & $<0.01$ \\
HD\,150922 & 1.70 & 0.73 & $0.29^{+0.06}_{-0.05}$ & $0.85^{+0.24}_{-0.17}$ & 0.24 & 2941 & $<0.01$ \\
QV\,Gem & 4.39 & 1.11 & $1.06^{+0.19}_{-0.16}$ & $0.62^{+0.09}_{-0.08}$ & 0.00 & 1803 & $<0.01$ \\
DH\,Eri & 1.24 & 0.61 & $0.44^{+0.07}_{-0.06}$ & $0.23^{+0.03}_{-0.03}$ & 0.00 & 458 & 0.58 \\
EW\,Leo & 1.88 & 0.90 & $0.71^{+0.18}_{-0.14}$ & $0.31^{+0.05}_{-0.04}$ & 0.00 & 708 & 0.35 \\
$\pi^1$\,Gru & 2.14 & 1.29 & $1.76^{+0.28}_{-0.23}$ & $0.41^{+0.06}_{-0.06}$ & 0.00 & 1127 & 0.97 \\
V\,Hya & 1.84 & 2.61 & $2.12^{+0.55}_{-0.41}$ & $0.83^{+0.32}_{-0.22}$ & 0.28 & 4722 & 0.17 \\
HQ\,Eri & 1.31 & 0.64 & $0.63^{+0.13}_{-0.10}$ & $0.19^{+0.03}_{-0.02}$ & 0.00 & 549 & 0.15 \\
GM\,Lup & 1.23 & 0.57 & $1.14^{+0.15}_{-0.13}$ & $0.23^{+0.03}_{-0.03}$ & 0.00 & 771 & $<0.01$ \\
V496\,Car & 1.51 & 1.07 & $0.84^{+0.24}_{-0.19}$ & $0.52^{+0.11}_{-0.09}$ & 0.00 & 2816 & $<0.01$ \\
$\tau^4$\,Ser & 2.11 & 1.18 & $1.90^{+0.21}_{-0.19}$ & $0.54^{+0.06}_{-0.05}$ & 0.00 & 3335 & $<0.01$ \\
DV\,Leo & 1.42 & 0.68 & $1.08^{+0.21}_{-0.17}$ & $0.56^{+0.10}_{-0.08}$ & 0.00 & 4393 & $<0.01$ \\
\bottomrule
\end{tabular}
\tablefoot{$M_1$, $R_1$: SED and isochrone fit. $M_2$: dark companion ($\beta=0$),
a lower limit for a luminous companion. $\Phi=R_1/R_L(r_p)$: filling factor at periastron using \citet{eggleton1983},
median and 16--84\% range. $P_{\rm RLOF}$: minimum period without Roche-lobe overflow at periastron for the fitted
$e$ and masses (Sect.~\ref{sec:roche}). $R_1/R_L(r_p)$, $P(R_1>R_L)$ and $P_{\rm RLOF}$ use the posterior draws of
the most probable period mode. $P(e<0.05)$: posterior probability of a nearly circular orbit in that mode.}
\end{table*}

\section{Discussion}
\label{sec:disc}

\subsection{AGB binaries in the evolutionary sequence of J09}
\label{sec:j09}
In the framework of J09, the K and early M giants evolve, when they ascend the AGB, into thermally pulsing AGB stars such as
the Tc-rich (intrinsic) S stars and the long-period variables. J09 (their Sect.~2.3) argued that binaries with such a
primary should have long orbital periods, since the large stellar radius imposes a minimum period. Our results confirm
this expectation: no orbit is found below 800\,d and only four below 2000\,d. In terms of the evolution of the
primary, the AGB binaries thus extend the sequence K\,III $\rightarrow$ M\,III to its most evolved stage, along which
the minimum orbital period increases as the giant grows.

\paragraph{From K and M giants to AGB binaries.} The four short-period systems, with low eccentricities and
$a/R_1=2.7$--4.9, cannot descend from the circular K giants, whose periods are much shorter and which interact before
they reach the AGB, nor from circular M giants, which are nearly absent (J09). More likely, they were eccentric as K or M
giants and were circularised on the AGB itself, when the growing star approached its Roche lobe. The eight eccentric
long-period systems ($e=0.33$--0.76, $a/R_1=7.4$--18.7), in contrast, have kept the eccentricity that they had as K or
M giants. Of the low-eccentricity long-period systems, $\pi^1$\,Gru, the only one with a tightly constrained
eccentricity, was probably nearly circular from the start (Sect.~\ref{sec:elogp}). A K or M giant that is observed low on the RGB still has to reach the RGB tip, shrink during core-helium burning and expand again on the early and thermally pulsing AGB; its orbit is therefore shaped by the largest radii that it reaches, at the RGB tip and on the AGB, rather than by its present radius. Which process sets the boundary
between circularised and eccentric orbits is discussed below.

\paragraph{Periastron envelope versus circularisation envelope.} In the $e$--$\log_{10}\Porb$ diagram, a curve of
constant periastron distance, $\Porb^{2/3}(1-e)=\mathrm{const}$, marks the systems in which the giant just fills its
Roche lobe at periastron (Sect.~\ref{sec:roche}). Tidal circularisation conserves the total angular momentum; for a
pseudo-synchronously rotating giant with negligible spin angular momentum, the orbital angular momentum is conserved and
the system moves along the steeper curve $\Porb^{2/3}(1-e^2)=\mathrm{const}$ \citep{zahn1977,hut1981}, away from Roche-lobe filling
at periastron, such that it slows itself down. J09 found that both the K and the early M giants are bounded by a
periastron envelope, the 35 and 125\,$\Rsun$ envelopes ($r_p\approx78$ and 280\,$\Rsun$; Sect.~\ref{sec:intro}), which
thus trace the largest radius that the giants have reached (J09; \citealt{soker2000}). For the K giants, they showed
explicitly that the periastron envelope fits the data better than the circularisation envelope.

Which envelope bounds our AGB binaries? Since the stellar radii differ from star to star, we normalised each orbit
by the present radius of its AGB star, $R_1$ (Fig.~\ref{fig:envelope}). For our mass ratios ($M_1/M_2=0.9$--9), the
giant fills its Roche lobe at periastron at $r_p/R_1\approx1.8$--2.7 (2.1--2.6 for $M_1/M_2=1$--3, the band in
Fig.~\ref{fig:envelope}). The five smallest periastron distances, $r_p/R_1=2.1$--3.4, lie just outside the Roche limit
of each system ($\Phi=0.60$--0.91), and belong to both low-eccentricity and highly eccentric orbits: CI\,Cyg ($e=0.19$), HD\,150922 (0.73), V523\,Mon (0.29), QV\,Gem (0.57) and V\,Hya
(0.15). If tidal circularisation set the boundary of the sample, the right panel of Fig.~\ref{fig:envelope} would show
only circular orbits below a certain $a(1-e^2)$, and eccentric orbits only above it. This is not the case: V523\,Mon,
HD\,150922 and QV\,Gem have $a(1-e^2)=3.8$--$5.0\,R_1$, the same range as the nearly circular V\,Hya, HD\,191226 and
NQ\,Gem (3.9--4.9\,$R_1$). Within the limits of our small sample, which rest on these six systems, the AGB binaries are
therefore bounded by a periastron envelope, as are the K and M giants and the post-interaction systems of J09. Apart from
CI\,Cyg and HD\,150922, all have $r_p/R_1\ge3.0$ (median 4.6).

What sets this envelope? J09 did not normalise by the individual stellar radii: by construction, their envelopes
correspond to Roche-lobe filling at periastron by the largest radius reached in each population, $r_p/R_{\rm
max}\approx2.2$ for masses of 1.3 and 0.6\,$\Msun$ (the 35, 125 and 200\,$\Rsun$ envelopes of the K giants, the early M giants and the post-AGB, Ba and S stars, at
$r_p\approx78$, 280 and 450\,$\Rsun$), and do not give $r_p/R_1$ for the present radii. Such a comparison became possible with the Gaia DR3
red-giant binaries, whose upper envelope near the tip of the RGB lies at $r_p/R_1\approx3$ \citep{dewberry2025}, the
value that we find for the AGB binaries. \citet{dewberry2025} reproduced this envelope with tidal dissipation alone:
in their models, which follow the tidal response of the convective envelope (its fundamental mode, which approaches the
equilibrium tide at long periods, damped by turbulent viscosity) and the mass loss along the RGB, but neither internal
gravity waves in the radiative core nor mass transfer, the upper envelope stays at $r_p/R_1\approx4$ whatever the
radius, close to the observed value near the RGB tip. Since the tidal torque scales as $(R_1/a)^8$ and acts mostly near
periastron, an eccentric orbit whose periastron approaches a few stellar radii is circularised quickly, whereas orbits
with a larger $r_p/R_1$ keep their eccentricity. Roche-lobe filling at periastron ($r_p/R_1\approx1.8$--2.7) only sets the
limit below which the giant overflows its Roche lobe and mass transfer starts; the envelope at $r_p/R_1\approx3$, just outside it, is set by the tides.
Our AGB binaries thus follow the same tidal envelope as the red giants. Apart from HD\,150922 ($r_p/R_1=2.2$), the
eccentric long-period systems lie on or outside this envelope ($r_p/R_1=3.2$--11), which is why they kept their
eccentricity; of the low-eccentricity long-period systems, only V\,Hya is close enough to Roche-lobe filling for the
tides to have circularised its orbit. Two of the three systems closest to filling
their Roche lobe at periastron are known interacting binaries: V\,Hya ($\Phi=0.83$), with its jets and bipolar outflow
\citep{zhaogeisler2012,planquart2024}, and the symbiotic star CI\,Cyg ($\Phi=0.91$). DH\,Eri, although far from filling its Roche lobe ($\Phi=0.23$), is an X-ray source as well \citep{ortiz2021}, probably through accretion of the AGB wind by its companion.

In summary, the AGB binaries extend the sequence of J09 to its most evolved primaries. Like the red giants, they are
bounded by a periastron envelope at $r_p\approx3\,R_1$, consistent with tidal dissipation, and they already reach
the periastron distances that bound their descendants.

\subsection{AGB binaries as precursors of the post-interaction binaries}
\label{sec:desc}
J09 found that the post-AGB, Ba and Tc-poor S stars
occupy the same region of the $e$--$\log_{10}\Porb$ diagram as the early M giants, but could not decide between their
two scenarios (Sect.~\ref{sec:intro}) without AGB precursors; our late-type AGB binaries provide this missing
link. 

Every AGB star in a binary passes through the post-AGB phase before
its core becomes a white dwarf, but only the systems whose interaction produced a circumbinary disc are recognised as
post-AGB binaries, through the infrared excess of the disc. These have $\Porb=100$--3000\,d and mostly eccentric orbits
\citep{oomen2018,vanwinckel2025}. Wider systems, whose weaker interaction may not form a disc, are not singled out,
and their long orbits are hard to measure in the radial velocities of pulsating post-AGB stars; the absence of post-AGB
binaries above $\sim$3000\,d is therefore probably a selection effect. Conversely, the number of known post-AGB binaries
is large for a phase that lasts only $\sim$$10^3$--$10^4$\,yr. Their discs make them easy to recognise, and the
re-accretion of gas from the disc onto the post-AGB star can extend the phase by a factor of $\sim$2--10
\citep{oomen2019,martin2025}. The disc-bearing post-AGB binaries may thus be systems caught in the
act, in which the mass transfer is still ongoing, rather than systems in which it has ended. Recognised or not, all these systems end as a
white dwarf with a companion that, if polluted by the AGB star, is seen as a Ba, CH or extrinsic S star. The orbits of
these stars range from a few hundred days (e.g. 186\,d for the Ba/S star HD\,121447; J09) to
$\Porb\approx2\times10^4$\,d, with $e$ up to $\sim$0.9 \citep{jorissen2009,vanwinckel2025}.

The comparison with the descendants differs between our two period regimes (Sect.~\ref{sec:elogp}).
At long periods, the eight eccentric orbits coincide in period and eccentricity with the long-period part of the
Ba, CH and extrinsic S stars. Three of these eccentric systems have primaries of 230--250\,$\Rsun$ (QV\,Gem, V496\,Car
and $\tau^4$\,Ser). This implies that AGB stars grow beyond the 85--200\,$\Rsun$ of J09's second scenario, and beyond
the 200\,$\Rsun$ of their first, without circularising these long-period orbits. Since the Ba, CH and extrinsic S
stars went through the AGB interaction, as their pollution shows, and still have similar orbits, the long-period
orbits apparently change little during the rest of the AGB and the final interaction. This agrees with the Gaia DR3 binaries of main-sequence stars with white-dwarf companions at separations of about 1\,au, many of which are barium dwarfs polluted by their former AGB companion, also on eccentric orbits \citep{rekhi2026}, and with binary-evolution models of Ba-star progenitors, in which Roche-lobe overflow starts on eccentric orbits \citep{krynski2025}. Our data thus combine elements
of both scenarios of J09. As in the first, the short-period boundary of the descendants is set by AGB stars of
$\sim$200\,$\Rsun$ that fill their Roche lobe at periastron (Sect.~\ref{sec:j09}). As in the second, the
long-period orbits are inherited with little change, but without the early departure from the AGB that this scenario
required: the AGB stars grow beyond 200\,$\Rsun$ while their long-period orbits stay eccentric.

At short periods, the picture is different. Below $\sim$1400\,d, our AGB binaries have low eccentricities, whereas the
post-AGB, Ba, CH and extrinsic S binaries at these periods are mostly eccentric. Here, the orbits of the descendants
cannot simply be inherited from AGB binaries like ours: either their eccentricity was created or restored after our
AGB stage, or they descend from wider, eccentric AGB binaries whose orbits shrank. We favour the latter
(Sect.~\ref{sec:shortp}): models of the interaction with a circumbinary disc raise the eccentricity only to
$e\lesssim0.25$ \citep{oomen2020}, below the values of many post-AGB binaries, whereas our long-period AGB binaries already
reach $e=0.76$.

In both regimes, the eccentricity of the descendants is then already present on the AGB. The question therefore shifts
from how eccentricity is created to under which conditions it survives the last thermal pulses and the final
interaction: the long-period orbits must keep their eccentricity while the AGB stars still grow, and the wider,
eccentric progenitors of the short-period descendants must shrink without being circularised. We examine both with the
toy models of Sect.~\ref{sec:tidesagb}.

\subsection{Tides and wind along the remaining AGB}
\label{sec:tidesagb}
Whether our systems keep their orbital properties depends on the tides and the wind along the rest of the AGB,
during which the stars still grow by a factor of 1.8--6.6 in radius. To follow this evolution, we integrated the
orbit of each system along the remaining PARSEC + COLIBRI TP-AGB track of its primary (Appendix~\ref{app:tides}). The
evolution that we propose from these models is summarised in Fig.~\ref{fig:scheme}.
Detailed theoretical frameworks exist for both processes, but neither has yet been calibrated observationally for AGB
binaries. We therefore used toy models that adopt existing prescriptions and treat only their scaling as free. For
the tides, we used the equilibrium tide calibrated on red giants, scaled by a constant factor $\ft$; the dynamical tide
is negligible on the AGB \citep{esseldeurs2024}. For the wind--companion interaction, we used the fits to
hydrodynamical simulations, scaled by a factor $s_{\rm w}$. The two mainly act on different orbital elements: for a star in
pseudo-synchronous rotation whose spin angular momentum is negligible, the tide damps the eccentricity at constant
orbital angular momentum (with spin--orbit coupling, it also drains the orbit; Appendix~\ref{app:tides}), whereas the wind--companion interaction mainly changes the separation and leaves
the eccentricity almost unchanged. They are coupled through the steep dependence of the tide on $R_1/a$, such that an
orbit shrunk by the wind--companion interaction circularises faster.

In our toy model, the equilibrium tide follows the parametrised rate of \citet{verbunt1995},
$d\ln e/dt=-(\ft/t_{\rm c})(M_{\rm env}/M_1)\,q(1+q)(R_1/a)^8\,g(e)$, with $\ft$ an efficiency factor, $q=M_2/M_1$, $g(e)$ the eccentricity
dependence of \citet{hut1981} for pseudo-synchronous rotation normalised to $g(0)=1$, and
$t_{\rm c}=(M_{\rm env}R_1^2/L)^{1/3}\approx320$--490\,d the convective turnover time \citep[][Eq.~1]{verbunt1995}. The
value $\ft=1$ is the empirical calibration of \citet{verbunt1995} on K giants in open clusters, about ten times smaller
than our AGB stars. The theoretical prescription of \citet{esseldeurs2024} gives $\ft\approx0.1$--0.5 for AGB
primaries, and the red-giant binaries give no reason to assume $\ft>1$ on the AGB (Sect.~\ref{sec:j09}). We therefore
let our orbits decide and varied $\ft$ between 0.01 and 100 (Appendix~\ref{app:tides}).

For the wind, an isotropic outflow widens the orbit at constant eccentricity, but AGB winds are slow
($v_\infty/v_{\rm orb}\approx0.15$--1), such that part of the wind is accreted and the lost gas carries away more
angular momentum, which shrinks the orbit \citep[][and references therein]{saladino2018,saladino2019a,esseldeurs2026}.
The factor $s_{\rm w}$ scales this interaction from Bondi--Hoyle--Lyttleton accretion with an otherwise isotropic wind
($s_{\rm w}=0$) to the fits of \citet{saladino2019a} to their hydrodynamical simulations ($s_{\rm w}=1$; Appendix~\ref{app:tides}).

\subsubsection{Predicted evolution of our systems}
\label{sec:predict}
For $s_{\rm w}=1$, i.e. with the wind--companion interaction of the fits to hydrodynamical simulations and the observed
wind velocities (model w in Table~\ref{tab:tides}), the orbits of our systems shrink for any $\ft$ between 0.1 and 100: only HQ\,Eri, GM\,Lup and DV\,Leo
remain detached ($\Porb=2100$--9000\,d), and nine systems fill their Roche lobe in the last quarter of the remaining
TP-AGB, at $\Porb\approx1000$--4800\,d, although they fill less than 70\% of it at periastron today
(Sect.~\ref{sec:phys}). Before the onset of mass transfer, the tides circularise none of the eight eccentric orbits for
$\ft=0.1$, three for $\ft=0.3$, and six or seven for $\ft\ge1$ (Table~\ref{tab:tides}). Once mass transfer has started, tides are too slow to
circularise an orbit; mass transfer may remain stable for 5--10 of the 15 systems ($M_1/M_2\lesssim1.9$), whereas the five with
$M_1/M_2=3.9$--7 are expected to enter a common envelope, which shrinks the orbit to periods of hours to days
\citep{paczynski1976,ivanova2013,jones2017}. For $\ft=0.1$ (and $s_{\rm w}=1$), of the eight significantly eccentric orbits, four stay eccentric
above $\sim$3000\,d (GM\,Lup, V496\,Car, $\tau^4$\,Ser and DV\,Leo), two shrink to 1650--2430\,d while staying
eccentric (CT\,Cir and V1183\,Cyg), and two enter a common envelope despite their eccentricity because of their light
companions (HD\,150922 and QV\,Gem). The outcome for each of the 18 systems for these values is listed in Table~\ref{tab:outcomes}
and summarised as evolutionary channels in Fig.~\ref{fig:scheme}; the stability of the mass transfer and the dependence on $\ft$ and $s_{\rm w}$ are detailed in
Appendix~\ref{app:tides}.

\begin{figure*}
	\centering
	\includegraphics[width=0.85\textwidth]{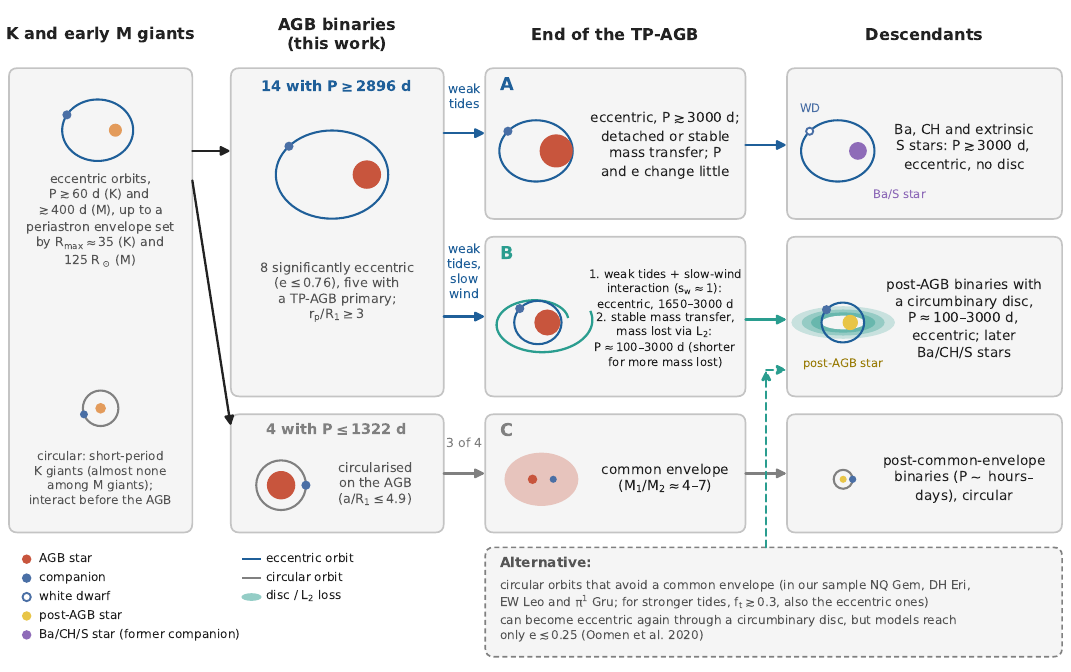}
	\caption{Schematic of the proposed orbital evolution from K and early M giants over AGB binaries to their descendants
		(Sects.~\ref{sec:j09}--\ref{sec:tidesagb}). The scheme is general; the numbers in the second column are those of our
		sample, and the outcome for each of our systems is given in Table~\ref{tab:outcomes}. Both groups of AGB binaries descend from eccentric
		giants; the short-period ones were circularised on the AGB. For weak tides ($\ft\lesssim0.1$), the eccentric
		long-period systems keep their eccentricity until the end of the TP-AGB, while the wind--companion interaction
		shrinks their orbits to $\sim$1650--9000\,d. (A) Those that stay above $\sim$3000\,d become the eccentric Ba, CH and
		extrinsic S stars, detached or after stable mass transfer, for any strength of the wind--companion interaction.
		(B) The shortest, which require the slow-wind interaction ($s_{\rm w}\approx1$), reach the periods of the post-AGB
		binaries with a circumbinary disc, $\Porb\approx100$--3000\,d, if part of the transferred mass is lost through the
		outer Lagrange point (Sect.~\ref{sec:shortp}). (C) Systems with light companions, including three of our four
		low-eccentricity short-period systems, enter a common envelope. Dashed: the alternative route for orbits that are circular
		before the mass transfer but avoid a common envelope (in our sample NQ\,Gem, DH\,Eri, EW\,Leo and $\pi^1$\,Gru), and,
		for stronger tides, also for the eccentric ones: eccentricity pumping by a circumbinary disc. Purely schematic; sizes
		and separations are not to scale.}
	\label{fig:scheme}
\end{figure*}

\subsubsection{What the descendants require: long-period systems}
\label{sec:longp}
Of our 14 long-period systems ($\Porb\ge2896$\,d), 12 have $e\ge0.05$ today, eight of them significantly. Their
descendants in the same period range, the Ba, CH and extrinsic S stars, are almost all eccentric (45 of the 47 above
2896\,d; \citealt{vanwinckel2025}, Fig.~2). In the toy models, 10--12 of our 14 systems remain eccentric until the end
of the AGB or the onset of mass transfer for $\ft\lesssim0.1$, but only three to eight for $\ft\ge0.3$, whatever the
wind--companion interaction (Table~\ref{tab:require}). The descendants thus require $\ft\lesssim0.1$, a tidal efficiency at the lower
end of the theoretical prediction of \citet{esseldeurs2024} for AGB stars ($\ft\approx0.1$--0.5) and about ten times
below the red-giant calibration, unless the models miss processes that keep or restore the eccentricity during
the final interaction, such as periastron mass transfer \citep{sepinsky2007} or the mass-transfer phase itself, which our orbital-evolution models do not follow. Eccentricity pumping by a circumbinary disc \citep{dermine2013,vos2015} is unlikely to act in
these systems: such discs are detected only around post-AGB binaries with $\Porb\lesssim3000$\,d, and in our wider
systems, with their weaker interaction, few or no discs are expected to form (Sect.~\ref{sec:desc}). For these weak
tides, the wind--companion interaction hardly affects the eccentricities and changes the periods only moderately, from a
median increase of $\sim$25\% for $s_{\rm w}=0$ to a decrease of 20--30\% for $s_{\rm w}=1$, such that most
systems remain long-period systems; the shortest shrink to $\sim$1650\,d. In all models,
most of the 14 systems avoid a common envelope, and their companions accrete $\sim$0.1\,$\Msun$ of AGB material.
Stable mass transfer, once it starts, does not shrink these orbits either: the donor soon becomes the less massive
star, after which the orbit widens (Appendix~\ref{app:tides}).

Our long-period AGB binaries, at 2896--10\,450\,d, can thus become the observed Ba, CH and extrinsic S stars, mostly
without a common envelope, for a tidal efficiency at the lower end of the theoretical predictions for AGB stars.

\subsubsection{What the descendants require: short-period systems}
\label{sec:shortp}
Our short-period systems have low eccentricities and small separations ($a/R_1\le4.9$; Sect.~\ref{sec:j09}). Apart from CI\,Cyg (834\,d), large
primaries ($R_1\ge200\,\Rsun$) are only found at $\Porb\gtrsim3700$\,d, not because of a detection limit
(Sect.~\ref{sec:why}), but because they fill their Roche lobe at periastron below $\sim$700--2100\,d ($e=0$--0.4).
In the toy models, the tides circularise our short-period systems before they fill their Roche lobe even for
$\ft\approx0.1$, since they act at $a/R_1\le4.9$. Moreover, CI\,Cyg, HD\,191226 and V523\,Mon ($M_1/M_2\approx5$--7) are expected to enter a common envelope
(Table~\ref{tab:outcomes}).
Our short-period systems are thus more likely progenitors of short-period post-common-envelope binaries than of the
eccentric post-interaction binaries.

The eccentric post-interaction binaries below $\sim$1400\,d more likely descend from wider, eccentric AGB binaries.
Weak tides ($\ft\lesssim0.1$) keep their eccentricity until the onset of mass transfer: with $s_{\rm w}=1$, CT\,Cir and
V1183\,Cyg shrink to 1650 and 2430\,d while keeping $e=0.09$ and 0.39, and may then transfer mass stably
($M_1/M_2=1.2$--1.6). Stable mass transfer alone, however, widens these orbits again (Sect.~\ref{sec:longp}). Shorter
periods require that part of the transferred mass leaves the system with a high specific angular momentum, through the
outer Lagrange point or a circumbinary ring. The fraction lost in this way sets the final period: post-AGB binaries at
$\sim$1500--3000\,d need little or no such loss, whereas the shortest periods, down to $\sim$100\,d for systems such as
NQ\,Gem that start the mass transfer at a shorter period, require a large fraction of the transferred mass to leave the
system (Appendix~\ref{app:tides}, Table~\ref{tab:outcomes}). Such a mass loss also offers a natural origin for the circumbinary discs that are found around
post-AGB binaries in this period range \citep{oomen2018,vanwinckel2025}. These discs contain only
$10^{-4}$--$10^{-1}\,\Msun$ of gas \citep{bujarrabal2013,gallardocava2021,gallardocava2025}, and in several systems
most of the nebular mass is in an expanding outflow \citep{gallardocava2021}. Most of the mass lost through the outer
Lagrange point would thus have left the system. Whether the eccentricity survives this phase is not known
(Appendix~\ref{app:tides}).

Alternatively, circularised systems that avoid a common envelope can regain an eccentricity after the AGB through the
interaction with a circumbinary disc \citep{dermine2013,vos2015}. Our models contain such systems: NQ\,Gem, DH\,Eri,
EW\,Leo and $\pi^1$\,Gru are circular at the onset of mass transfer, which is stable (DH\,Eri, $\pi^1$\,Gru) or marginal (NQ\,Gem, EW\,Leo).
To reach the periods of the post-AGB binaries, most of them also need the angular-momentum loss described above. Moreover, models of the
disc--binary interaction raise the eccentricity only to $e\lesssim0.25$, below the values observed in many post-AGB
binaries; \citet{oomen2020} therefore suggested that these binaries were already eccentric when their strong
interaction ended. Our observations support this suggestion: the eccentricity is present on the AGB, and weak tides
let it survive.

This route also offers a simple answer to a long-standing puzzle. The post-AGB binaries must have interacted, yet
their periods, $10^2$--$10^4$\,d, are much longer than those left by a common envelope, which shrinks the orbit to
periods of hours to days, and their orbits are mostly eccentric. They can descend from AGB binaries such as ours that
avoid a common envelope and keep their eccentricity, without additional eccentricity-pumping mechanisms. We do not
exclude a common envelope for some systems or eccentricity pumping by a circumbinary disc, but this route requires no
ingredients beyond the eccentricity that we observe on the AGB, weak tides, the wind--companion interaction and mass
loss through the outer Lagrange point (Fig.~\ref{fig:scheme}).

\subsection{The line $e=0.4\log_{10} \Porb -1$ for AGB primaries}
\label{sec:line}
Below the line $e=0.4\log_{10} \Porb -1$, J09 found predominantly post-interaction systems, with companion masses peaking at
0.6\,$\Msun$. Among the 12 AGB binaries located below this line, two groups stand out. HD\,191226 (an
S-type star with $M_2\ge0.63\,\Msun$) and NQ\,Gem (a C-type star with CH bands, $M_2\ge0.84\,\Msun$) are short-period,
low-eccentricity systems with companion masses typical of white dwarfs, as J09 would predict. HD\,191226 is indeed a
Tc-poor, extrinsic S star, whose white-dwarf companion has been detected in the ultraviolet \citep{carquillat1998};
NQ\,Gem is a candidate extrinsic star, for which Tc has not been measured. At a longer period, the Tc-poor S star
HQ\,Eri \citep{vaneck2017} also has a companion mass compatible with a white dwarf ($M_2\ge0.63\,\Msun$). In contrast,
$\tau^4$\,Ser ($M_2\ge1.9\,\Msun$, on the line within $1\sigma$), V\,Hya ($M_2\ge2.1\,\Msun$) and
$\pi^1$\,Gru ($M_2=1.8\,\Msun$) lie below the line with companions that are too massive for white dwarfs; for
GM\,Lup ($M_2\ge1.14\,\Msun$), a massive white dwarf cannot be excluded. For AGB primaries, the region below the line is therefore
not reserved for post-interaction systems. The low-eccentricity systems ($e\le0.15$) nevertheless stand out by chemical type: five of the seven (HD\,191226, NQ\,Gem, HQ\,Eri, $\pi^1$\,Gru and V\,Hya) are S or C stars, either extrinsic, with a (probable) white-dwarf companion, or intrinsic, with a primary on the TP-AGB, and DH\,Eri is an X-ray source, whereas the eight eccentric systems are all M stars, apart from the Tc-poor S star HD\,150922, which has the weakest ZrO bands of its class (Sect.~\ref{sec:phys}). The luminosities of both groups ($\log_{10}L/L_\odot=3.3$--4.1 and 3.3--4.0, medians 3.6 and 3.5) are, however, similar, such that this difference does not simply reflect a more advanced evolutionary stage of the primary. A plausible explanation is that the line was calibrated on K giants,
whereas AGB radii are three to five times larger, such that tidal interaction and periastron interaction operate at
correspondingly longer orbital periods.

What line would our data give? With 18 orbits and no independent identification of the post-interaction systems
among them, we cannot calibrate it empirically, but we can test this explanation. If the line reflects interactions
that depend on $a/R_1$, it should move to longer periods as $\Porb\propto R_1^{3/2}$:
\begin{equation}
e=0.4\log_{10}\Porb-0.6\log_{10}\left(R_1/R_{\rm ref}\right)-1,
\label{eq:line}
\end{equation}
with $\Porb$ in days and $R_{\rm ref}$ the typical radius of the giants of J09. For AGB radii three to five times
larger, $e\approx0.4\log_{10}\Porb-1.35$ ($\pm0.07$), which reaches $e=0$ at $\Porb\approx1600$--3500\,d instead of
316\,d. Only $\pi^1$\,Gru, whose companion is a main-sequence star, lies significantly below this line, by 0.08 in $e$ (DH\,Eri, EW\,Leo, V\,Hya and HQ\,Eri lie 0.02--0.07 below it, within $1.2\sigma$), at the edge of
the band for $R_1/R_{\rm ref}=3$--5. HD\,191226 and NQ\,Gem, below the original line, lie above the shifted one: at
their short periods, a circular orbit is expected from tides alone (Sect.~\ref{sec:elogp}), and only their companion
masses still point to white dwarfs. Within the uncertainties, the J09 line thus applies to AGB primaries once it is
scaled with the stellar radius. DH\,Eri, nearly circular at 4065\,d, lies in the long-period, low-eccentricity region
that J09 found to be populated by post-interaction systems; its dark-companion mass of 0.44\,$\Msun$ allows either a
low-mass white dwarf or a low-mass main-sequence companion. Its X-ray emission comes from a plasma of $\sim$45\,MK ($L_{\rm X}\approx10^{31}$\,erg\,s$^{-1}$), too hot for a corona and attributed to accretion onto a compact companion \citep{ortiz2021}, which favours the white dwarf.

\subsection{What the red noise reveals about surface convection}
\label{sec:rednoise}
The noise parameters fitted for every star also provide the first population-wide view of
convection-induced photocentre motion in AGB stars (Fig.~\ref{fig:rednoise}). We used the single-star fits of the
598 stars without an orbit, acceleration, jerk or variability-induced motion in DR4, since in the
other stars the noise partly absorbs the orbital motion. For 491 of them, $\sigma_{\rm conv}$ differs from zero by more than $3\sigma$. The correlation time is not resolved:
$\tau_{\rm conv}$ is mostly at or close to the lower bound of 20\,d (Appendix~\ref{app:rednoise}). This is consistent with the lifetimes of several weeks of the dominant convective cells inferred from
radiation-hydrodynamic simulations and from the ALMA monitoring of R\,Dor
\citep{beguin2024,vlemmings2024}, which are shorter than the median interval of 39\,d between Gaia visits.

The amplitude of the photocentre motion is $\sigma_{\rm conv}=0.10^{+0.17}_{-0.05}$\,mas (median and 16--84\%
range), or $0.08^{+0.08}_{-0.04}$\,au at the distance of the stars. Expressed in units of the photospheric radius,
$\sigma_{\rm conv}/R_1=0.06^{+0.06}_{-0.02}$. This is comparable to the values of 0.04 and 0.15 that follow from
the predictions of Paper~II for $\pi^1$\,Gru and V\,Hya, which were based on the radiation-hydrodynamic simulations of
\citet{chiavassa2018} and \citet{beguin2024}. For the benchmark $\pi^1$\,Gru, the fit including the orbit yields
$\sigma_{\rm conv}=0.43$\,mas, close to the value of 0.38\,mas predicted in Paper~II from the relation of
\citet{beguin2024}. In angular units, $\sigma_{\rm conv}$ increases with the angular diameter of the star, as expected if
the photocentre displacement is a fraction of the stellar disc. At a given angular size, it correlates most strongly
with the pulsation amplitude, measured from the DR4 epoch photometry: $\sigma_{\rm conv}/R_1$ increases from 0.03 for
amplitudes below 0.2\,mag to 0.12 above 2\,mag, but does not depend on the luminosity, the pulsation period or, at a given amplitude, on the chemical
type (Appendix~\ref{app:rednoise}, Fig.~\ref{fig:rednoise}). This may reflect the larger surface-brightness contrasts created by pulsation-driven shocks in Mira
variables.

Part of the noise is, however, instrumental: the white jitter, which cannot arise from convection, also correlates
strongly with the amplitude. This suggests residual calibration errors, i.e. systematic effects that are not
included in the formal uncertainties of the centroids and that depend on the magnitude and colour of the source, both
of which vary over the pulsation cycle. The most obvious of these, the chromatic shift left because the centroids are
corrected with a single effective wavenumber per source, is present in many large-amplitude stars, but does not
absorb the red noise: with an additional colour term, $\sigma_{\rm conv}$ changes by less than 10\% for 95\% of the
stars, and its correlation with the amplitude is unchanged (Appendix~\ref{app:rednoise}). Other calibration errors
that depend on the magnitude cannot be excluded.

\section{Conclusions}
\label{sec:concl}
We applied the red-noise VIMO retrieval framework of Paper~II to the Gaia DR4 epoch astrometry of 635 AGB stars,
combined with the Hipparcos abscissae, and derived 18 orbital solutions. What these AGB binaries add can be summarised as
follows.

\emph{(i) The missing stage is observed.} These are the first orbits of a sizeable sample of binaries with an AGB
primary, the stage between the K and early M giants and the post-AGB, Ba and extrinsic S binaries in the sequence of
J09. The dark-companion masses, lower limits for luminous companions, range from 0.14 to 2.1\,$\Msun$; three
exceed the Chandrasekhar mass and therefore point to main-sequence companions. For
V\,Hya, the posterior agrees with the radial-velocity orbit; for $\pi^1$\,Gru, the joint fit with the ALMA astrometry
yields dynamical masses of around $1.8\,\Msun$ for both stars. For 12 of the 14 systems with Gaia RVS epoch
velocities, the velocity amplitude agrees with that predicted from the astrometric orbit and the parallax, which
independently confirms the orbits and the companion masses.

\emph{(ii) Eccentricity is already present on the AGB.} Eight orbits, with $\Porb=3210$--10\,450\,d, are eccentric
at high confidence, with $e$ up to 0.76; five of them have a primary on the TP-AGB. This is the first sample of
binaries that are still eccentric late on the AGB. They already occupy the region of the $e$--$\log_{10}\Porb$
diagram of their descendants. The open question is therefore no longer how the eccentricity is created, but under which
conditions it survives the last thermal pulses and the final interaction.

\emph{(iii) An empirical test of tides on the AGB.} We followed the further evolution of these systems with
orbital-evolution models. They use the observed wind velocities and the wind--companion interaction of the fits to
hydrodynamical simulations ($s_{\rm w}=1$). This interaction shrinks the orbits, and most systems fill their Roche
lobe near the end of the AGB, at $\Porb\approx1000$--4800\,d. Before they do, the equilibrium tide circularises none
of the eight eccentric orbits for $\ft=0.1$, three for $\ft=0.3$, and six or seven for $\ft\ge1$, the red-giant
calibration. The eccentric orbits of the descendants, almost all Ba, CH and extrinsic S stars above $\sim$2900\,d,
require $\ft\lesssim0.1$. This is at the lower end of the theoretical predictions for AGB stars ($\ft\approx0.1$--0.5;
Appendix~\ref{app:tides}). Most of our long-period systems
then avoid a common envelope, and stable mass transfer keeps their periods long. The strength of the wind--companion
interaction hardly affects the eccentricities, but sets the final periods. Testing it requires an unbiased period
distribution of the descendants, whereas the present one is shaped by the selection effects of radial-velocity
surveys.

\emph{(iv) A simple route to the eccentric short-period descendants.} Our short-period AGB binaries have low
eccentricities, and three of the four are expected to enter a common envelope. The eccentric post-interaction binaries
below $\sim$1400\,d more likely descend from wider, eccentric AGB binaries that keep their eccentricity for weak
tides. Stable mass transfer alone widens their orbits. Shorter periods require that a substantial fraction of the
transferred mass leaves the system through the outer Lagrange point (Appendix~\ref{app:tides}), which may also form
the circumbinary discs of post-AGB binaries.
This route needs only the eccentricity that we observe on the AGB. It avoids a common envelope, which would leave a
circular orbit of hours to days, and it does not require eccentricity pumping, which in models does not exceed
$e\approx0.25$ \citep{oomen2020}.

\emph{(v) The same boundary as on the RGB.} None of the AGB stars overflows its Roche lobe at periastron. The sample
is bounded by a periastron envelope at $r_p/R_1\approx3$, as are the RGB binaries. The line $e=0.4\log_{10}\Porb-1$ of J09 applies to
AGB primaries once it is shifted in proportion to $R_1^{3/2}$, i.e. $e\approx0.4\log_{10}\Porb-1.35$
(Eq.~\ref{eq:line}).

\emph{(vi) Convection-induced photocentre motion.} The correlated-noise model, needed to recover the orbits, also
yields the first population-wide measurement of this motion, detected in 491 of the 598 single stars: its amplitude is
typically 6\% of the photospheric radius, as predicted by radiation-hydrodynamic simulations, its correlation time
below 75\,d for 92\% of the stars, and it increases with the pulsation amplitude.

Gaia DR5, with its twice longer baseline, will remove most of the remaining period ambiguities and enlarge the
sample of AGB binaries, in particular at long periods, allowing both the tidal efficiency and the wind--companion
interaction on the AGB to be calibrated with much greater accuracy.

\section*{Data availability}
The fit outcome for all 635 AGB stars (Appendix~\ref{app:online}) is available at the CDS via anonymous ftp to
cdsarc.cds.unistra.fr or via \url{https://cdsarc.cds.unistra.fr/viz-bin/cat/J/A+A/...}, and on
Zenodo together with the fits of the epoch astrometry and the figures of the orbital evolution of all systems (DOI to
be provided).

\begin{acknowledgements}
LD and ME acknowledge support from the FWO grant G0B3823N, the FWO grant G099720N, the KU Leuven Methusalem SOUL grant METH/24/012 and from the European Research Council (ERC) under the Horizon Europe programme (Advanced Grant agreement N101263603: SOPHIA);  
JDR from the BELgian Federal Science Policy Office (BELSPO) for the provision of financial support in the framework of the PRODEX Programme of the European Space Agency (ESA) under contract number 4000151081; 
ES from  the ANR Unlock-pfactor (ANR-23-CE31-0009);
PK from the European Research Council (ERC) under the European Union’s Horizon 2020 research and innovation program (grant agreement No. 951549 - UniverScale) and from the Polish-French Marie Skłodowska-Curie and Pierre Curie Science Prize awarded by the Foundation for Polish Science; 
and KD from  the Project de Recherches grant T.0115.23 from the FRS-F.N.R.S. (Belgium), an Action de Recherche Concert\'ee from the Universit\'e Libre de Bruxelles and the ESA/PRODEX Gaia-Belgium projects funded by the Belgian Science Policy Office (Belspo) under references PEA 4000140453 and 4000150989.
 While partially funded by the European Union, views and opinions expressed are however those of the author(s) only and do not necessarily reflect those of the European Union or the European Research Council. Neither the
European Union nor the granting authority can be held responsible for them. 
This work has made use of data from the European Space Agency (ESA) mission Gaia
(\url{https://www.cosmos.esa.int/gaia}), processed by the Gaia Data Processing and Analysis Consortium (DPAC,
\url{https://www.cosmos.esa.int/web/gaia/dpac/consortium}). Funding for the DPAC has been provided by national
institutions, in particular the institutions participating in the Gaia Multilateral Agreement. This research has made use
of the SIMBAD database and the VizieR catalogue access tool, operated at CDS, Strasbourg, France.
\end{acknowledgements}

\bibliographystyle{aa}

\begin{thebibliography}{}
\bibitem[Arenou et al.(2026a)]{gaiadr4nssdoc} Arenou, F., et al. 2026a, Gaia DR4 documentation, Chapter 11: Non-single stars, European Space Agency; Gaia Data Processing and Analysis Consortium, \url{https://gea.esac.esa.int/archive/documentation/GDR4/Data_analysis/chap_cu4nss/index.html}
\bibitem[Arenou et al.(2026b)]{gaiadr4nss} Arenou, F., Panuzzo, P., Leclerc, N., et al. 2026b, A\&A, in press 
\bibitem[B\'eguin et al.(2024)]{beguin2024} B\'eguin, E., Chiavassa, A., Ahmad, A., Freytag, B., \& Uttenthaler, S. 2024, A\&A, 690, A125
\bibitem[Brandt et al.(2021)]{brandt2021htof} Brandt, G. M., Michalik, D., Brandt, T. D., et al. 2021, AJ, 162, 230
\bibitem[Bressan et al.(2012)]{bressan2012} Bressan, A., Marigo, P., Girardi, L., et al. 2012, MNRAS, 427, 127
\bibitem[Buchner(2016)]{buchner2016} Buchner, J. 2016, Statistics and Computing, 26, 383
\bibitem[Buchner(2021)]{buchner2021} Buchner, J. 2021, JOSS, 6, 3001
\bibitem[Bujarrabal et al.(2013)]{bujarrabal2013} Bujarrabal, V., Alcolea, J., Van Winckel, H., Santander-Garc\'{\i}a, M., \& Castro-Carrizo, A. 2013, A\&A, 557, A104
\bibitem[Carquillat et al.(1998)]{carquillat1998} Carquillat, J. M., Jorissen, A., Udry, S., \& Ginestet, N. 1998, A\&AS, 131, 49
\bibitem[Cantat-Gaudin \& Brandt(2021)]{cantatgaudin2021} Cantat-Gaudin, T. \& Brandt, T. D. 2021, A\&A, 649, A124
\bibitem[Chiavassa et al.(2018)]{chiavassa2018} Chiavassa, A., Freytag, B., \& Schultheis, M. 2018, A\&A, 617, L1
\bibitem[Cioni et al.(2000)]{cioni2000} Cioni, M.-R. L., van der Marel, R. P., Loup, C., \& Habing, H. J. 2000, A\&A, 359, 601
\bibitem[Decin et al.(2020)]{decin2020} Decin, L., Montarg\`es, M., Richards, A. M. S., et al. 2020, Science, 369, 1497
\bibitem[Decin(2021)]{decin2021} Decin, L. 2021, ARA\&A, 59, 337
\bibitem[Decin et al.(2026)]{decin2026} Decin, L., Sivkova, K., Kervella, P., Chiavassa, A., \& Beguin, E. 2026, A\&A, in press (Paper~II)
\bibitem[Delisle et al.(2020)]{delisle2020} Delisle, J.-B., Hara, N., \& S\'egransan, D. 2020, A\&A, 638, A95
\bibitem[Delisle \& S\'egransan(2022)]{delisle2022} Delisle, J.-B. \& S\'egransan, D. 2022, A\&A, 667, A172
\bibitem[Dermine et al.(2013)]{dermine2013} Dermine, T., Izzard, R. G., Jorissen, A., \& Van Winckel, H. 2013, A\&A, 551, A50
\bibitem[Dewberry \& Wu(2025)]{dewberry2025} Dewberry, J. W. \& Wu, Y. 2025, ApJ, 984, 137
\bibitem[Eggleton(1983)]{eggleton1983} Eggleton, P. P. 1983, ApJ, 268, 368
\bibitem[Doan et al.(2017)]{doan2017} Doan, L., Ramstedt, S., Vlemmings, W. H. T., et al. 2017, A\&A, 605, A28
\bibitem[Duguid et al.(2020)]{duguid2020} Duguid, C. D., Barker, A. J., \& Jones, C. A. 2020, MNRAS, 491, 923
\bibitem[Esseldeurs et al.(2024)]{esseldeurs2024} Esseldeurs, M., Mathis, S., \& Decin, L. 2024, A\&A, 690, A266
\bibitem[Esseldeurs et al.(2026)]{esseldeurs2026} Esseldeurs, M., Decin, L., De Ridder, J., et al. 2026, Nature Astronomy, 10, 124
\bibitem[ESA(1997)]{esa1997} ESA 1997, The Hipparcos and Tycho Catalogues, ESA SP-1200 (Noordwijk: ESA)
\bibitem[Fekel et al.(2000)]{fekel2000} Fekel, F. C., Joyce, R. R., Hinkle, K. H., \& Skrutskie, M. F. 2000, AJ, 119, 1375
\bibitem[Gaia Collaboration et al.(2016)]{gaia2016} Gaia Collaboration, Prusti, T., de Bruijne, J. H. J., et al. 2016, A\&A, 595, A1
\bibitem[Gaia Collaboration et al.(2026)]{gaiadr4} Gaia Collaboration, Brown, A., \& Vallenari, A. 2026, A\&A, submitted 
\bibitem[Gallardo Cava et al.(2021)]{gallardocava2021} Gallardo Cava, I., G\'omez-Garrido, M., Bujarrabal, V., et al. 2021, A\&A, 648, A93
\bibitem[Gallardo Cava et al.(2025)]{gallardocava2025} Gallardo Cava, I., Alcolea, J., Van Winckel, H., et al. 2025, A\&A, in press (arXiv:2511.23348)
\bibitem[Ge et al.(2020)]{ge2020} Ge, H., Webbink, R. F., Chen, X., \& Han, Z. 2020, ApJ, 899, 132
\bibitem[Guerrero et al.(2024)]{guerrero2024} Guerrero, M. A., Montez, R., Jr., Ortiz, R., et al. 2024, A\&A, 689, A62
\bibitem[Hadjidemetriou(1963)]{hadjidemetriou1963} Hadjidemetriou, J. D. 1963, Icarus, 2, 440
\bibitem[Halbwachs et al.(2023)]{halbwachs2023} Halbwachs, J.-L., Pourbaix, D., Arenou, F., et al. 2023, A\&A, 674, A9
\bibitem[Hjellming \& Webbink(1987)]{hjellming1987} Hjellming, M. S. \& Webbink, R. F. 1987, ApJ, 318, 794
\bibitem[Homan et al.(2020)]{homan2020} Homan, W., Montarg\`es, M., Pimpanuwat, B., et al. 2020, A\&A, 644, A61
\bibitem[Hurley et al.(2002)]{hurley2002} Hurley, J. R., Tout, C. A., \& Pols, O. R. 2002, MNRAS, 329, 897
\bibitem[Hurley et al.(2000)]{hurley2000} Hurley, J. R., Pols, O. R., \& Tout, C. A. 2000, MNRAS, 315, 543
\bibitem[Hut(1981)]{hut1981} Hut, P. 1981, A\&A, 99, 126
\bibitem[Ivanova et al.(2013)]{ivanova2013} Ivanova, N., Justham, S., Chen, X., et al. 2013, A\&ARv, 21, 59
\bibitem[Jones \& Boffin(2017)]{jones2017} Jones, D. \& Boffin, H. M. J. 2017, Nature Astronomy, 1, 0117
\bibitem[Jorissen \& Frankowski(2008)]{jorissen2008} Jorissen, A. \& Frankowski, A. 2008, in AIP Conf. Ser., 1057, 1
\bibitem[Jorissen et al.(2009)]{jorissen2009} Jorissen, A., Frankowski, A., Famaey, B., \& Van Eck, S. 2009, A\&A, 498, 489 (J09)
\bibitem[Jermyn et al.(2023)]{jermyn2023} Jermyn, A. S., Bauer, E. B., Schwab, J., et al. 2023, ApJS, 265, 15
\bibitem[Kenyon et al.(1991)]{kenyon1991} Kenyon, S. J., Oliversen, N. A., Miko{\l}ajewska, J., et al. 1991, AJ, 101, 637
\bibitem[Kervella et al.(2019)]{kervella2019} Kervella, P., Arenou, F., Mignard, F., \& Th\'evenin, F. 2019, A\&A, 623, A72
\bibitem[Kervella et al.(2004)]{kervella2004} Kervella, P., Th\'evenin, F., Di Folco, E., \& S\'egransan, D. 2004, A\&A, 426, 297
\bibitem[Kervella et al.(2022)]{kervella2022} Kervella, P., Arenou, F., \& Th\'evenin, F. 2022, A\&A, 657, A7
\bibitem[Knapp et al.(1997)]{knapp1997} Knapp, G. R., Jorissen, A., \& Young, K. 1997, A\&A, 326, 318
\bibitem[Krynski et al.(2025)]{krynski2025} Krynski, P., Siess, L., Jorissen, A., \& Davis, P. J. 2025, A\&A, 697, A179
\bibitem[Kroupa(2001)]{kroupa2001} Kroupa, P. 2001, MNRAS, 322, 231
\bibitem[Lebzelter et al.(2023)]{lebzelter2023} Lebzelter, T., Mowlavi, N., Lecoeur-Taibi, I., et al. 2023, A\&A, 674, A15
\bibitem[Lindegren et al.(2018)]{lindegren2018} Lindegren, L., Hern\'andez, J., Bombrun, A., et al. 2018, A\&A, 616, A2
\bibitem[Lindegren et al.(2021a)]{lindegren2021a} Lindegren, L., Klioner, S. A., Hern\'andez, J., et al. 2021a, A\&A, 649, A2
\bibitem[Lindegren et al.(2021b)]{lindegren2021} Lindegren, L., Bastian, U., Biermann, M., et al. 2021b, A\&A, 649, A4
\bibitem[Lucy \& Sweeney(1971)]{lucy1971} Lucy, L. B. \& Sweeney, M. A. 1971, AJ, 76, 544
\bibitem[Marigo et al.(2017)]{marigo2017} Marigo, P., Girardi, L., Bressan, A., et al. 2017, ApJ, 835, 77
\bibitem[Martin et al.(2025)]{martin2025} Martin, K., De Marco, O., Kamath, D., Oomen, G.-M., \& Van Winckel, H. 2025, PASA, 42, e075
\bibitem[Millan-Gabet et al.(2005)]{millangabet2005} Millan-Gabet, R., Pedretti, E., Monnier, J. D., et al. 2005, ApJ, 620, 961
\bibitem[Moe \& Di Stefano(2017)]{moe2017} Moe, M. \& Di Stefano, R. 2017, ApJS, 230, 15
\bibitem[Olofsson et al.(2002)]{olofsson2002} Olofsson, H., Gonz\'alez Delgado, D., Kerschbaum, F., \& Sch\"oier, F. L. 2002, A\&A, 391, 1053
\bibitem[Oomen et al.(2018)]{oomen2018} Oomen, G.-M., Van Winckel, H., Pols, O., et al. 2018, A\&A, 620, A85
\bibitem[Oomen et al.(2019)]{oomen2019} Oomen, G.-M., Van Winckel, H., Pols, O., \& Nelemans, G. 2019, A\&A, 629, A49
\bibitem[Oomen et al.(2020)]{oomen2020} Oomen, G.-M., Pols, O., Van Winckel, H., \& Nelemans, G. 2020, A\&A, 642, A234
\bibitem[Ortiz \& Guerrero(2021)]{ortiz2021} Ortiz, R. \& Guerrero, M. A. 2021, ApJ, 912, 93
\bibitem[Paczy{\'n}ski(1976)]{paczynski1976} Paczy{\'n}ski, B. 1976, in IAU Symp. 73, Structure and Evolution of Close Binary Systems, ed. P. Eggleton, S. Mitton, \& J. Whelan (Dordrecht: Reidel), 75
\bibitem[Paladini et al.(2018)]{paladini2018} Paladini, C., Baron, F., Jorissen, A., et al. 2018, Nature, 553, 310
\bibitem[Parkosidis et al.(2026a)]{parkosidis2026a} Parkosidis, A., Toonen, S., Laplace, E., et al. 2026a, A\&A, 706, A79
\bibitem[Parkosidis et al.(2026b)]{parkosidis2026b} Parkosidis, A., Toonen, S., Laplace, E., et al. 2026b, A\&A, 706, A357
\bibitem[Pietrzy{\'n}ski et al.(2019)]{pietrzynski2019} Pietrzy{\'n}ski, G., Graczyk, D., Gallenne, A., et al. 2019, Nature, 567, 200
\bibitem[Paxton et al.(2011)]{paxton2011} Paxton, B., Bildsten, L., Dotter, A., et al. 2011, ApJS, 192, 3
\bibitem[Planquart et al.(2024)]{planquart2024} Planquart, L., Jorissen, A., Escorza, A., Verhamme, O., \& Van Winckel, H. 2024, A\&A, 682, A143
\bibitem[Rekhi et al.(2026)]{rekhi2026} Rekhi, P., Shahaf, S., Ben-Ami, S., et al. 2026, ApJ, 996, L37
\bibitem[Raghavan et al.(2010)]{raghavan2010} Raghavan, D., McAlister, H. A., Henry, T. J., et al. 2010, ApJS, 190, 1
\bibitem[Ramstedt et al.(2006)]{ramstedt2006} Ramstedt, S., Sch\"oier, F. L., Olofsson, H., \& Lundgren, A. A. 2006, A\&A, 454, L103
\bibitem[Saladino et al.(2018)]{saladino2018} Saladino, M. I., Pols, O. R., van der Helm, E., Pelupessy, I., \& Portegies Zwart, S. 2018, A\&A, 618, A50
\bibitem[Saladino et al.(2019)]{saladino2019a} Saladino, M. I., Pols, O. R., \& Abate, C. 2019, A\&A, 626, A68
\bibitem[Saladino \& Pols(2019)]{saladino2019b} Saladino, M. I. \& Pols, O. R. 2019, A\&A, 629, A103
\bibitem[Sepinsky et al.(2007)]{sepinsky2007} Sepinsky, J. F., Willems, B., \& Kalogera, V. 2007, ApJ, 667, 1170
\bibitem[Sivkova et al.(2026)]{sivkova2026} Sivkova, K., Kervella, P., Gallenne, A., et al. 2026, A\&A, in press (Paper~I)
\bibitem[Shetye et al.(2025)]{shetye2025} Shetye, S., Van Eck, S., Uttenthaler, S., et al. 2025, A\&A, 702, A39
\bibitem[Soberman et al.(1997)]{soberman1997} Soberman, G. E., Phinney, E. S., \& van den Heuvel, E. P. J. 1997, A\&A, 327, 620
\bibitem[Soker(2000)]{soker2000} Soker, N. 2000, A\&A, 357, 557
\bibitem[Tauris \& van den Heuvel(2006)]{tauris2006} Tauris, T. M. \& van den Heuvel, E. P. J. 2006, in Compact Stellar X-ray Sources, ed. W. Lewin \& M. van der Klis (Cambridge: Cambridge University Press), 623
\bibitem[Temmink et al.(2023)]{temmink2023} Temmink, K. D., Pols, O. R., Justham, S., Istrate, A. G., \& Toonen, S. 2023, A\&A, 669, A45
\bibitem[van Belle et al.(2013)]{vanbelle2013} van Belle, G. T., Paladini, C., Aringer, B., Hron, J., \& Ciardi, D. 2013, ApJ, 775, 45
\bibitem[van Leeuwen(2007)]{vanleeuwen2007} van Leeuwen, F. 2007, A\&A, 474, 653
\bibitem[van Leeuwen \& Michalik(2021)]{vanleeuwenmichalik2021} van Leeuwen, F. \& Michalik, D. 2021, Hipparcos-2 Intermediate Astrometric Data, ASCII release of the 2014 Java tool Intermediate Astrometric Data (European Space Agency), \url{https://www.cosmos.esa.int/web/hipparcos/hipparcos-2}
\bibitem[Van Eck et al.(2017)]{vaneck2017} Van Eck, S., Neyskens, P., Jorissen, A., et al. 2017, A\&A, 601, A10
\bibitem[Van Winckel(2025)]{vanwinckel2025} Van Winckel, H. 2025, Galaxies, 13, 68
\bibitem[Verbunt \& Phinney(1995)]{verbunt1995} Verbunt, F. \& Phinney, E. S. 1995, A\&A, 296, 709
\bibitem[Vlemmings et al.(2024)]{vlemmings2024} Vlemmings, W., Khouri, T., Bojnordi Arbab, B., De Beck, E., \& Maercker, M. 2024, Nature, 633, 323
\bibitem[Vos et al.(2015)]{vos2015} Vos, J., \O{}stensen, R. H., Marchant, P., \& Van Winckel, H. 2015, A\&A, 579, A49
\bibitem[Wielen(1996)]{wielen1996} Wielen, R. 1996, A\&A, 314, 679
\bibitem[Zahn(1977)]{zahn1977} Zahn, J.-P. 1977, A\&A, 57, 383
\bibitem[Zhao-Geisler et al.(2012)]{zhaogeisler2012} Zhao-Geisler, R., Quirrenbach, A., K\"ohler, R., \& Lopez, B. 2012, A\&A, 545, A56
\end{thebibliography}

\begin{appendix}
\setcounter{dbltopnumber}{2}\renewcommand{\dbltopfraction}{0.95}\renewcommand{\dblfloatpagefraction}{0.6}

\section{Gaia DR4 quantities}
\label{app:dr4q}
The DR4 counterpart of each star was identified through its DR3 \texttt{source\_id} in the \texttt{dr3\_neighbourhood}
table. All 635 stars of the sample have an entry in \texttt{gaia\_source}, the quality-filtered subset of the sources
in \texttt{all\_source\_astrometry}, and DR4 epoch astrometry. The sample therefore does not depend on the
\texttt{gaia\_source} selection. One star of the cross-match with \citet{kervella2022} was lost: for R\,Car
(HIP\,46806), \citet{kervella2022} adopted as Gaia counterpart a faint neighbouring source (EDR3 5250535985367522432,
$G=10.9$, $1.6\arcsec$ away, without parallax), so that their catalogue gives no PMa at the EDR3 epoch, and this source
has no DR4 counterpart. R\,Car itself is Gaia DR3 5250535985379773184 ($G=4.9$). Table~\ref{tab:dr4_quantities}
lists the DR4 quantities used.

For the other stars of our sample, the DR4 NSS catalogue gives 21 \texttt{Pulsation} solutions of the RVS velocities of
Miras and semiregular variables, an SB1 orbit for V\,Oph whose period (301\,d) is its pulsation period, SB1 orbits for
AA\,Cam ($\Porb=632$\,d, $e=0.61$, $K_1=1.4$\,km\,s$^{-1}$) and BZ\,Vir (5.9\,d), a weak 30\,d astrometric solution for
AQ\,Cet (significance 3.4), and resolved-pair solutions with a second Gaia source for five stars (TZ\,Car, HD\,70138,
MSB\,31, SZ\,Sgr, Y\,Vel). The two SB1 orbits imply photocentre orbits of $a_1\sin i\,\varpi\le0.13$\,mas, below our
detection limit, and our screening prefers the single-star model for all these stars ($\dBIC_{\rm orb}=+17$ to $+50$).
The DR4 catalogue also contains acceleration solutions (\texttt{JerkColour}) for 109 of our stars. They include 7 of
the 12 stars with a significant acceleration or jerk in our screening, the long-period orbit of DH\,Eri, X\,Crv (orbit
with undetermined period) and R\,Aur (VIMF). The other 99 are single stars in our analysis, which includes correlated
noise; their median convective noise is larger than that of the whole sample (0.15 vs 0.09\,mas), and they are hardly
more often PMa binaries (25 vs 21\%), which suggests that convective photocentre motion mimics an acceleration in a
white-noise model. The six non-linear spectroscopic (RV-trend) solutions concern semiregular variables without
astrometric signal in our analysis.

\begin{table}[htp]
	\caption{\textit{Gaia} DR4 quantities used.}
	\label{tab:dr4_quantities}
	\centering
	\begin{tabular}{ll}
		\hline\hline
		Quantity & DR4 source/table \\
		\hline
		\texttt{transit\_id}              & \texttt{EPOCH\_ASTROMETRY}, \\
		& \texttt{EPOCH\_PHOTOMETRY} \\
		\texttt{obs\_time\_tcb}           & \texttt{EPOCH\_ASTROMETRY} \\
		\texttt{obs\_time\_bary\_corr}    & \texttt{EPOCH\_ASTROMETRY} \\
		\texttt{centroid\_pos\_al}        & \texttt{EPOCH\_ASTROMETRY} \\
		\texttt{centroid\_pos\_error\_al} & \texttt{EPOCH\_ASTROMETRY} \\
		\texttt{scan\_pos\_angle}         & \texttt{EPOCH\_ASTROMETRY} \\
		\texttt{parallax\_factor\_al}     & \texttt{EPOCH\_ASTROMETRY} \\
		\texttt{parallax\_factor\_ac}     & \texttt{EPOCH\_ASTROMETRY} \\
		\texttt{used\_by\_agis\_al}       & \texttt{EPOCH\_ASTROMETRY} \\
		\texttt{g\_mag}                   & \texttt{EPOCH\_ASTROMETRY}, \\
		& \texttt{EPOCH\_PHOTOMETRY} \\
		\texttt{g\_flux}, \texttt{g\_flux\_error} & \texttt{EPOCH\_PHOTOMETRY} \\
		\texttt{g\_obs\_time}             & \texttt{EPOCH\_PHOTOMETRY} \\
		\texttt{source\_id}               & \texttt{gaia\_source} \\
		\texttt{phot\_g\_mean\_mag}       & \texttt{gaia\_source} \\
		\texttt{source\_id}               & \texttt{dr3\_neighbourhood} \\
		\texttt{dr3\_source\_id}          & \texttt{dr3\_neighbourhood} \\
		\hline
	\end{tabular}
\end{table}

\section{Treatment of the Hipparcos data}
\label{app:pma}
\paragraph{Intermediate astrometric data.} The IAD are available for the stars of our sample with a Hipparcos
number. Each record gives the abscissa residual with respect to the catalogue reference solution, its formal
uncertainty, the scan-angle cosines and the parallax factor. Corrupted records, a known defect in about a fifth of the
files, were removed with \texttt{htof} \citep{brandt2021htof} (494 records from 142 stars). For the 17
seven-parameter solutions, the fitted acceleration terms were added back to the residuals, such that all residuals
refer to the five-parameter reference path. For the 16 stars with a variability-induced-mover (VIM) solution, the
residuals are relative to a model that includes a photocentre displacement
$\boldsymbol{\upsilon}\,[1-10^{-0.4(m_{\rm ref}-m)}]$, with $m$ the $H_p$ magnitude at the time of the observation
and $m_{\rm ref}$ a reference magnitude \citep{vanleeuwen2007}; for the six stochastic solutions, the residuals refer
to the five-parameter solution, but the uncertainties lack the cosmic noise of the catalogue solution. The VIM
displacement can be added back with the catalogue values of $\boldsymbol{\upsilon}$ and the $H_p$ magnitudes of the
Hipparcos epoch photometry \citep{esa1997}. Refitting $\boldsymbol{\upsilon}$ to the residuals as distributed gives
values consistent with zero, whereas the catalogue values are recovered after this correction, which confirms that
the displacement had been subtracted. Among these 22 stars and the 15 whose files \texttt{htof} could not repair,
only $\pi^1$\,Gru has an orbital signal in DR4. Its IAD were corrected in this way, using the epoch photometry taken
within 0.5\,d of each abscissa (105 of the 112 abscissae). Refitting the five astrometric parameters to the cleaned
abscissae (Sect.~\ref{sec:pma}) also reproduces their formal uncertainties, which differ between $\alpha_\star$ and
$\delta$ because of the scanning law, to 0.3\% (median; 98\% of the stars within 5\%).

\paragraph{Frame tie.} The orientation and spin of the Hipparcos frame with respect to DR4 were derived from 561
stars of the single-star sample by a robust least-squares fit of the position and proper-motion differences
\citep[Eqs.~4--5 of][]{lindegren2018}: $\varepsilon=(-0.51,-1.15,+0.38)\pm0.05$\,mas at J1991.25 and
$\omega=(-114,+461,+305)\pm45$\,$\mu$as\,yr$^{-1}$. After this correction, the normalised position and proper-motion
differences have robust standard deviations of 1.26 and 1.33, which reflects the excess Hipparcos noise of red giants,
residual convective noise in DR4 and undetected long-period companions.

\paragraph{Validation of the joint DR4 + IAD fit.} We tested the frame tie and the propagation
(Sect.~\ref{sec:pma}) on 40 randomly selected stars of the single-star sample, with the pseudocolour term included as
in all our fits (Sect.~\ref{sec:model}). Predicting the Hipparcos abscissae
from the DR4-only single-star solution, i.e. without using any Hipparcos information, gives a median reduced $\chi^2$
of 1.06 with the catalogue uncertainties and 0.98 with the fitted Hipparcos jitter (median 1.6\,mas). Including the
abscissae in the fit shifts the DR4 positions and parallaxes by less than $0.35\sigma$ (rms), whereas the proper
motions shift by 1.1--1.8$\sigma$ (rms); without the pseudocolour term, these numbers hardly change ($0.4\sigma$ and
1.2--1.7$\sigma$). The largest shifts occur for stars with a significant PMa, i.e. for
long-period binaries whose DR4 proper motion differs from the long-term motion, which is exactly the information the
Hipparcos data add.

\paragraph{Uncertainties of the PMa.} The PMa catalogue lists for each component an uncertainty $\sigma$,
propagated from the formal uncertainties of the Hipparcos and Gaia astrometric solutions. For a single star, the
normalised components $\mathrm{PMa}_{\alpha*}/\sigma_{\alpha*}$ and $\mathrm{PMa}_\delta/\sigma_\delta$ should follow a
standard normal distribution; a standard deviation of 1.5, for instance, means that the uncertainties should be
multiplied by 1.5. We applied this test to the 598 stars of the single-star sample (Sect.~\ref{sec:signif}), using a
robust estimate of the standard deviation (1.4826 times the median absolute deviation) to limit the influence of the
stars that do have a strong PMa signal. We find 1.33 at the Hipparcos epoch and 2.00 at the EDR3 epoch. The difference
follows from the different precisions. At the Hipparcos epoch, the PMa uncertainty is dominated by that of the
Hipparcos proper motion, with a median of 0.88\,mas\,yr$^{-1}$ per component; at the EDR3 epoch, it is dominated by
the EDR3 proper motion, with a median of only 0.065\,mas\,yr$^{-1}$. A companion with a period of decades to
centuries, too long to produce a measurable acceleration within the DR4 window, typically shifts the proper motion by
0.1--1\,mas\,yr$^{-1}$. Such signals are lost in the noise at the Hipparcos epoch, but are significant at the EDR3
epoch, such that the test sample still contains binaries that broaden the distribution at the EDR3 epoch: 17\% of the
components deviate by more than $3\sigma$ at the EDR3 epoch, against 5.6\% at the Hipparcos epoch (0.3\% for Gaussian
noise). Convection-induced photocentre motion (Sect.~\ref{sec:rednoise}) may contribute as well. The value at the
EDR3 epoch is therefore an upper limit to the required inflation, whereas that at the Hipparcos epoch, 1.33, is a more
direct measure of it. The average factor of 1.4 adopted in the batch fits (Sect.~\ref{sec:pma}), the ratio, per star
and per epoch, of the S/N of the PMa computed from the component uncertainties to the S/N listed in the catalogue
($\sqrt2$ for equal component uncertainties), is close to the latter and within the range allowed at the EDR3 epoch.

\paragraph{Sensitivity tests of the PMa formulation.} Before the IAD were included, the 19 orbits of the PMa batch fit (including V\,Cyg and X\,Crv, but not HQ\,Eri) were refitted,
starting from the adopted period with $\Porb$ free, in three variants, and compared with a control run using the
identical procedure and the PMa formulation of the batch fit. First, using the catalogue component uncertainties without any inflation, or inflated by factors of 1.95 at the
EDR3 epoch and 1.32 at the Hipparcos epoch, close to the empirical values, changes none of the orbital elements by
more than $0.7\sigma$, and $\dBIC_{\rm DR4}$ by at most 10 (V523\,Mon).

Second, since $\mu_{\rm EDR3}$ is derived from a subset of the DR4 transits, we replaced the two PMa vectors by
the long-term proper motion $\mu_{\rm HG}$ and the Hipparcos proper motion $\mu_{\rm Hip}$ \citep{vanleeuwen2007},
which constrain the barycentric proper motion of the DR4 model through the orbital displacement between 1991.25 and
2016.0 and the mean orbital velocity during the Hipparcos mission, respectively. We reconstructed $\mu_{\rm HG}$ from
the EDR3 proper motion, corrected for the rotation of the bright-star frame \citep{cantatgaudin2021}, and the PMa at
the EDR3 epoch, applied the rotation between the DR4 and $\mu_{\rm HG}$ frames derived from 582 stars without an orbit,
acceleration or jerk, $\vec\omega=(-27,-51,+17)\pm2\,\mu$as\,yr$^{-1}$, and inflated the uncertainties on
$\mu_{\rm HG}$ and $\mu_{\rm Hip}$ by 1.46 and 1.32. For the stars brighter than $G=6$, the normalised differences
between the DR4 and long-term proper motions have a robust standard deviation of 1.51, against 1.34 for the fainter
stars, such that the DR4 astrometry of the bright stars remains usable. In this formulation, 18 of the 19 orbits
agree with the control solution to within $1.6\sigma$ in all elements; CT\,Cir moves to its alias at 3572\,d
($e=0.41\pm0.03$). Since the single-star model then also has to reproduce $\mu_{\rm HG}$, the split of $\dBIC$ into a
DR4 and a Hipparcos part is no longer meaningful, which motivated the use of the IAD (Sect.~\ref{sec:signif}).

Third, discarding the EDR3-epoch PMa altogether, i.e. both $\mu_{\rm EDR3}$ and the independent information on
$\mu_{\rm HG}$, leaves 14 systems unchanged to within $1.3\sigma$, but makes the orbits of QV\,Gem, V\,Hya,
V496\,Car, $\tau^4$\,Ser, DV\,Leo and X\,Crv poorly constrained. The comparison with the $\mu_{\rm HG}$ formulation
shows that for these six systems it is the long-term proper motion $\mu_{\rm HG}$, which is independent of DR4, that
carries the information, rather than the overlapping $\mu_{\rm EDR3}$.

\paragraph{IAD versus PMa solutions.} The period and eccentricity of the posterior agree with the PMa solution of
the batch fit to within $1.2\sigma$ for all orbits with $\Porb<3300$\,d, and for the long-period
orbits of DH\,Eri, V\,Hya, GM\,Lup, V496\,Car and DV\,Leo. The PMa solution of EW\,Leo (2160\,d, $e=0.80$) corresponds to
the 2224\,d mode of its ambiguous posterior (Sect.~\ref{sec:orbits}). For V\,Hya, the most probable mode
($\Porb=6225^{+346}_{-242}$\,d, $e=0.15^{+0.17}_{-0.10}$) is closer to the radial-velocity orbit of
\citet{planquart2024} than the PMa solution ($6785\pm450$\,d, $e=0.28\pm0.19$). Six systems change (HQ\,Eri
was not part of this comparison). The IAD favour the long-period alias of $\tau^4$\,Ser, $\Porb=8411^{+87}_{-92}$\,d with
$e=0.56\pm0.02$, over the 4291\,d PMa solution, which holds less than 0.01\% of the posterior: the Hipparcos
abscissae sample the orbit at a well-defined phase, information that the PMa, a mean velocity, does not carry
($\dBIC_{\rm hip}=-15.9$ against $-0.7$ for this alias, refitted at 4326\,d). For CT\,Cir, the posterior favours $\Porb=3432^{+423}_{-85}$\,d
over the 4517\,d PMa solution, the alias that was also found when the EDR3 proper motion was removed from the PMa
formulation (see above), which shows that the PMa solution was affected by the overlap with DR4. For QV\,Gem, whose PMa period was poorly determined
($6451\pm950$\,d), the IAD give $\Porb=3674^{+220}_{-216}$\,d and $e=0.57\pm0.04$. For HD\,150922, the PMa
alias at 3341\,d becomes the most probable period ($3673^{+964}_{-268}$\,d, with a peak at 3430\,d), and the
4910\,d PMa solution lies in the tail of the same mode. For $\pi^1$\,Gru, the Gaia and Hipparcos data alone leave
both PMa aliases with similar probabilities, and the ALMA astrometry selects the shorter one (Sect.~\ref{sec:lit}).
The high eccentricity of EW\,Leo in the PMa fit ($e=0.80$ at 2160\,d) corresponds to only one of its four period
modes (Sect.~\ref{sec:orbits}).

\paragraph{Priors on $A_f$ and $A_{f,H_p}$.} With a uniform prior, the analytical marginalisation of $A_f$ and
$A_{f,H_p}$ introduces a factor $\propto1/\aph$ in the marginal likelihood (Sect.~\ref{sec:profiles}). For $A_f$,
removing this factor shifts the posterior medians by at most $0.15\sigma$ (EW\,Leo: $0.7\sigma$ in $\Porb$). With
the Gaussian prior (zero mean, standard deviation 2), which also keeps $A_{f,H_p}$ within the physical range of $A_f$
(about $-4$ to $+3$ for our orbits), $A_{f,H_p}$ is constrained only for $\pi^1$\,Gru ($0.22\pm0.09$), V\,Hya
($-0.04\pm0.08$) and $\tau^4$\,Ser ($-0.17\pm0.17$).

\section{Full $e$--$\log_{10} \Porb$ diagram}
\label{app:full}
\begin{figure*}
\centering
\includegraphics[width=\textwidth]{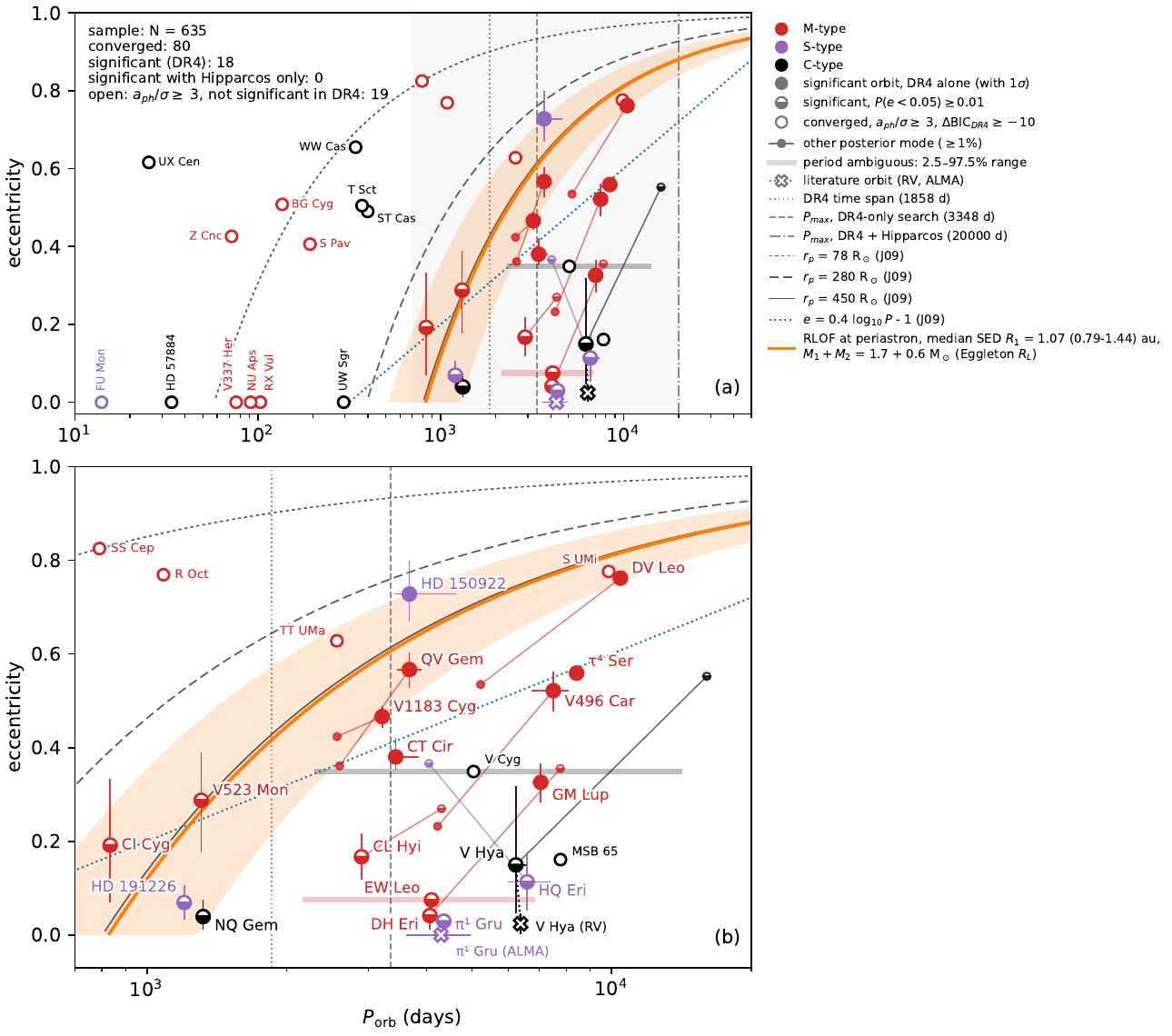}
\caption{Same as Fig.~\ref{fig:elogp}, but including all information: (a) the full period range, (b) a zoom on
700--20\,000\,d (shaded in panel a) with the names of all stars. Filled symbols denote orbits that are significant on
DR4 alone (V\,Hya: with the Hipparcos data), half-filled symbols orbits with $P(e<0.05)\ge0.01$, and open symbols
converged orbits with $\aph/\sigma_{\aph}\ge3$ that fail the $\dBIC_{\rm DR4}<-10$ criterion (among them V\,Cyg and MSB\,65, at their
batch-fit solution). Small connected symbols indicate the other posterior modes ($\ge$1\%), and the light horizontal
bar the 2.5--97.5\% period range of EW\,Leo, whose period is ambiguous. The vertical lines mark the DR4 time span and the maximum period of the DR4-only and DR4 + Hipparcos searches. The
grey curves show the loci of constant periastron distance, $r_p=a(1-e)=78$, 280 and 450\,$\Rsun$, for
$M_1+M_2=1.3+0.6\,\Msun$, and the dotted blue line the relation $e=0.4\log_{10} \Porb -1$ (J09). The orange curve indicates
Roche-lobe overflow at periastron for a typical AGB binary of our sample: the median photospheric (SED) radius of the
635 stars, $R_1=1.07$\,au (shaded: interquartile range, 0.79--1.44\,au), their median mass, $M_1=1.7\,\Msun$, and a
white-dwarf companion of $0.6\,\Msun$. For this mass ratio, $M_1/M_2=2.85$, the Roche radius of the AGB star is
$R_L=0.47\,r_p$ \citep{eggleton1983}, such that the curve is the locus $r_p=R_1/0.47=2.3$\,au, with $a$ from Kepler's
third law for $M_1+M_2=2.3\,\Msun$. Systems to the left of this curve would overflow their Roche lobe at periastron. This locus nearly coincides with the
450\,$\Rsun$ envelope of J09.}
\label{fig:full}
\end{figure*}

Figure~\ref{fig:full} shows all converged orbital solutions with $\aph/\sigma_{\aph}\ge3$, together with the
other posterior period modes, the posterior eccentricity test, and the reference curves of J09.

\begin{figure*}
\centering
\includegraphics[width=0.85\textwidth]{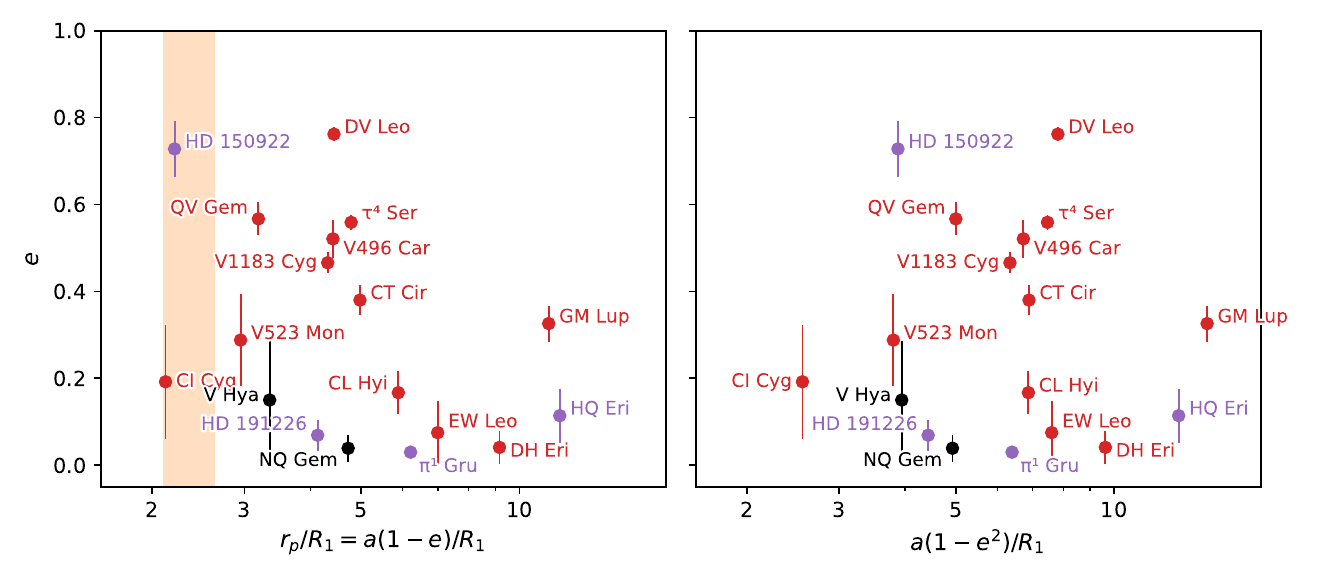}
\caption{Eccentricity of the 18 AGB binaries versus the periastron distance (left) and versus the semi-latus rectum
$a(1-e^2)$, which is conserved during tidal circularisation (right), both in units of the photospheric radius of the
AGB star (most probable posterior mode). Colours indicate the chemical type (red: M, purple: S, black: C). The orange band marks Roche-lobe filling at periastron for mass ratios
$M_1/M_2=1$--3 \citep[$R_L/r_p=0.38$--0.48;][]{eggleton1983}.}
\label{fig:envelope}
\end{figure*}

A single circularisation envelope, $\Porb^{2/3}(1-e^2)=\mathrm{const}$, cannot meaningfully be added to
Fig.~\ref{fig:full}, since our stars span a factor of four in radius (123--562\,$\Rsun$) and a
range of masses, such that each star has its own envelope. Figure~\ref{fig:envelope} therefore compares both
envelopes after normalising each orbit by the radius of its own AGB star. A boundary set by Roche-lobe filling at
periastron is a vertical line in the left panel, at $r_p/R_1\approx1.8$--2.7 for our mass ratios, whereas a boundary set by tidal
circularisation, which conserves $a(1-e^2)$, is a vertical line in the right panel, with only circular orbits to its
left.

\section{Posterior distributions of the orbital period and eccentricity}
\label{app:posteriors}
\begin{figure*}
\centering
\includegraphics[width=0.9\textwidth]{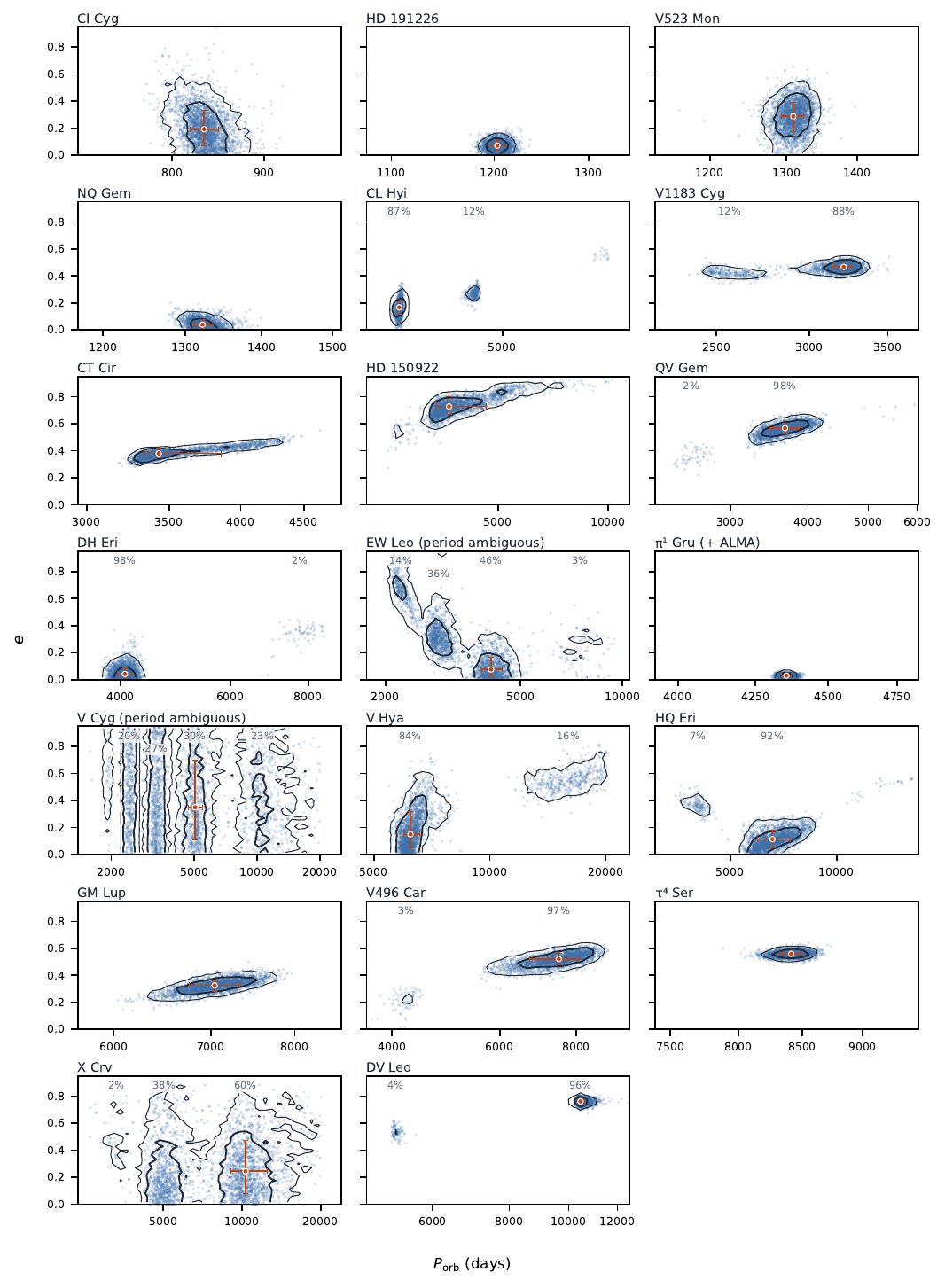}
\caption{Joint posterior distributions of $\Porb$ and $e$ of the 18 orbits and of V\,Cyg and X\,Crv (DR4 + Hipparcos
IAD, nested sampling; $\pi^1$\,Gru: including the ALMA astrometry), sorted by adopted period. Dots: posterior samples; contours: 68\% and 95\% credible regions; red symbol: adopted
solution (median and 16--84\% range of the most probable mode). For multimodal posteriors, the probability of each
mode with at least 1\% of the posterior is given at the top of the panel. Note the different period ranges of the
panels.}
\label{fig:posteriors}
\end{figure*}

Figure~\ref{fig:posteriors} shows the joint posterior distributions of $\Porb$ and $e$ of the 18 orbital solutions
and of V\,Cyg and X\,Crv (Sect.~\ref{sec:orbits}); for $\pi^1$\,Gru, it shows the joint fit including the ALMA
astrometry (Sect.~\ref{sec:lit}). For the short-period orbits, the posterior is a single compact region; at long periods,
it is elongated along a correlation between $\Porb$ and $e$, which reflects the partial coverage of the orbit by
DR4, and several posteriors have more than one period mode.

\section{Fits of the epoch astrometry}
\label{app:fits}
\begin{figure*}
\centering
\includegraphics[width=0.78\textwidth]{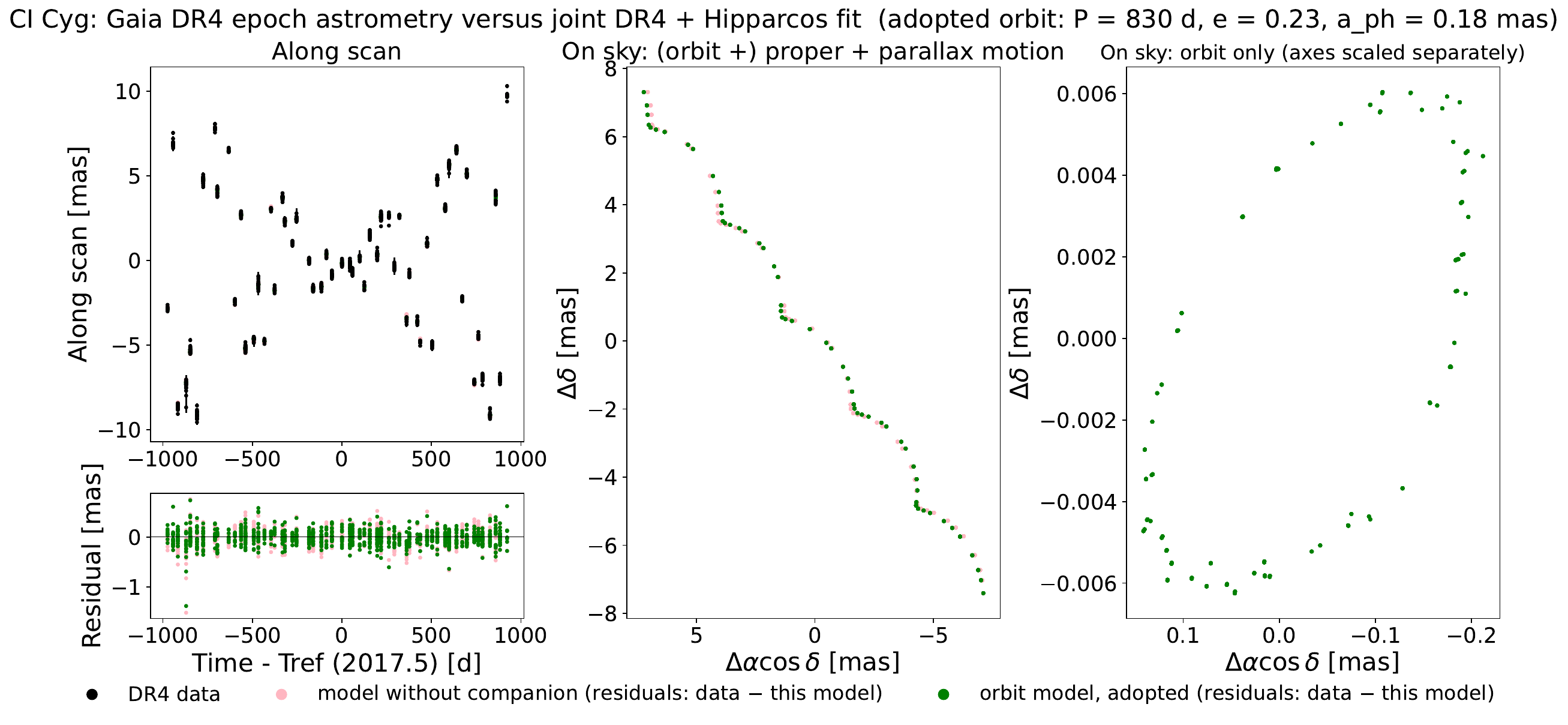}\\[2mm]
\includegraphics[width=0.78\textwidth]{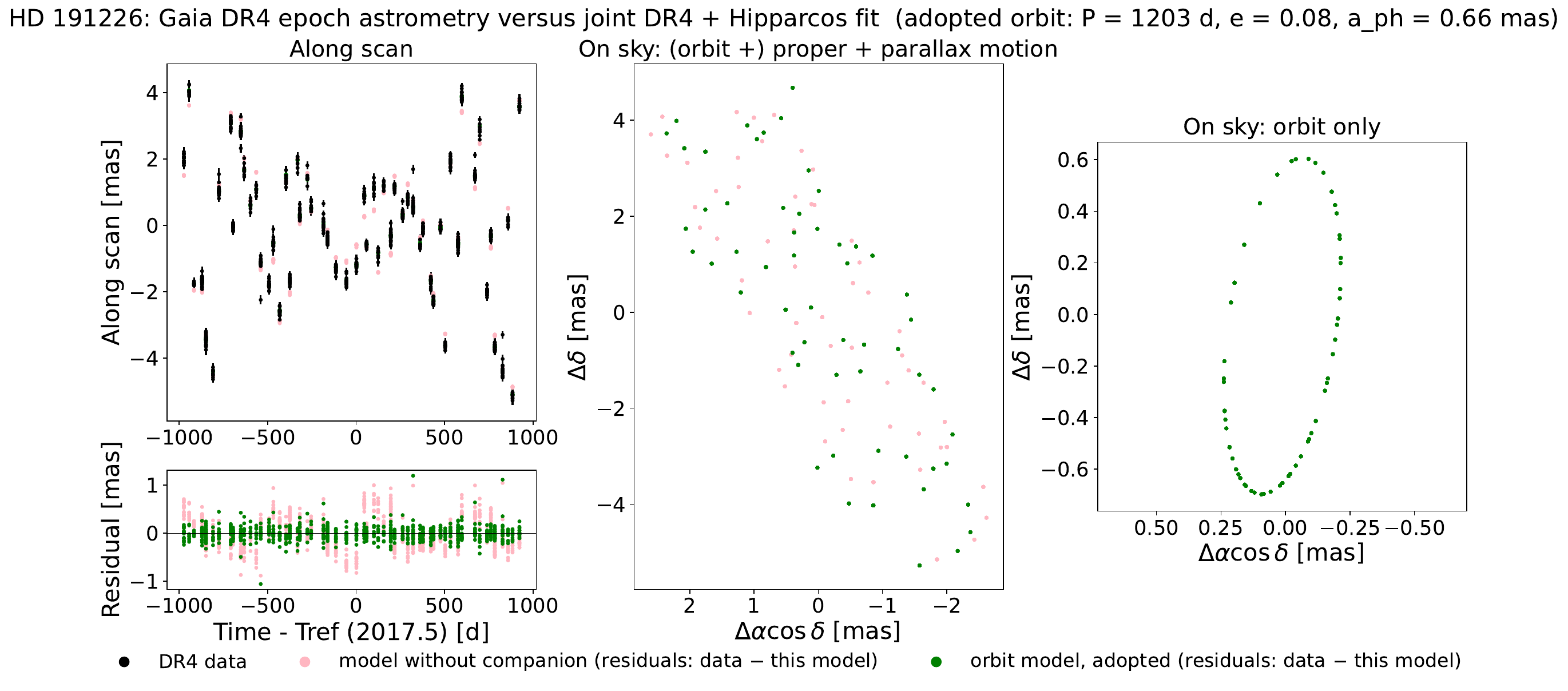}\\[2mm]
\includegraphics[width=0.78\textwidth]{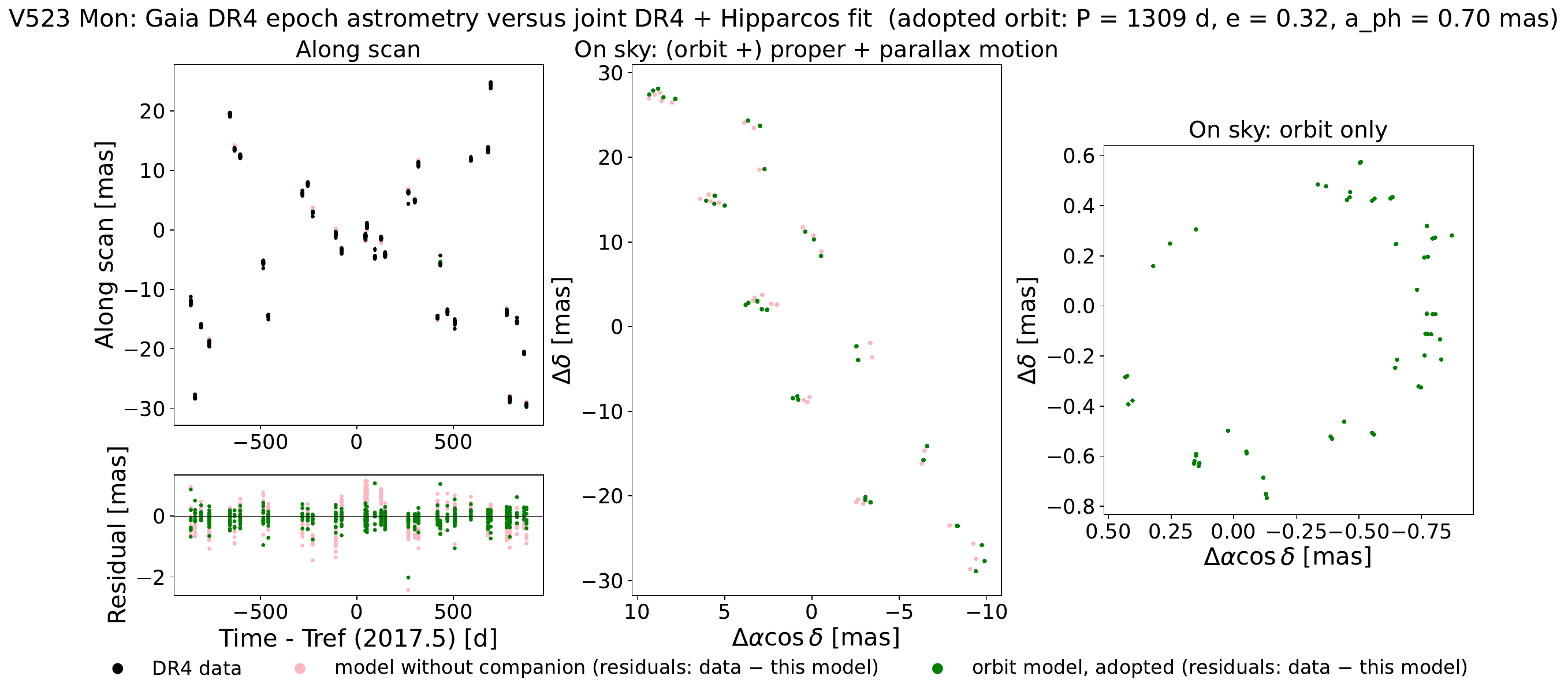}\\[2mm]
\caption{Gaia DR4 epoch astrometry versus the adopted fit, for CI\,Cyg, HD\,191226 and V523\,Mon. Left: along-scan
abscissae (black, with formal uncertainties), the adopted orbit model (green) and, for comparison, the best-fitting
model without a companion (single-star model, pink), against which the significance of the orbit is evaluated
(Sect.~\ref{sec:search}), at the observation times (top), and the residuals of both models (bottom), against the time from the reference epoch J2017.5. Middle:
modelled sky positions of the photocentre at the DR4 observation times. For the orbit model, these contain the photocentre
orbit and the proper and parallactic motion; for the model without a companion, only the latter two. Right: the photocentre orbit alone,
with axes fitted to the arc; for strongly elongated arcs, the two axes are scaled separately (indicated in the panel
title). In all panels, the orbit model includes the variability-induced modulation of the photocentre orbit, the factor
$(1-A_f f_k)$ of Eq.~(\ref{eq:model}), which displaces individual points from a smooth Keplerian ellipse when
the AGB star varies strongly. The convection-induced photocentre motion is part of the noise model (Eq.~\ref{eq:cov}) and is therefore not
included in the model positions; it contributes to the residuals. The title gives the period, eccentricity and
photocentre semi-major axis of the joint maximum-likelihood fit.}
\label{fig:fits1}
\end{figure*}

\begin{figure*}
\centering
\includegraphics[width=0.90\textwidth]{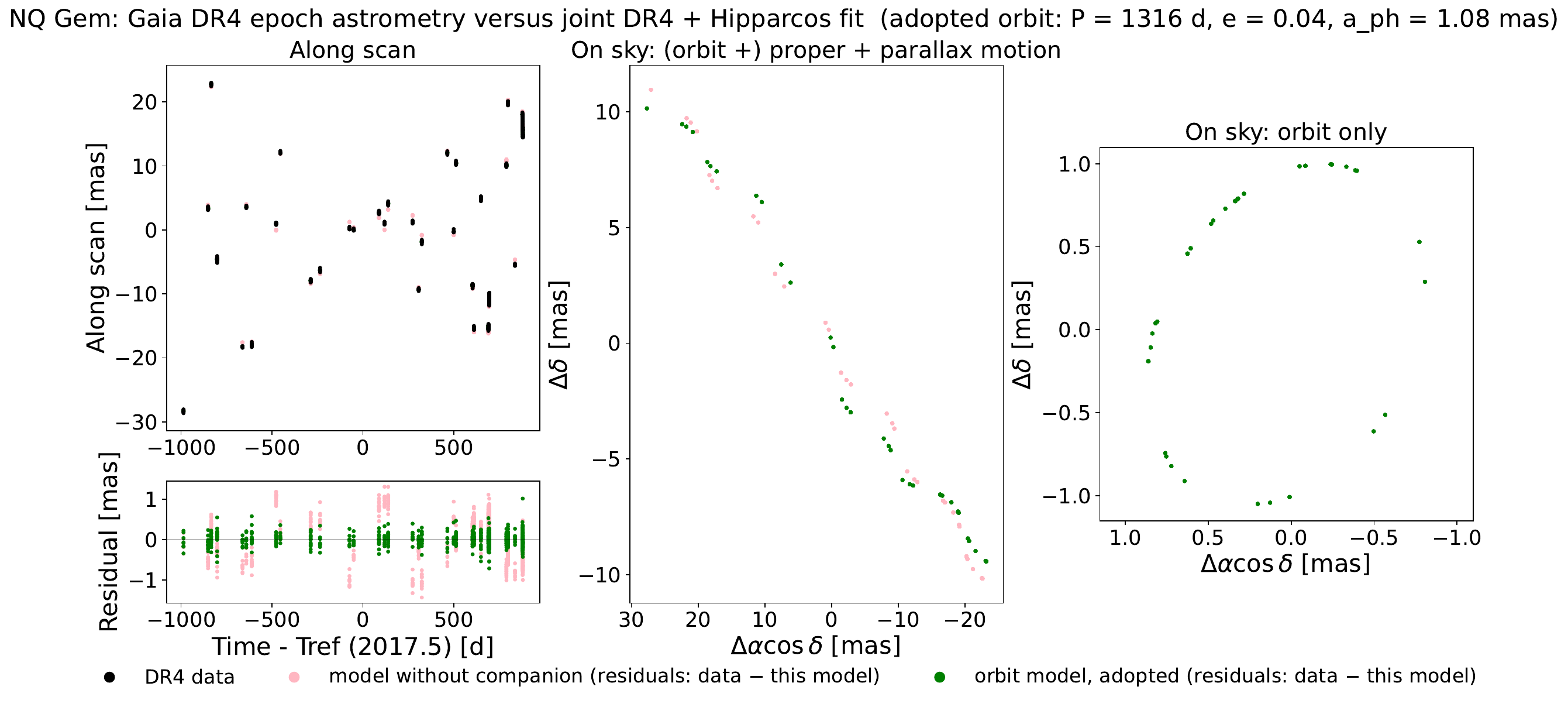}\\[2mm]
\includegraphics[width=0.90\textwidth]{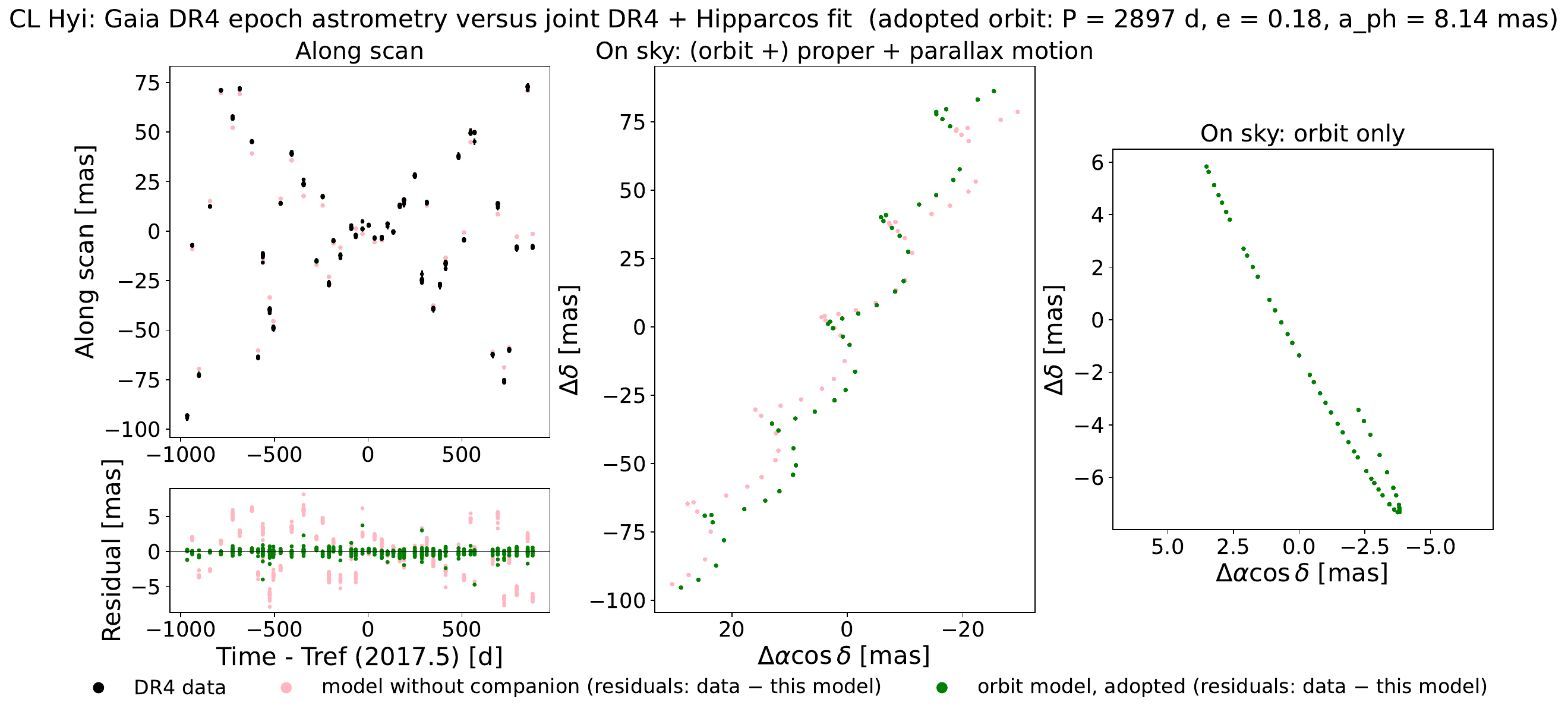}\\[2mm]
\includegraphics[width=0.90\textwidth]{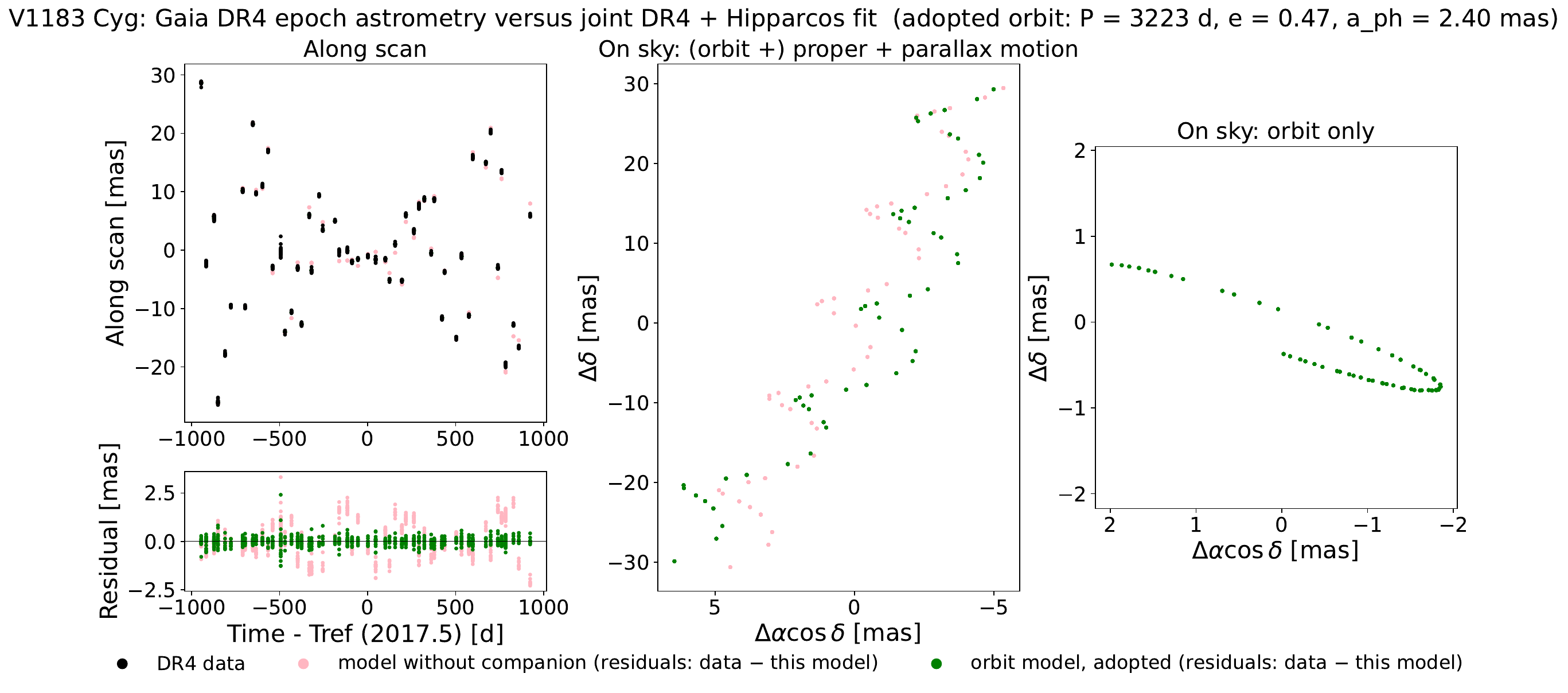}\\[2mm]
\caption{As Fig.~\ref{fig:fits1}, for NQ\,Gem, CL\,Hyi, V1183\,Cyg.}
\label{fig:fits2}
\end{figure*}

\begin{figure*}
\centering
\includegraphics[width=0.90\textwidth]{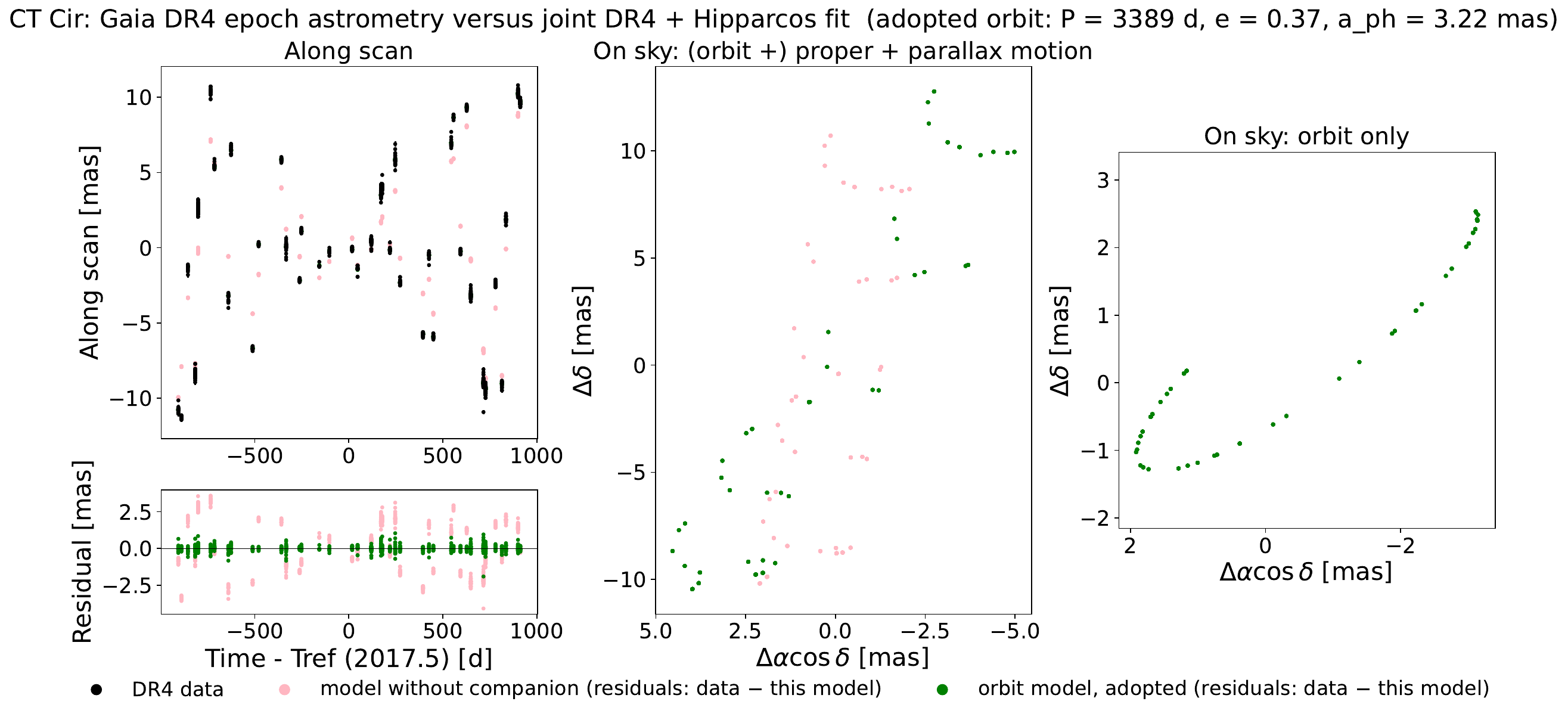}\\[2mm]
\includegraphics[width=0.90\textwidth]{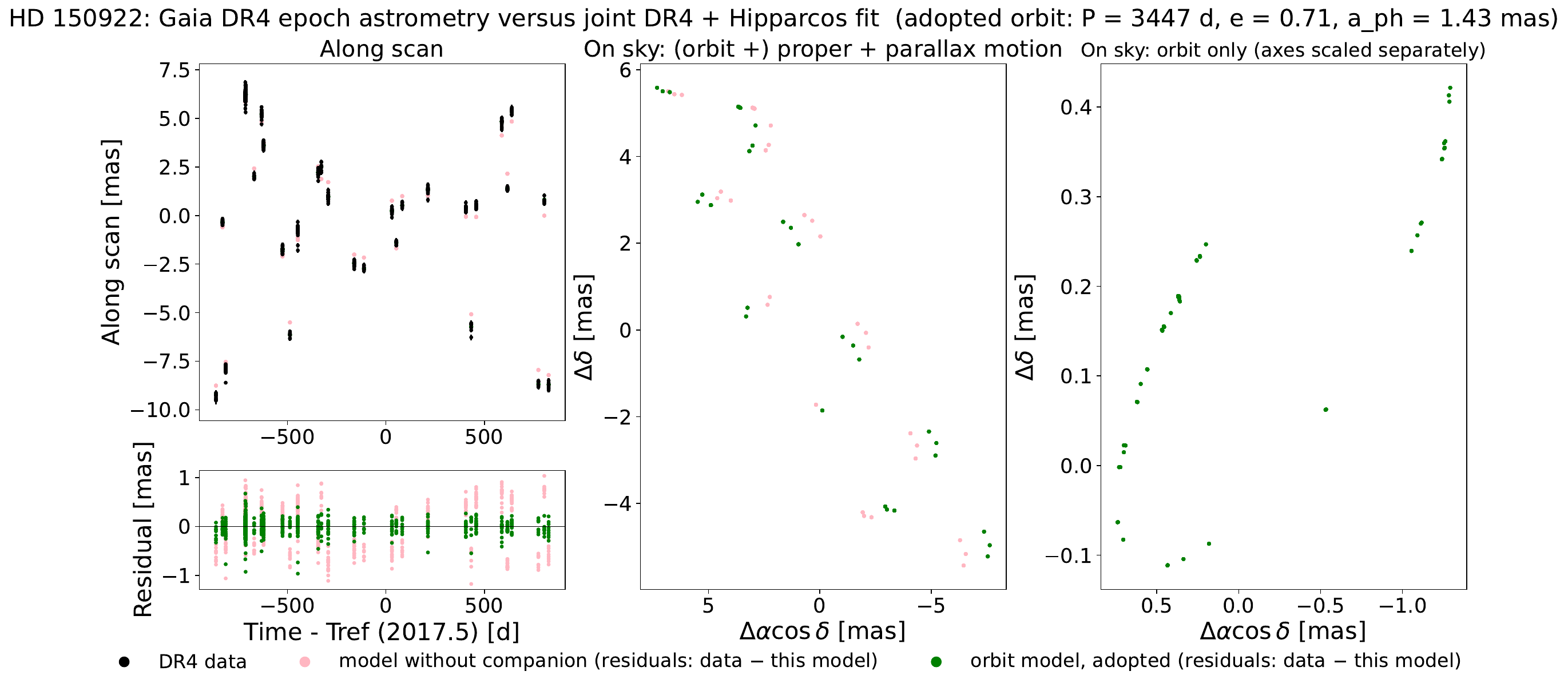}\\[2mm]
\includegraphics[width=0.90\textwidth]{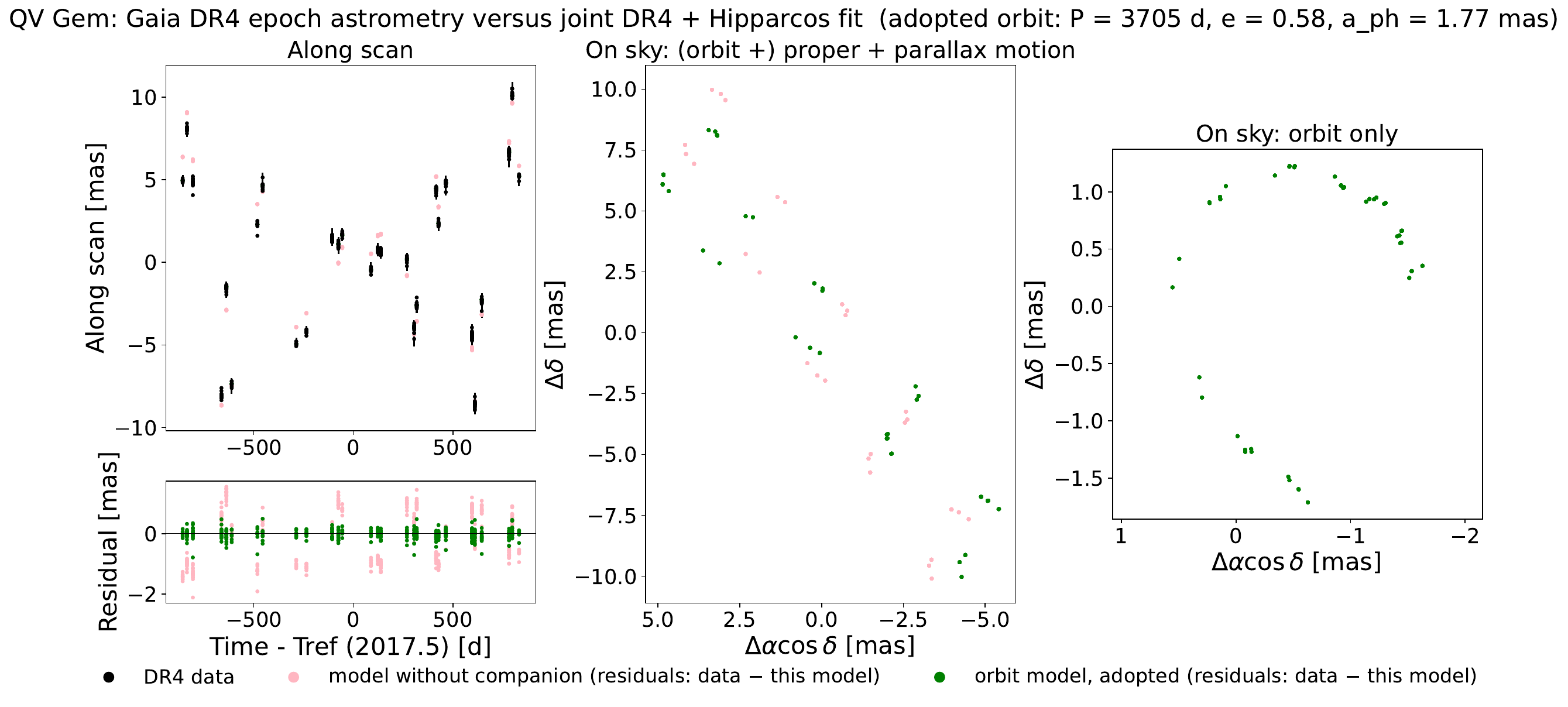}\\[2mm]
\caption{As Fig.~\ref{fig:fits1}, for CT\,Cir, HD\,150922, QV\,Gem.}
\label{fig:fits3}
\end{figure*}

\begin{figure*}
\centering
\includegraphics[width=0.90\textwidth]{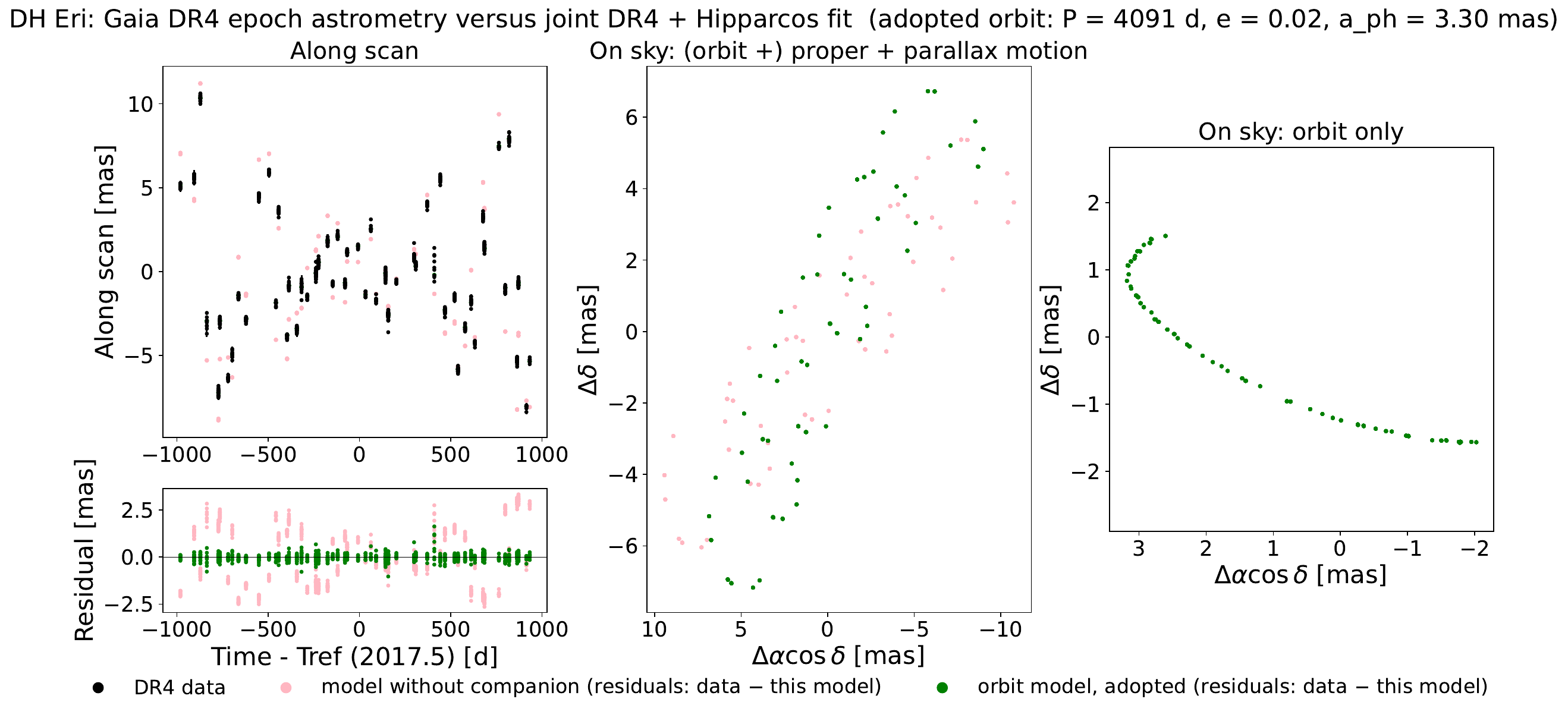}\\[2mm]
\includegraphics[width=0.90\textwidth]{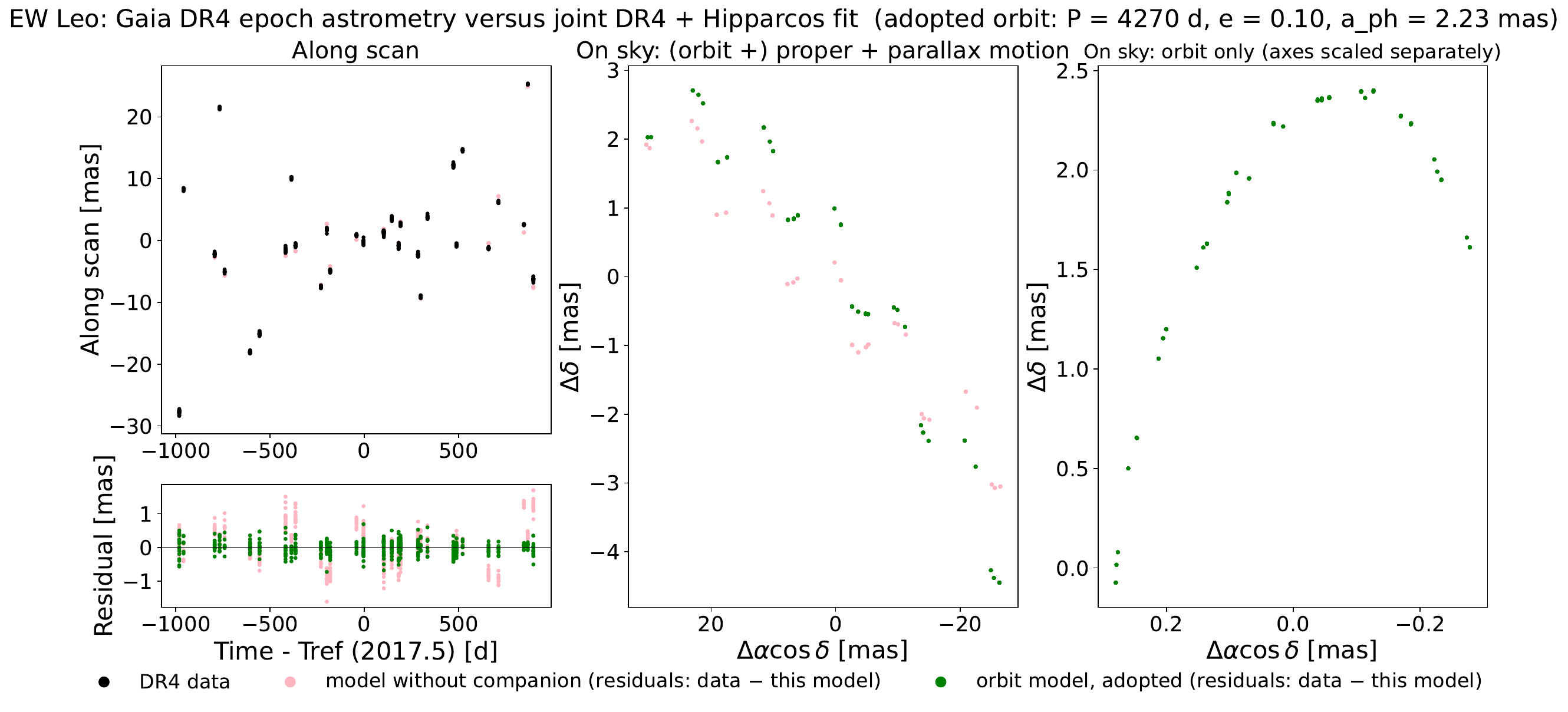}\\[2mm]
\includegraphics[width=0.90\textwidth]{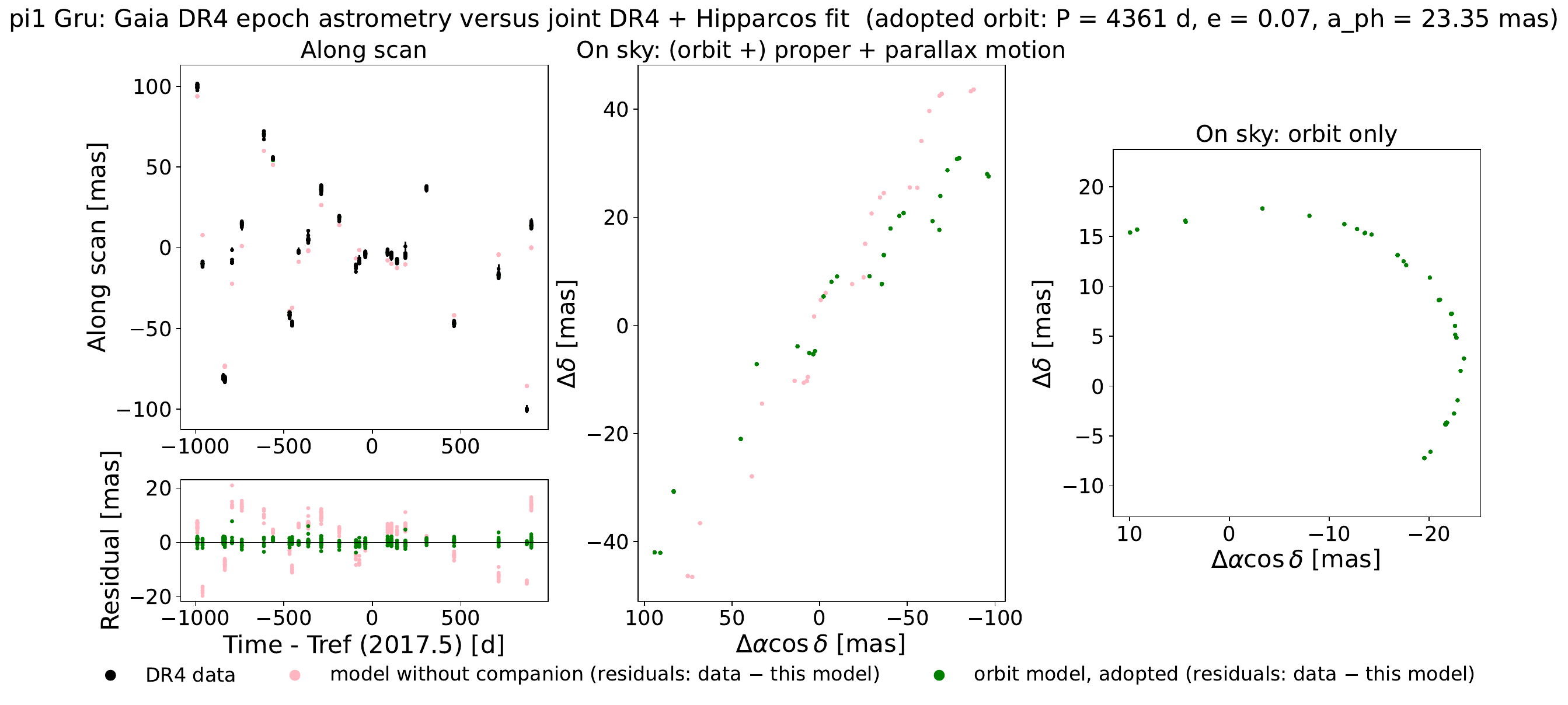}\\[2mm]
\caption{As Fig.~\ref{fig:fits1}, for DH\,Eri, EW\,Leo, $\pi^1$\,Gru.}
\label{fig:fits4}
\end{figure*}

\begin{figure*}
\centering
\includegraphics[width=0.90\textwidth]{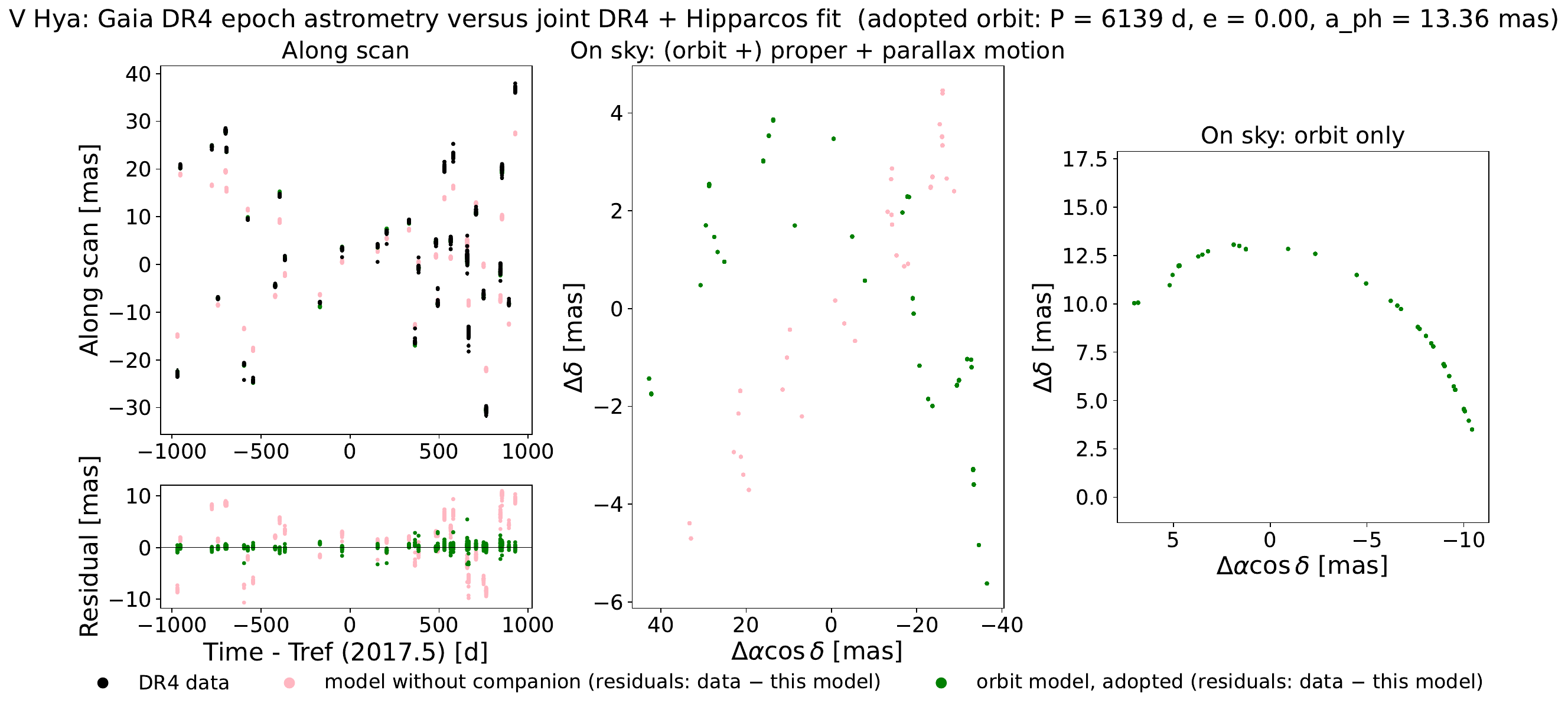}\\[2mm]
\includegraphics[width=0.90\textwidth]{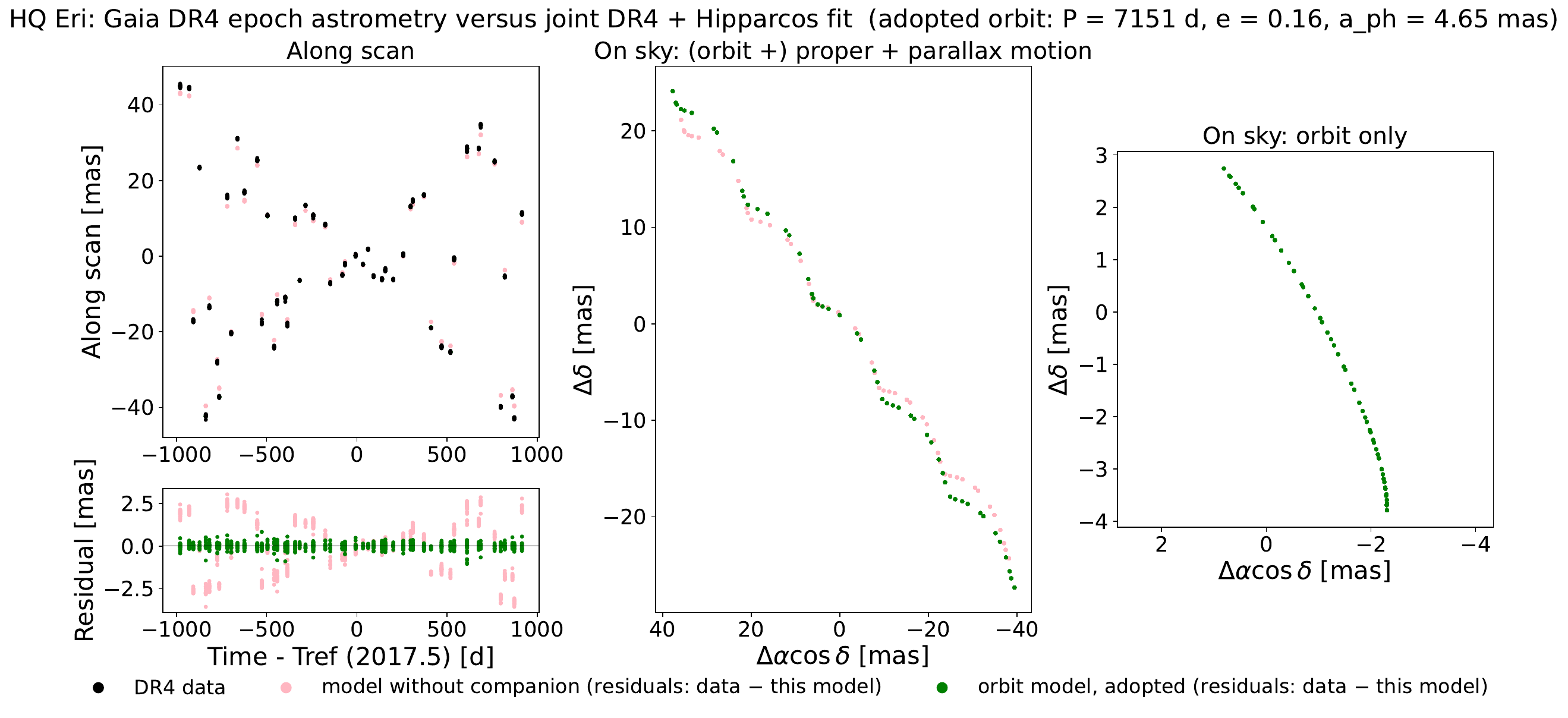}\\[2mm]
\includegraphics[width=0.90\textwidth]{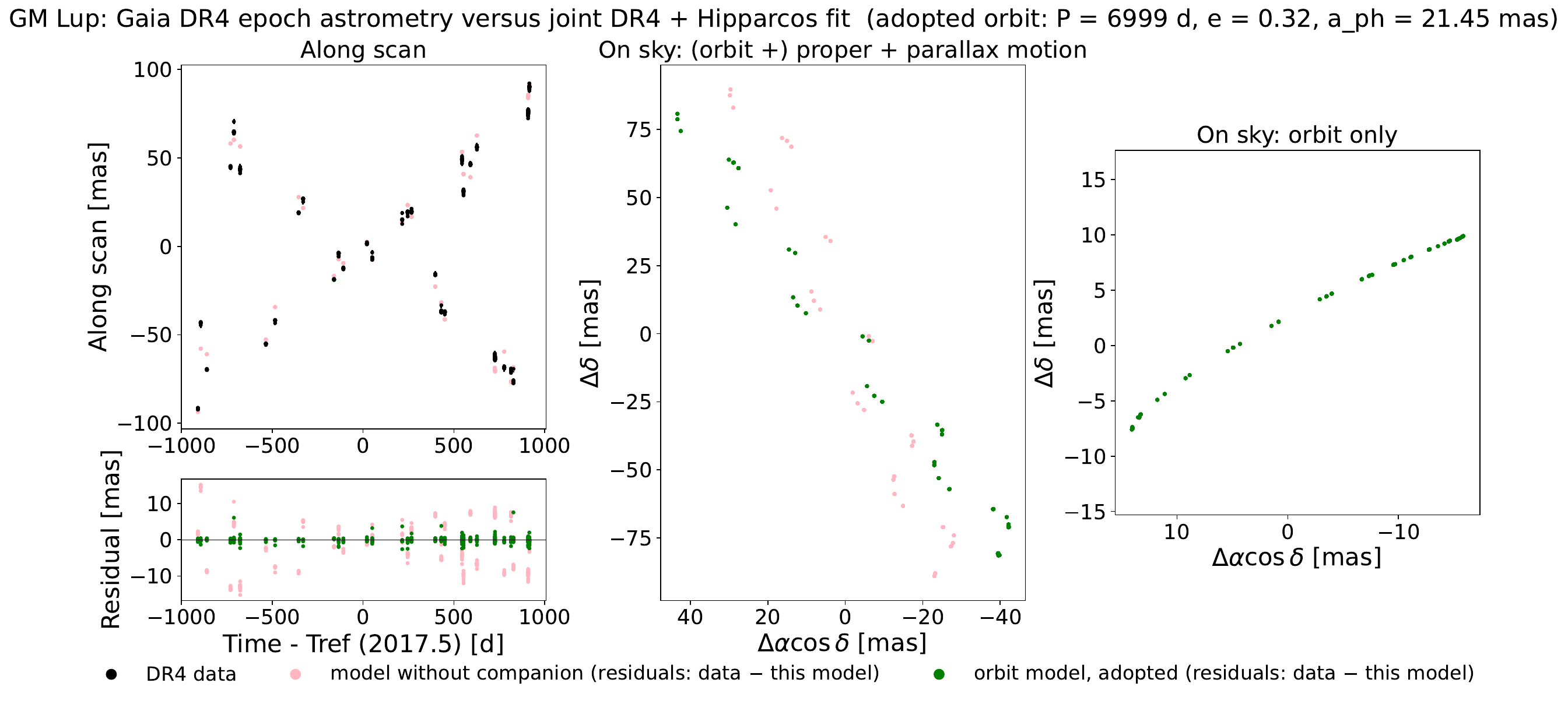}\\[2mm]
\caption{As Fig.~\ref{fig:fits1}, for V\,Hya, HQ\,Eri, GM\,Lup.}
\label{fig:fits5}
\end{figure*}

\begin{figure*}
\centering
\includegraphics[width=0.90\textwidth]{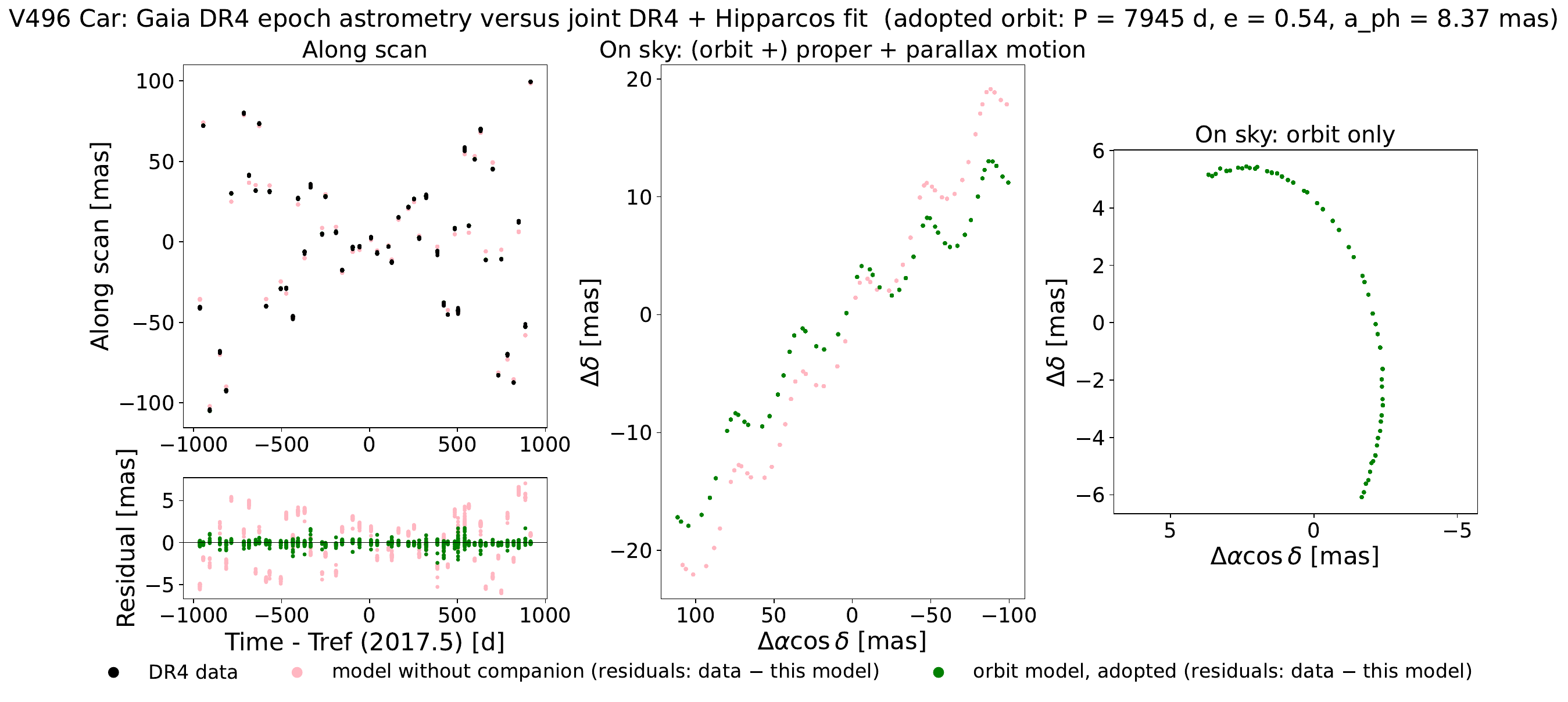}\\[2mm]
\includegraphics[width=0.90\textwidth]{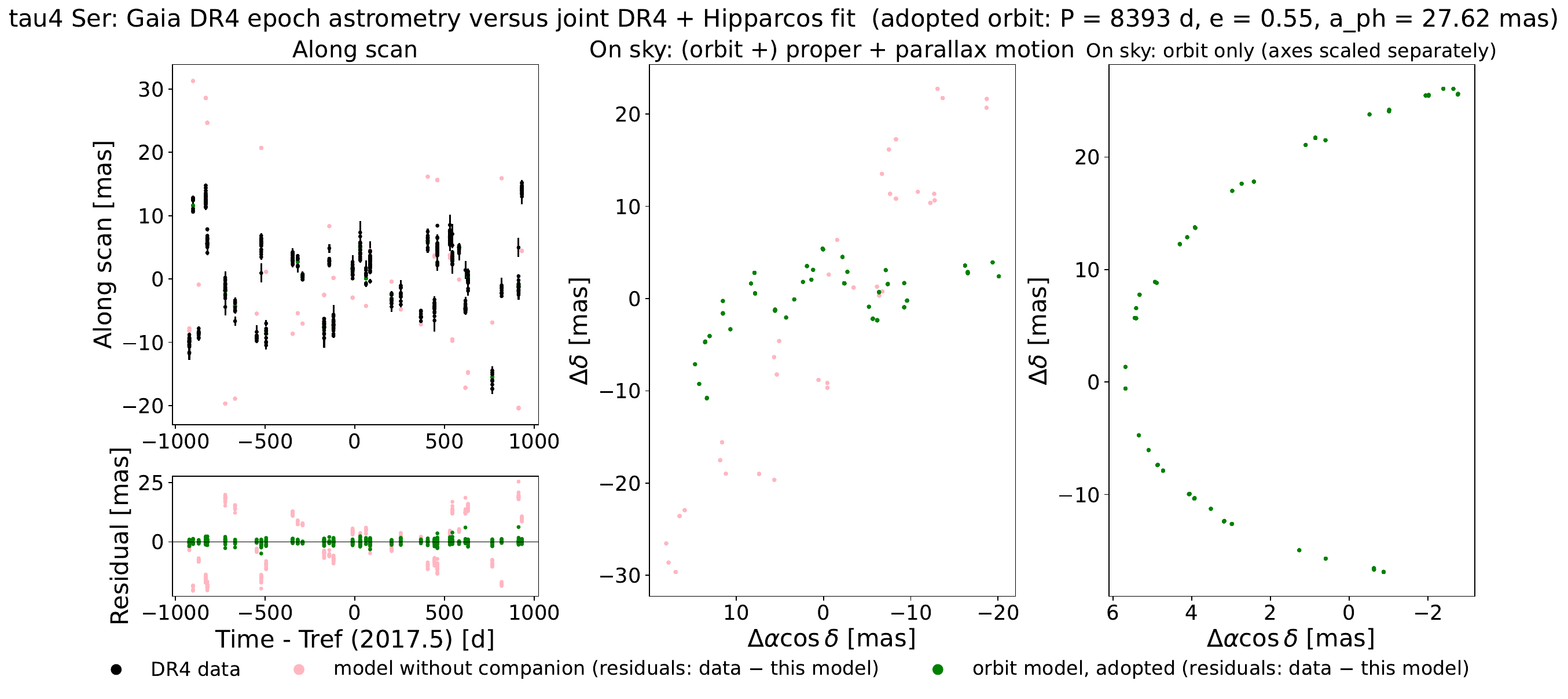}\\[2mm]
\includegraphics[width=0.90\textwidth]{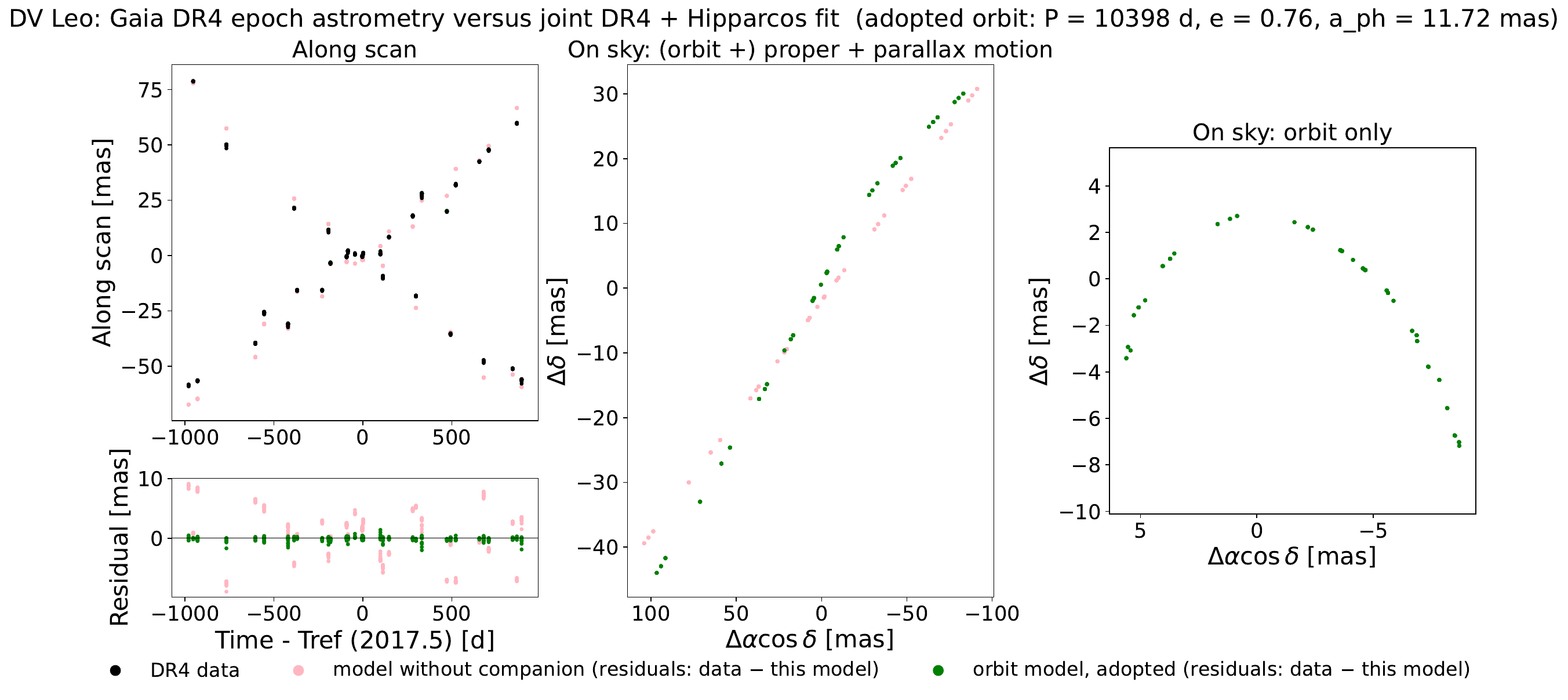}\\[2mm]
\caption{As Fig.~\ref{fig:fits1}, for V496\,Car, $\tau^4$\,Ser, DV\,Leo.}
\label{fig:fits6}
\end{figure*}

\begin{figure*}
\centering
\includegraphics[width=0.90\textwidth]{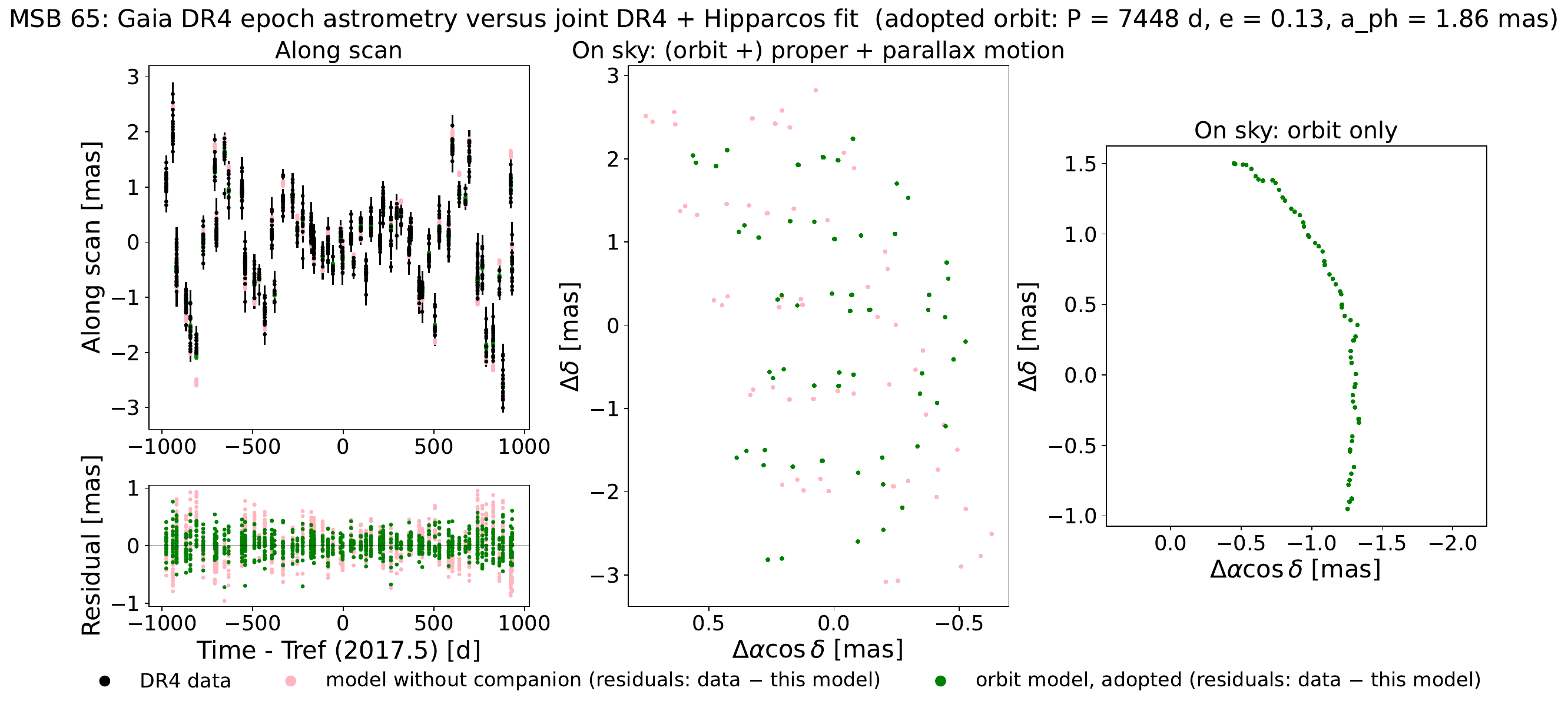}\\[2mm]
\includegraphics[width=0.90\textwidth]{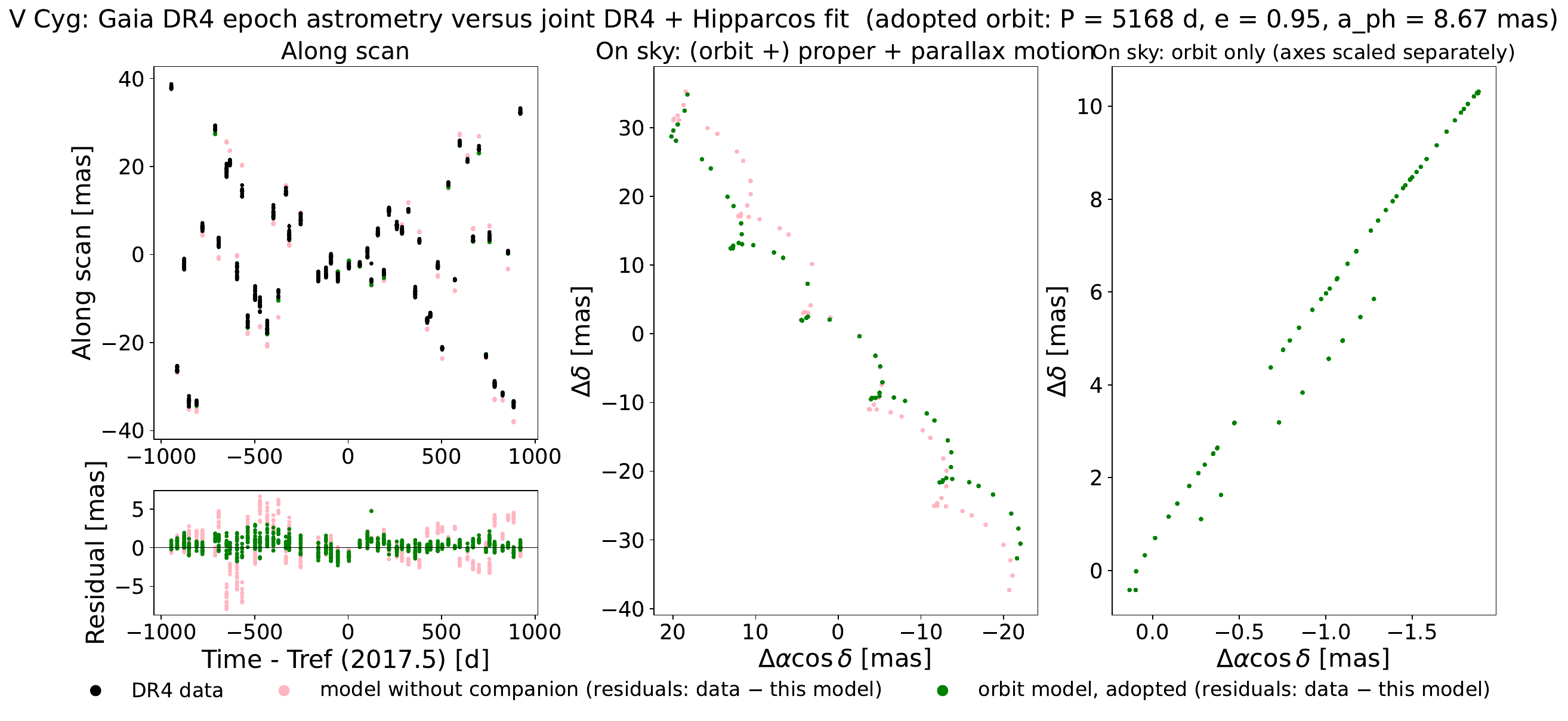}\\[2mm]
\includegraphics[width=0.90\textwidth]{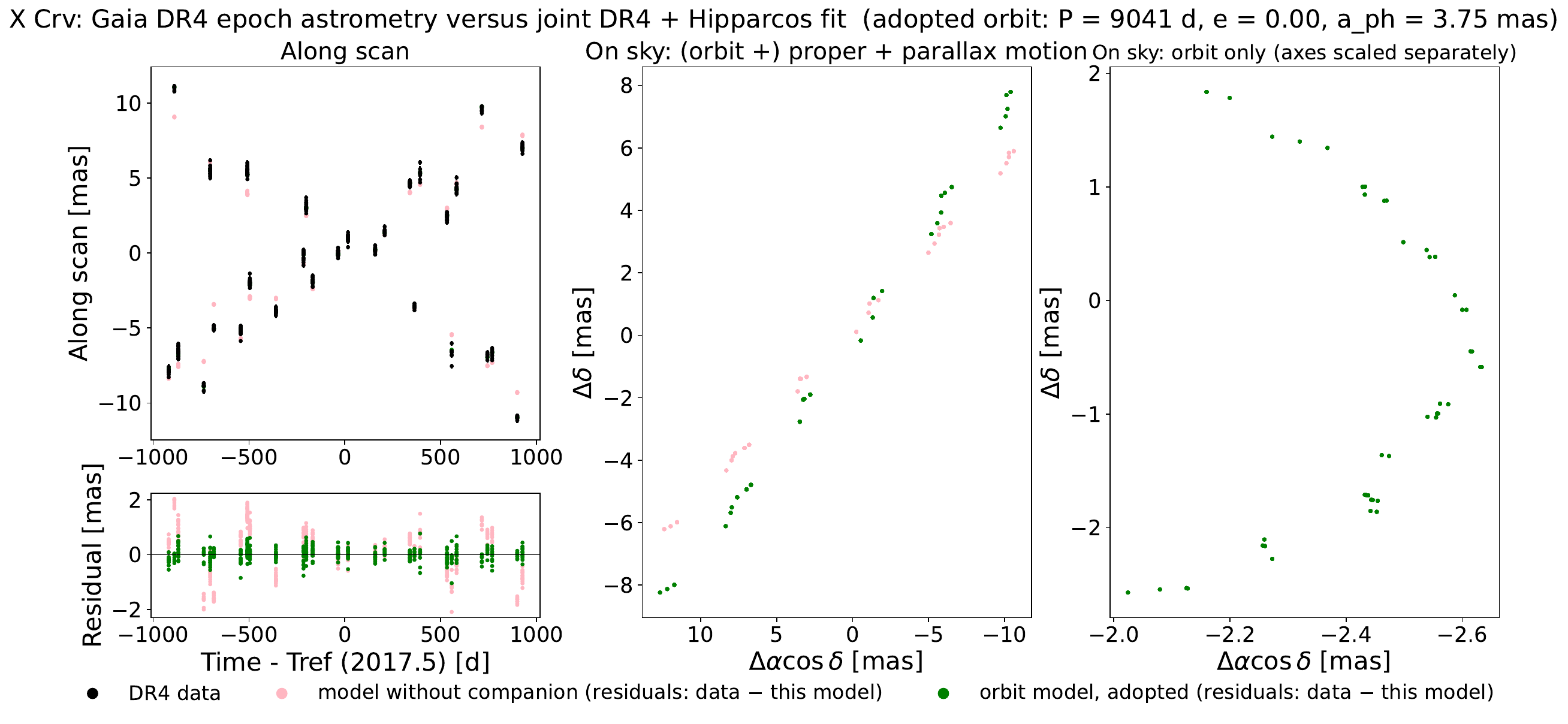}\\[2mm]
\caption{As Fig.~\ref{fig:fits1}, for MSB\,65, V\,Cyg, X\,Crv. The periods of these three stars are undetermined; the fits shown are maximum-likelihood solutions started at 7248, 5048 and 10\,319\,d.}
\label{fig:fits7}
\end{figure*}

Figures~\ref{fig:fits1}--\ref{fig:fits7} compare the DR4 epoch astrometry with the adopted solutions, i.e. the joint
DR4 + Hipparcos-2 maximum-likelihood fits within the most probable posterior mode (Sect.~\ref{sec:signif}), for the 18
orbits in order of increasing period, and for MSB\,65, V\,Cyg and X\,Crv, whose periods remain undetermined
(Sect.~\ref{sec:orbits}). Since these are maximum-likelihood fits, their elements differ slightly from the posterior
medians of Table~\ref{tab:orbits}. All 21 stars have a companion; the single-star model, fitted to the same DR4 and Hipparcos data, is shown only for
comparison. For stars with a large orbit, such as $\tau^4$\,Ser, a single proper motion cannot describe both missions,
and the single-star model then deviates strongly from the DR4 data.

\section{Injection--recovery tests}
\label{app:inj}
The injection tests ask one question: could the eccentricity of a star have arisen from a circular orbit, given the
sampling and noise of that particular star? They were made for the eight stars whose posterior excludes a circular
orbit ($P(e<0.05)<0.01$; Sect.~\ref{sec:ecc}). For each star, we determined the circular orbit ($e=0$, all other
parameters optimised) with the highest marginal likelihood for the real DR4 + IAD data. Its period differs from the
adopted one for several stars (Table~\ref{tab:inj}), since a circular orbit reproduces the DR4 arc best at a different
period. The DR4 abscissae were then replaced by this model plus a noise realisation drawn from the fitted covariance
(Eq.~\ref{eq:cov}), and the Hipparcos abscissae by the model plus Gaussian noise with the formal uncertainties and the
fitted Hipparcos jitter, keeping all time stamps, scan angles, parallax factors and fluxes. Each of the five
realisations per star was sampled with \texttt{UltraNest} with the same priors and settings as the real data, but
without the colour term (Sect.~\ref{sec:model}), which hardly affects the orbits. For each realisation, we computed the
median and 5th percentile of $e$ and $P(e<0.05)$ within the most probable period mode.

Table~\ref{tab:inj} compares these with the real posteriors. In all 40 realisations, the median eccentricity is
below the 5th percentile of the real posterior. For CT\,Cir and V1183\,Cyg, the circular orbit is recovered as nearly
circular ($e\approx0.04$--0.05); for QV\,Gem, V496\,Car and DV\,Leo, mostly with $e\approx0.1$; and for HD\,150922,
GM\,Lup and $\tau^4$\,Ser with $e\approx0.2$--0.3, which shows the bias towards non-zero eccentricities when DR4
covers only part of the orbit. In 39 of the 40 realisations, $P(e<0.05)$ is at least 0.06; the exception is a DV\,Leo
realisation recovered at a different period with $e=0.41$, still well below the eccentricity of the real data.

\paragraph{Detection sensitivity.} The estimate of Sect.~\ref{sec:why} follows from the noise of each star. The
uncertainty of $\aph$ is proportional to the astrometric noise, $\sigma_{\rm noise}=(\sigma_{\rm
jit}^2+\sigma_{\rm conv}^2)^{1/2}$, with a factor that depends on the coverage of the orbit: the median of
$\sigma_{\aph}/\sigma_{\rm noise}$ over the 80 converged screening orbits is 0.33 for $\Porb<1858$\,d, the DR4 time
span, 0.83 for 1858--3348\,d, and above 2 at longer periods, where the orbit becomes degenerate with the proper
motion. The significance criterion requires more than $\aph/\sigma_{\aph}\ge3$: an orbit adds eight parameters, such
that $\dBIC_{\rm DR4}<-10$ requires $(\aph/\sigma_{\aph})^2\gtrsim10+8\ln N\approx62$ for the median number of
$N=705$ CCD observations, i.e.\ $\aph/\sigma_{\aph}\gtrsim8$; the weakest significant orbits have
$\aph/\sigma_{\aph}=6.4$--7.8, and we adopted 7. With the noise $\sigma_{\rm noise}$ (median 0.21\,mas) and parallax
of the single-star fit of each star, the smallest detectable photocentre orbit gives $a_1$ and, with $M_1$
(Sect.~\ref{sec:stellar}) and Kepler's third law, the smallest detectable dark-companion mass. Its median over the
635 stars is 0.26\,$\Msun$ (quartiles 0.14--0.52) at $\Porb=1000$\,d, 0.44\,$\Msun$ (0.23--0.92) at 2000\,d and
0.32\,$\Msun$ (0.17--0.65) at 3000\,d. For a flat distribution of $q=M_2/M_1$ between 0.1 and 1, 68--87\% of the
companions at 1000--3000\,d lie above these limits (averaged over the stars). These numbers are approximate: a
luminous companion raises the limit, and the factor $\sigma_{\aph}/\sigma_{\rm noise}$ scatters by a factor of
two to three between stars.

\begin{table*}
\caption{Injection--recovery tests with circular orbits.}
\label{tab:inj}
\centering\small
\begin{tabular}{lrcc|rccc}
\toprule
 & \multicolumn{3}{c|}{Real data} & \multicolumn{4}{c}{Circular injections (5 realisations)}\\
Star & $\Porb$ [d] & $e$ & $e_{5\%}$ & $\Porb^{\rm inj}$ [d] & $e$ (range) & max $e_{5\%}$ & $P(e<0.05)$\\
\midrule
V1183\,Cyg & 3210 & 0.47 & 0.43 & 3223 & 0.05 (0.03--0.11) & 0.02 & 0.17--0.69 \\
CT\,Cir & 3432 & 0.38 & 0.33 & 2567 & 0.04 (0.03--0.05) & 0.00 & 0.53--0.75 \\
HD\,150922 & 3673 & 0.73 & 0.63 & 2580 & 0.22 (0.16--0.29) & 0.04 & 0.06--0.18 \\
QV\,Gem & 3674 & 0.57 & 0.50 & 2495 & 0.10 (0.06--0.13) & 0.02 & 0.12--0.43 \\
GM\,Lup & 7042 & 0.33 & 0.25 & 6165 & 0.18 (0.05--0.24) & 0.04 & 0.06--0.49 \\
V496\,Car & 7495 & 0.52 & 0.44 & 4357 & 0.07 (0.07--0.20) & 0.02 & 0.12--0.37 \\
$\tau^4$\,Ser & 8411 & 0.56 & 0.53 & 8013 & 0.26 (0.17--0.30) & 0.04 & 0.07--0.15 \\
DV\,Leo & 10450 & 0.76 & 0.73 & 5551 & 0.11 (0.09--0.41) & 0.30 & 0.00--0.28 \\
\bottomrule
\end{tabular}
\tablefoot{Real data: median and 5th percentile of $e$ within the most probable mode. Circular injections:
$\Porb^{\rm inj}$, period of the injected circular orbit (the maximum-likelihood circular orbit of the real data);
median of the posterior medians of $e$ of the five realisations and their range; largest 5th percentile of $e$; range
of $P(e<0.05)$.}
\end{table*}

\section{Stellar parameters and radii}
\label{app:radii}
\paragraph{Isochrone fit.} For each star, we compared the absolute magnitudes in $G$, $G_{\rm BP}$, $G_{\rm RP}$,
$J$, $H$, $K_s$ and, where reliable, WISE $W3$ and $W4$ with every point of the RGB, early-AGB and TP-AGB phases of
PARSEC v1.2S + COLIBRI isochrones \citep{bressan2012,marigo2017}, with ages $\log_{10}t=7.8$--10.05 in steps of 0.05
and $[{\rm M/H}]=-0.40$, $-0.20$, $+0.02$ and $+0.23$, computed with circumstellar dust for O-rich and C-rich stars.
The distance modulus was marginalised analytically with a Gaussian prior from the parallax (Sect.~\ref{sec:stellar}),
and the extinction over a grid $A_V=0$--3\,mag with a half-normal prior of width $(0.3+0.7\,d/{\rm kpc})$\,mag. Each
isochrone point was weighted by the number of stars it represents, i.e. by the \citet{kroupa2001} initial mass
function, a constant star-formation rate and a Gaussian prior on $[{\rm M/H}]$ ($-0.05\pm0.20$), such that the prior
accounts for the time a star spends in each evolutionary phase. Models with ${\rm C/O}>1$ were required for C stars,
and with ${\rm C/O}<1$ for M and S stars. To account for the uncertainties of model atmospheres of cool giants in the optical and for the variability of
the stars, whose 2MASS magnitudes are single-epoch measurements, we added systematic uncertainties in quadrature to
the catalogue values: 0.15\,mag for $G$ and $G_{\rm RP}$, 0.25\,mag for $G_{\rm BP}$, 0.20\,mag for 2MASS, 0.35\,mag
for saturated 2MASS magnitudes, and 0.40\,mag for $W3$ and $W4$ (circumstellar dust). These values are estimates
rather than a calibration, but they are conservative: the best-fitting isochrone points reach a median
$\chi^2/(N_{\rm band}-2)=0.3$, and only 2\% of the stars have $p(\chi^2)<0.01$. We quote posterior medians and 16th and 84th
percentiles of $L$, $T_{\rm eff}$, $R$, the current and initial masses, $[{\rm M/H}]$ and the evolutionary phase.

\paragraph{Interferometric radii.} Table~\ref{tab:radii} compares the radii derived from the SED fit with measured angular diameters. All angular sizes listed
are \emph{diameters}; the corresponding radius is $R=(\theta/2)\,d$, using the parallax of our fit.

\begin{table}
\caption{Photospheric radii compared with measured angular diameters.}
\label{tab:radii}
\centering\small
\setlength{\tabcolsep}{3pt}
\begin{tabular}{lccccc}
\toprule
Star & $\theta$ [mas] & Band & $R$ [au] & $R_{\rm SED}/R$ & $R_{\rm PMa\,cat}/R$\\
\midrule
$\pi^1$\,Gru & $18.37\pm0.18$ (UD) & $H$ & $1.53\pm0.07$ & 0.84 & 2.24\\
NQ\,Gem & $1.50\pm0.07$ (UD) & $K$ & $0.73\pm0.04$ & 0.91 & 1.19\\
V\,Hya & $14.5\pm0.3$ (UD) & $H$+$K$ & $3.17\pm0.21$ & 0.82 & 1.26\\
V\,Hya & $12.1\pm0.3$ (phot.) & -- & $2.65\pm0.18$ & 0.99 & 1.51\\
\bottomrule
\end{tabular}
\tablefoot{$\pi^1$\,Gru: \citet{paladini2018}; NQ\,Gem: \citet{vanbelle2013}; V\,Hya: mean near-infrared uniform-disc diameter
and photospheric diameter ($\theta_{{\rm UD},K}/1.2$) from \citet{zhaogeisler2012}. $R_{\rm PMa\,cat}$: radius derived from
the limb-darkened diameter listed in the PMa catalogue \citep{kervella2022}.}
\end{table}

The radii of the PMa catalogue \citep{kervella2022} follow from the $V-K$ surface-brightness relation of \citet{kervella2004}, calibrated
on dwarfs and subgiants up to spectral type M2 ($V-K\lesssim4.1$), whereas our stars have $V-K=4.7$--8.5, and their $V$ magnitudes are affected by
large-amplitude variability, TiO absorption and circumstellar extinction. For our sample, the ratio of these radii to
ours increases with $V-K$ (Spearman $\rho=0.72$), from 1.35 at $V-K=5$--6 to 2.1 above 8 (medians), whereas the
distances agree (median parallax ratio 0.98). With these radii, five of the 18 systems (CI\,Cyg, HD\,150922, V\,Hya,
$\pi^1$\,Gru and V1183\,Cyg) would overflow their Roche lobe at periastron.

\section{Red-noise parameters}
\label{app:rednoise}
The noise model of each fit (Sect.~\ref{sec:model}) contains two terms in addition to the formal along-scan
uncertainties: a white jitter, $\sigma_{\rm jit}$, added in quadrature to every CCD transit, and a correlated
(red-noise) term that describes the convection-induced photocentre motion as an isotropic two-dimensional random
walk with a restoring force, of root-mean-square amplitude $\sigma_{\rm conv}$ along any direction and correlation time
$\tau_{\rm conv}$. The jitter absorbs scatter between the CCD transits of a single field-of-view passage, which lasts less
than a minute, and therefore cannot be caused by convection; $\sigma_{\rm conv}$ describes displacements that persist from
one visit to the next.

\begin{figure*}
\centering
\includegraphics[width=\textwidth]{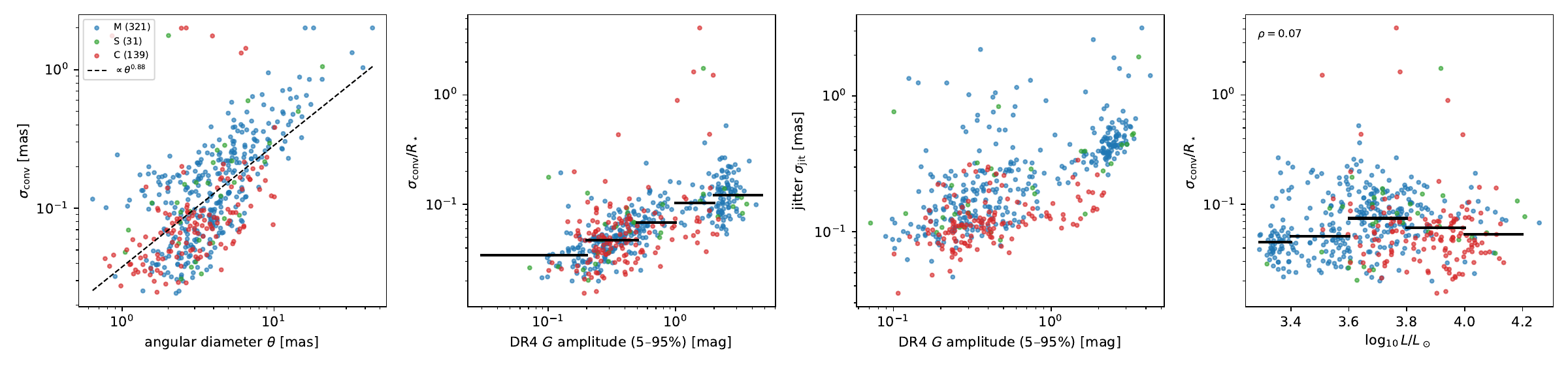}
\caption{Fitted noise parameters of the 491 stars without an orbit, acceleration, jerk or variability-induced motion and with a $\sigma_{\rm conv}$
detected at $3\sigma$, coloured by chemical type (Sect.~\ref{sec:rednoise}). Left: amplitude of the convection-induced
photocentre motion versus the angular diameter $\theta=2R_1\varpi$, with a power-law fit. Middle: $\sigma_{\rm conv}$
in units of the photospheric radius versus the $G$-band amplitude (5--95\% range of the DR4 epoch photometry; black
bars: medians per amplitude bin). Third: white jitter versus the $G$-band amplitude. Right: $\sigma_{\rm conv}/R_1$ versus the luminosity from the SED fit (black bars: medians per bin of 0.2\,dex).}
\label{fig:rednoise}
\end{figure*}

Figure~\ref{fig:rednoise} is based on the single-star fits of the 598 stars that have neither a significant orbit nor a
significant acceleration, jerk or variability-induced motion in DR4, because in the other stars the noise terms partly absorb the orbital motion. Of these, the
491 stars in which $\sigma_{\rm conv}$ differs from zero by more than $3\sigma$ are shown. To compare stars at different
distances, we expressed $\sigma_{\rm conv}$ in units of the photospheric radius $R_1$ from the SED fit
(Sect.~\ref{sec:stellar}), i.e.\ $\sigma_{\rm conv}/R_1=\sigma_{\rm conv}/(\varpi R_1)$ with $R_1$ in au, and
computed the angular diameter $\theta=2R_1\varpi$. As pulsation amplitude we used the 5--95\% range of the $G$
magnitudes of the DR4 epoch photometry, i.e.\ of the same transits that enter the astrometric fit and the VIM
regressor, which is available for all 491 stars. For the 265 of them in the Gaia DR3 long-period-variable catalogue
\citep{lebzelter2023}, it correlates tightly with the DR3 $G$-band amplitude ($\rho=0.97$) and is on average 2.4 times
larger.

The left panel shows that $\sigma_{\rm conv}$ grows with the angular size of the star. The power-law fit,
$\sigma_{\rm conv}\propto\theta^{0.88}$, is slightly flatter than proportional, i.e.\ larger stars have a somewhat smaller
$\sigma_{\rm conv}/R_1$ (Spearman $\rho=-0.07$). The scatter around this relation is a factor of 2.0 (0.30\,dex, rms) and is
not random. The middle panel shows that it is mainly set by the pulsation amplitude: the median $\sigma_{\rm conv}/R_1$
(black bars) rises from 0.03 for amplitudes below 0.2\,mag (61 stars) to 0.05 (0.2--0.5\,mag, 219 stars), 0.07
(0.5--1\,mag, 69 stars), 0.10 (1--2\,mag, 48 stars) and 0.12 above 2\,mag (94 stars). The residuals of the
$\sigma_{\rm conv}$--$\theta$ relation correlate with the amplitude with $\rho=0.74$, while they show no correlation
with the pulsation period of the DR3 catalogue ($\rho=0.03$) or the luminosity ($\rho=0.08$; the right panel shows $\sigma_{\rm conv}/R_1$ itself, $\rho=0.07$, with medians of 0.045--0.075 in bins of 0.2\,dex in $\log_{10}L$). The weaker anti-correlations with $T_{\rm eff}$ ($\rho=-0.39$) and $M_1$
($\rho=-0.38$) reflect that the cool, low-mass stars are predominantly the large-amplitude Mira variables. The same
holds for the chemical type: the median amplitude is 0.50\,mag for the M-type stars, but 0.44 and 0.36\,mag for the
S- and C-type stars, and at amplitudes of 0.2--0.5\,mag, where most C-type stars lie, the M- and C-type stars have the
same median $\sigma_{\rm conv}/R_1=0.047$.

The right panel shows the jitter, which also increases with the amplitude ($\rho=0.65$, and 0.85 for the 265 stars of
the DR3 long-period-variable catalogue), from a median of 0.11\,mas below 0.2\,mag to 0.46\,mas above 2\,mag. Since the jitter cannot originate from convection, this
indicates that part of the noise of large-amplitude variables is instrumental, for instance through calibration
errors that depend on the magnitude and colour of the source, both of which vary strongly over the pulsation cycle. As
the jitter and $\sigma_{\rm conv}$ are constrained by variations on different timescales (within a visit and between
visits), the trend of $\sigma_{\rm conv}$ with amplitude is not a direct consequence of the jitter trend, but an
instrumental contribution to $\sigma_{\rm conv}$ cannot be excluded either (Sect.~\ref{sec:rednoise}).

\paragraph{Chromatic test.} A specific instrumental effect is the chromaticity of the centroids. DR4 corrects it
with one effective wavenumber per source, whereas the BP$-$RP colour of our stars varies over the pulsation cycle by a
median of 0.37\,mag (5--95\% range), and by 1.2--2.2\,mag for amplitudes above 1\,mag. The remaining chromatic
shift, proportional to the colour factor of each CCD observation, is common to the CCDs of a transit and changes
between visits. We refitted the single-star model (DR4 alone, with the pseudocolour term) of all 598 stars with one
additional linear parameter that multiplies the colour factor by the deviation of the BP$-$RP colour of the transit
from its mean; for transits without BP/RP photometry (27\%), the colour was taken from a linear relation between
BP$-$RP and $G$ for the same star. The term is significant ($>3\sigma$) for 191 stars (32\%): 8\% for amplitudes
below 0.2\,mag and 71--78\% above 1\,mag. It does not, however, absorb the red noise: the ratio of $\sigma_{\rm conv}$
with and without the term has a median of 1.00 (5--95\%: 0.90--1.08), the correlation of $\sigma_{\rm conv}/R_1$
with the amplitude is unchanged ($\rho=0.74$ in both cases), $\tau_{\rm conv}$ remains at the lower bound for 60\%
of the stars, and the white jitter decreases by only 2\% for amplitudes above 1\,mag. The parallaxes change by a
median of $0.05\sigma$ (at most $0.8\sigma$). Colour-dependent shifts thus exist, but they are not what we interpret
as convection-induced photocentre motion, at least to the extent that they scale linearly with BP$-$RP.

The correlation time is not resolved: $\tau_{\rm conv}$ is at the lower bound of 20\,d for 59\% of the stars and below
75\,d for 92\% (95\% below 83\,d), and it shows no significant correlation with any stellar parameter ($|\rho|\le0.19$). For the 18 orbit
stars, the noise parameters of the orbital fits are listed in the online table. In most of them, $\sigma_{\rm conv}$ is
small or at the lower bound of the fit, as part of the photocentre motion is attributed to the orbit; the largest
values are found for $\pi^1$\,Gru (0.43\,mas), V\,Hya (0.30\,mas), and DV\,Leo, CL\,Hyi and V496\,Car
(0.15\,mas).

\paragraph{Screening without correlated noise.} We repeated the screening of the full sample with a white jitter only,
keeping all other settings. The number of stars that pass our DR4 criterion (Sect.~\ref{sec:search}) rises from 16, all
of them among our orbits, to 41, of which 24 are not among our orbits; with the VIM term included, 37 and 19. None of
these 24 is a reliable new orbit. Twelve have $\Porb<1000$\,d; they are single stars in our analysis, and only two of
them are PMa binary candidates: these are most likely convective photocentre motions fitted as orbits. The other 12
have periods of 1100--7300\,d. Eight of them are PMa binary candidates and thus belong to the 115 PMa candidates without
an orbital solution (Sect.~\ref{sec:why}): T\,Dra, V\,Cyg and BD$+$55\,1458, which we classify as an acceleration, an
orbit of undetermined period and a jerk, and CH\,Cyg, AW\,Cyg, S\,Cep, U\,Cir and RT\,Cnc. These stars have a
companion, but once the correlated noise is included, their DR4 data no longer constrain its orbit: without that noise
term, the convective photocentre motion is attributed to the orbit, which turns a weak curvature of the motion into an
apparently significant, but unreliable, orbital solution. The remaining four (R\,Oct, U\,Dor, R\,For and AS\,Pup) show
no companion signal at all. The DR4 acceleration solutions show the same effect (Appendix~\ref{app:dr4q}): 99 of the 109
stars with such a solution are single stars in our analysis.

\section{Tidal evolution along the TP-AGB}
\label{app:tides}
\paragraph{Set-up.} The integrations of Sect.~\ref{sec:tidesagb} follow each system along the remaining PARSEC +
COLIBRI TP-AGB track of its median initial mass, with the dark-companion mass as $M_2$. Primaries that are not most likely on the
TP-AGB start at the first thermal pulse. Integrating the same tide over their remaining RGB, core-helium-burning and
early-AGB evolution along the isochrones lowers $e$ at the first pulse by less than 0.02 for the six RGB candidates,
and by 0.03 and 0.06 for HD\,191226 and QV\,Gem ($\ft=0.1$); none of them fills its Roche lobe before the first pulse. Besides the scaling factors $\ft$ and $s_{\rm w}$ of these toy models
(Sect.~\ref{sec:tidesagb}), we compared three
variants of the angular-momentum budget of the orbit (models r, s and w below), each integrated for $\ft=0.1$--100
(Table~\ref{tab:tides}). For the adopted variant (w), we also varied $s_{\rm w}$ (Table~\ref{tab:require}).

\paragraph{Tidal efficiency $\ft$.} The tide is the equilibrium tide of \citet{hut1981}, scaled by $\ft$ (Sect.~\ref{sec:tidesagb}). We varied $\ft$ from 0.01 to 100 ($\ft=0.1$--100 in Table~\ref{tab:tides},
0.01--1 in Table~\ref{tab:require}). The value $\ft=1$ corresponds to the prescription of \citet{zahn1977} with the
empirical calibration of \citet{verbunt1995}, obtained from 28 binaries in open clusters with first-ascent and clump K
giants of 1.3--2.3\,$\Msun$ (their Table~2), not from AGB stars.

Weaker tides ($\ft<1$) follow from the detailed calculations of \citet{esseldeurs2024}, who computed the tidal
dissipation from linear tidal theory along stellar-evolution models. Their prescription requires the interior
structure of the convective envelope (density and convective-velocity profiles) along a detailed stellar-evolution
model, which would have to be computed for each system, for instance with MESA \citep{paxton2011,jermyn2023}; models
with this full tidal theory for each system are left to future work. We therefore used the equilibrium tide of
\citet{hut1981} with the calibration of \citet{verbunt1995}, which needs only global quantities ($M_1$, $M_{\rm env}$,
$R_1$, $L$). These are provided by the PARSEC + COLIBRI isochrones that give our stellar parameters
(Sect.~\ref{sec:stellar}), which keeps the orbital-evolution models consistent with the stellar parameters and allows
all systems to be integrated over a grid of $\ft$ and $s_{\rm w}$. The prescription of \citet{esseldeurs2024} then
serves as a benchmark for $\ft$. Among other differences with that of \citet{verbunt1995}, the turbulent viscosity is
reduced when the tidal forcing is faster than the convective motions \citep{duguid2020}: it is multiplied by
$F(\omega_{\rm t}t_{\rm c})$ of their Eq.~12, which drops from 5 for slow tides to $\frac{1}{2}(\omega_{\rm
t}t_{\rm c})^{-1/2}$ for $0.01<\omega_{\rm t}t_{\rm c}<5$, with $\omega_{\rm t}$ the tidal forcing frequency.
Computed for our orbits along the TP-AGB of a stellar-evolution model with an initial mass of 2--3\,$\Msun$, i.e. for
AGB and not for red-giant primaries, the ratio of this circularisation rate to that of \citet{verbunt1995} is
$\ft\approx0.1$--0.5. Since $t_{\rm c}$ and the orbital period change as the star evolves, $\ft$ changes along the
evolution of each system, such that a constant $\ft$ is a simplification.

Stronger tides ($\ft>1$) are suggested by the Gaia DR3 binaries on the lower RGB, which are circularised out to
about twice the $a/R$ predicted by the tidal models of \citet{dewberry2025}; for a tidal rate $\propto(R/a)^8$,
such a mismatch corresponds to $\ft\approx2^8\approx250$. Near the tip of the RGB, however, where the giants are
largest and resemble our AGB stars most, these models reproduce the observed envelope (Sect.~\ref{sec:j09}). The
additional dissipation in the smaller giants may come from internal gravity waves in their
radiative cores \citep{dewberry2025,esseldeurs2024}. We therefore regard $\ft=10$ and 100 as upper
bounds rather than expectations.

\paragraph{Wind--companion interaction $s_{\rm w}$.} The wind changes the orbit through the mass that the companion
accretes, a fraction $\beta$ of the mass lost by the AGB star, and through the specific orbital angular momentum $\eta$
(in units of that of the binary) that the lost gas carries away. For $s_{\rm w}=1$, $\beta$ and $\eta$ follow the fits
of \citet{saladino2019a} to their hydrodynamical simulations, as implemented by \citet[][Eqs.~18--27 of their
Methods]{esseldeurs2026}: functions of $q=M_2/M_1$ and $v_\infty/v_{\rm orb}$, orbit-averaged for eccentric orbits,
with the accreted mass added to $M_2$. For $s_{\rm w}=0$, the standard choice in binary population synthesis, the companion accretes at the
Bondi--Hoyle--Lyttleton rate ($\beta_{\rm BHL}$ of \citealt{hurley2002}, Eq.~6, with $\alpha_{\rm W}=3/2$) and the rest
of the wind leaves isotropically from the AGB star ($\eta_{\rm iso}=q^2/(1+q)^2$). Intermediate values interpolate linearly,
$\beta\rightarrow\beta_{\rm BHL}+s_{\rm w}(\beta-\beta_{\rm BHL})$ and $\eta\rightarrow\eta_{\rm iso}+s_{\rm w}(\eta-\eta_{\rm iso})$.
For $v_\infty$, we adopted the CO expansion velocity: 14\,km\,s$^{-1}$ for $\pi^1$\,Gru
\citep{doan2017}, 15\,km\,s$^{-1}$ for the slow outflow of V\,Hya \citep{knapp1997}, 14.4\,km\,s$^{-1}$ for
$\tau^4$\,Ser \citep{olofsson2002}, and the sample medians of 7.5\,km\,s$^{-1}$ (M and S stars) and 11\,km\,s$^{-1}$
(C stars) of \citet{ramstedt2006} for the others. For $v_\infty/v_{\rm orb}\lesssim0.5$ and $M_1/M_2\lesssim2$, $\eta$
reaches the maximum of 0.6 found in the simulations \citep[][Eq.~7]{saladino2019a}; below
$v_\infty/v_{\rm orb}\approx0.3$ and for $M_1/M_2>4$ (CI\,Cyg, HD\,191226, V523\,Mon, HD\,150922), the fits are
extrapolated.

\paragraph{Angular-momentum budget: three model variants.} The three variants differ in how the wind and the spin of
the AGB star enter the angular-momentum budget of the orbit; in each, the tide is scaled by $\ft$ as above. In the
reference model (r), the wind is isotropic, the AGB star rotates pseudo-synchronously
and its spin angular momentum is neglected, such that the tide conserves $a(1-e^2)$.

In the spin--orbit model (s), the spin $\Omega$ is integrated with the tidal torque of \citet{hut1981}, with the moment
of inertia $k^2M_{\rm env}R_1^2$ ($k^2=0.1$, the value for giant envelopes of \citealt{hurley2000}, or 0.2, close to the
0.21 of an $n=3/2$ polytrope) and an initially pseudo-synchronous or non-rotating star. The tide conserves the sum of
orbital and spin angular momentum, and the wind removes, in addition to its orbital angular momentum, the specific spin
angular momentum $\frac{2}{3}R_1^2\Omega$ of the envelope \citep{hurley2000}. Spinning up the expanding envelope and the
spin angular momentum lost in the wind both drain the orbit.

In the adopted slow-wind model (w), the reference tide is combined with the wind--companion interaction for
$s_{\rm w}=1$ and the observed wind velocities. Without accretion and with $\eta=\eta_{\rm iso}$, it reduces to the
reference model.

\paragraph{Results.} Table~\ref{tab:tides} summarises the outcome. With an isotropic wind (r), the orbits widen and
eight to ten of the 18 systems remain detached. The tides circularise none of the eight eccentric orbits for $\ft=0.1$,
two or three for $\ft=0.3$--1 and five to seven for $\ft=10$--100; the others remain eccentric or, mostly for $\ft=0.1$, fill
their Roche lobe while still eccentric. Spin--orbit coupling (s) changes these numbers by at most two systems. With the
slow wind (w), the orbits shrink and only three systems remain detached. The tides then circularise more orbits at the
same $\ft$ (three for $\ft=0.3$ and six for $\ft=1$), since they act at smaller separations, whereas for $\ft=0.1$ six of the
eight eccentric orbits fill their Roche lobe while still eccentric.

\paragraph{Robustness.} (1)~Wind velocities of 10 and 15\,km\,s$^{-1}$ instead of the sample medians give the same counts
in Table~\ref{tab:tides} within one system. (2)~The tracks are those of the fitted metallicity; with solar-metallicity
tracks for all stars, the counts change by at most two systems. (3)~For $v_{\rm orb}$, we used the circular relative
velocity at the semi-major axis, $[G(M_1+M_2)/a]^{1/2}$; the relative velocity at periastron or apastron, or $\beta$
and $\eta$ averaged over the orbit with the local velocity, change the counts by at most one system.
(4)~The isochrone tracks sample each thermal-pulse cycle at about a dozen phases. Only for $M_{\rm ini}\gtrsim2.2\,\Msun$
does the first point after the helium-shell flash fall on the brief (a few hundred years) radius maximum, of up to
30--60\%; at lower masses it falls in the subsequent dip. Adding this maximum to every cycle, with the amplitude
derived from the well-sampled cycles as a function of core mass, changes the counts in Tables~\ref{tab:tides}
and~\ref{tab:require} by at most one system. Even with a maximum of at least 30\% in every cycle, which overestimates
it at low core mass, the counts for $\ft\le0.1$ change by at most one system. For $\ft=0.3$--1, Roche-lobe overflow then
starts up to one pulse cycle earlier, while more orbits are still eccentric: 9 or 10 instead of 7 or 8 of the 14
long-period orbits keep $e\ge0.05$ for $\ft=0.3$, still fewer than the 12 observed today and the 45 of 47 descendants, so that the
requirement $\ft\lesssim0.1$ holds.

\begin{table}
\caption{Outcome of the tidal integrations along the remaining TP-AGB (median initial masses).}
\label{tab:tides}
\centering
\small
\setlength{\tabcolsep}{3pt}
\setlength{\tabcolsep}{1.8pt}
\begin{tabular}{r|ccc|ccc|ccc|ccc}
\hline\hline
 & \multicolumn{3}{c|}{r} & \multicolumn{3}{c|}{s} & \multicolumn{3}{c|}{w} & \multicolumn{3}{c}{Detached}\\
$\ft$ & C & R & E & C & R & E & C & R & E & r & s & w\\
\hline
0.1 & 0 & 5 & 3 & 1 & 4 & 3 & 0 & 6 & 2 & 8  & 7    & 3\\
0.3 & 2 & 1 & 5 & 2 & 1 & 5 & 3 & 3 & 2 & 10 & 9    & 3\\
1   & 3 & 1 & 4 & 3 & 1 & 4 & 6 & 1 & 1 & 10 & 8--9 & 3\\
10  & 5 & 1 & 2 & 5 & 1 & 2 & 7 & 1 & 0 & 10 & 8--9 & 3\\
100 & 7 & 1 & 0 & 7 & 1 & 0 & 7 & 1 & 0 & 10 & 8--9 & 3\\
\hline
\end{tabular}
\tablefoot{C, R, E: fate of the eight orbits that are eccentric at high confidence
(Sect.~\ref{sec:ecc}), which either circularise ($e<0.05$) before any Roche-lobe overflow at periastron (C), fill their
Roche lobe at periastron while still eccentric (R, $e\ge0.05$), or remain eccentric until the end of the AGB (E); for each
model, C + R + E = 8. Detached: number of the 18 systems that never fill their Roche lobe at periastron. r: reference
model (isotropic wind, pseudo-synchronous rotation, spin angular momentum neglected); s: with spin--orbit coupling
(range over $k^2=0.1$, 0.2 and an initially pseudo-synchronous or non-rotating star); w: slow wind with the observed
expansion velocities (adopted). Final periods of the detached systems: 2900--19\,400\,d (r), 3800--18\,700\,d (s) and
2900--9000\,d (w) for $\ft=0.1$, 2900--17\,700\,d, 3600--15\,100\,d and 2800--6500\,d for $\ft=1$, and 2900--12\,500\,d,
3700--12\,100\,d and 2100--5500\,d for $\ft=100$.}
\end{table}

\paragraph{What the data require.} To confront the toy models with the descendants, we repeated the slow-wind
integrations (model w) for $\ft=0.01$--1 and $s_{\rm w}=0$, 0.25, 0.5 and 1, and
compared the end points of our 14 long-period systems with the orbits of the Ba, CH and
extrinsic S stars, from Fig.~2 of \citet{vanwinckel2025} (Table~\ref{tab:require}). In the same period range
($\Porb\ge2896$\,d), 45 of the 47 descendants are eccentric ($e\ge0.05$), as are 12 of our 14 long-period systems today.
For $\ft\lesssim0.1$, 10--12 of them remain eccentric, whatever $s_{\rm w}$; for $\ft=0.3$ only seven or eight, and for
$\ft=1$ three to six. The eccentricities of the descendants thus require $\ft\lesssim0.1$, at the lower end of the theoretical prescription of \citet{esseldeurs2024} for AGB stars
($\ft\approx0.1$--0.5). The wind--companion interaction mainly changes the final periods: for $\ft\lesssim0.1$, their median changes
by $+25$\% for $s_{\rm w}=0$ and by $-19$ to $-30$\% for $s_{\rm w}=1$, and for $\ft\ge0.3$ by up to $-54$\%. Since the
periods of the descendants are shaped by the selection effects of their radial-velocity surveys, we do not use them as a
constraint. In all models,
7--11 of the 14 systems remain detached or transfer mass stably (9--12 including marginally stable cases), and the
companions accrete a median of 0.09--0.14\,$\Msun$ before the onset of mass transfer.

\begin{table}
\caption{End points of our 14 long-period systems for tidal efficiency $\ft$ and wind--companion interaction
$s_{\rm w}$, to be compared with the descendants.}
\label{tab:require}
\centering
\small
\begin{tabular}{rcccc}
\hline\hline
$\ft$ & $s_{\rm w}=0$ & $s_{\rm w}=0.25$ & $s_{\rm w}=0.5$ & $s_{\rm w}=1$\\
\hline
0.01 & 12 / 6550 & 12 / 5030 & 12 / 4120 & 12 / 3270\\
0.03 & 12 / 6550 & 12 / 5030 & 12 / 4110 & 12 / 3160\\
0.1  & 12 / 6530 & 11 / 5030 & 10 / 4110 & 11 / 3090\\
0.3  & 8 / 6450  & 7 / 4970  & 7 / 4110  & 7 / 2970\\
1    & 6 / 6440  & 5 / 4200  & 5 / 3390  & 3 / 2490\\
\hline
\end{tabular}
\tablefoot{Each entry gives the number of the 14 long-period systems ($\Porb\ge2896$\,d) with $e\ge0.05$ and their
median period (d), at the end of the AGB or, if earlier, at the onset of Roche-lobe overflow at periastron. Today: 12 and
4230\,d. Ba, CH and extrinsic S stars with $\Porb\ge2896$\,d (47 systems, digitised from Fig.~2 of
\citealt{vanwinckel2025}): 45 with $e\ge0.05$. $\ft$: scaling of the equilibrium tide ($\ft=1$:
\citealt{verbunt1995}). $s_{\rm w}$: scaling of the wind--companion interaction, from Bondi--Hoyle--Lyttleton accretion
with an otherwise isotropic wind ($s_{\rm w}=0$) to the fits of \citet{saladino2019a} ($s_{\rm w}=1$). All integrations
use the observed wind velocities and the median initial masses (model w of Table~\ref{tab:tides} for $s_{\rm w}=1$).}
\end{table}

\begin{table*}
\caption{Predicted outcome for the 18 orbits at the end of the TP-AGB (adopted model: $\ft=0.1$, $s_{\rm w}=1$).}
\label{tab:outcomes}
\centering
\small
\begin{tabular}{lrrrrrlrrrc}
\hline\hline
Star & \multicolumn{2}{c}{Today} & \multicolumn{2}{c}{End of AGB} & $M_1/M_2$ & Mass transfer & \multicolumn{3}{c}{$\Porb$ after mass transfer [d]} & Channel\\
 & $\Porb$ [d] & $e$ & $\Porb$ [d] & $e$ & & & $\delta=0$ & $\delta=0.3$ & $\delta=0.5$ & \\
\hline
CI\,Cyg & 834 & 0.19 & 779 & 0.00 & 4.94 & CE & -- & -- & -- & C \\
HD\,191226 & 1203 & 0.07 & 1206 & 0.05 & 4.91 & CE & -- & -- & -- & C \\
V523\,Mon & 1309 & 0.29 & 1168 & 0.00 & 6.97 & CE & -- & -- & -- & C \\
NQ\,Gem & 1322 & 0.04 & 1135 & 0.00 & 1.91 & marginal & 2100 & 307 & 85 & circ. \\
CL\,Hyi & 2896 & 0.17 & 1858 & 0.05 & 1.23 & stable & 2949 & 1359 & 811 & B \\
V1183\,Cyg & 3210 & 0.47 & 2430 & 0.39 & 1.64 & marginal & 3021 & 1060 & 527 & B \\
CT\,Cir & 3432 & 0.38 & 1648 & 0.09 & 1.20 & marginal & 5728 & 1433 & 569 & B \\
HD\,150922 & 3673 & 0.73 & 1956 & 0.60 & 6.09 & CE & -- & -- & -- & C \\
QV\,Gem & 3674 & 0.57 & 3767 & 0.57 & 3.90 & CE & -- & -- & -- & C \\
DH\,Eri & 4065 & 0.04 & 1718 & 0.02 & 1.46 & stable & 1935 & 1081 & 733 & circ. \\
EW\,Leo & 4098 & 0.07 & 1726 & 0.00 & 1.56 & marginal & 3053 & 814 & 337 & circ. \\
$\pi^1$\,Gru & 4355 & 0.03 & 3296 & 0.01 & 0.73 & stable & 17541 & 5570 & 2592 & circ. \\
V\,Hya & 6225 & 0.15 & 6454 & 0.15 & 0.77 & stable & 37880 & 10952 & 4788 & A \\
HQ\,Eri & 6582 & 0.11 & 2894 & 0.08 & -- & detached & -- & -- & -- & B \\
GM\,Lup & 7042 & 0.33 & 6804 & 0.28 & -- & detached & -- & -- & -- & A \\
V496\,Car & 7495 & 0.52 & 4394 & 0.48 & 1.33 & marginal & 9964 & 2943 & 1305 & A \\
$\tau^4$\,Ser & 8411 & 0.56 & 7488 & 0.50 & 0.76 & stable & 48401 & 13482 & 5750 & A \\
DV\,Leo & 10450 & 0.76 & 9014 & 0.62 & -- & detached & -- & -- & -- & A \\
\hline
\end{tabular}
\tablefoot{End of AGB: end of the TP-AGB or, if earlier, onset of Roche-lobe overflow at periastron. $M_1/M_2$: at that
onset. Mass transfer: stable for $M_1/M_2<q_{\rm crit}$ \citep{hjellming1987}, marginal for $q_{\rm crit}\le
M_1/M_2<2$, common envelope (CE) for larger ratios (our systems have $M_1/M_2\le1.9$ or 3.9--7), detached without
Roche-lobe overflow. $\Porb$ after mass transfer: transfer of the remaining envelope with a fraction $\delta$ lost
through the outer Lagrange point and the rest re-emitted (this appendix), for stable and marginal cases. Channel as
in Fig.~\ref{fig:scheme}: A, eccentric ($e\ge0.05$) and $\Porb\gtrsim2900$\,d at the end of the AGB; B, eccentric and
shorter; C, common envelope; circ., circular at the end of the AGB, followed by stable or marginally stable mass
transfer, or detached (the alternative route in Fig.~\ref{fig:scheme}). CL\,Hyi lies on the border between B and circ.: including its
evolution before the first thermal pulse, the orbit widens through mass loss on the RGB, and $e$ at the end of the AGB drops to 0.04.}
\end{table*}

\begin{figure*}
\centering
\includegraphics[width=\textwidth]{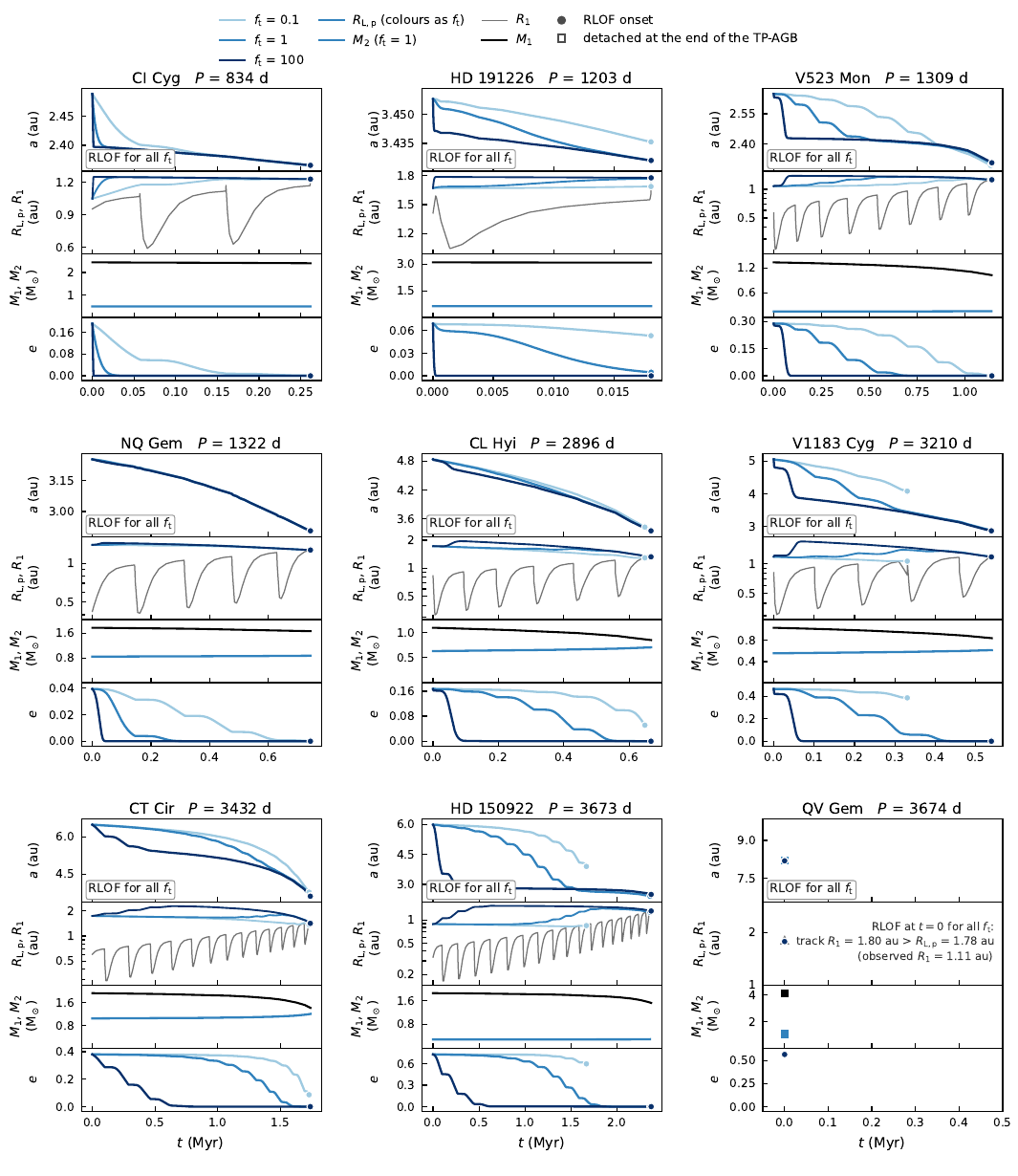}
\caption{Evolution of the orbits in the adopted slow-wind model, for the nine shortest periods. $t=0$: start of the
integration, i.e. the star's current position on its TP-AGB track if it is most likely on the TP-AGB, else the first
thermal pulse. Per system, from top to bottom: semi-major axis $a$ for $\ft=0.1$, 1 and 100 (light to dark blue);
Roche-lobe radius at periastron $R_{\rm L,p}$ for the same $\ft$ and stellar radius $R_1$ (grey); $M_1$ (black) and
$M_2$ ($\ft=1$); eccentricity. Since the tide conserves $a(1-e^2)$, $R_{\rm L,p}$ grows by up to a factor $1+e$ as the
orbit circularises. Each orbit ends when $R_1$ first exceeds $R_{\rm L,p}$ (onset of Roche-lobe overflow at periastron,
dots) or at the end of the TP-AGB (detached, open squares; the label in the top panel gives the outcome per $\ft$);
$R_1$ and $M_1$ are shown up to the last of these. QV\,Gem fills its Roche lobe at $t=0$: the radius of its track at
the first thermal pulse (1.80\,au) exceeds the observed one (1.11\,au).}
\label{fig:tides_evol1}
\end{figure*}

\begin{figure*}
\centering
\includegraphics[width=\textwidth]{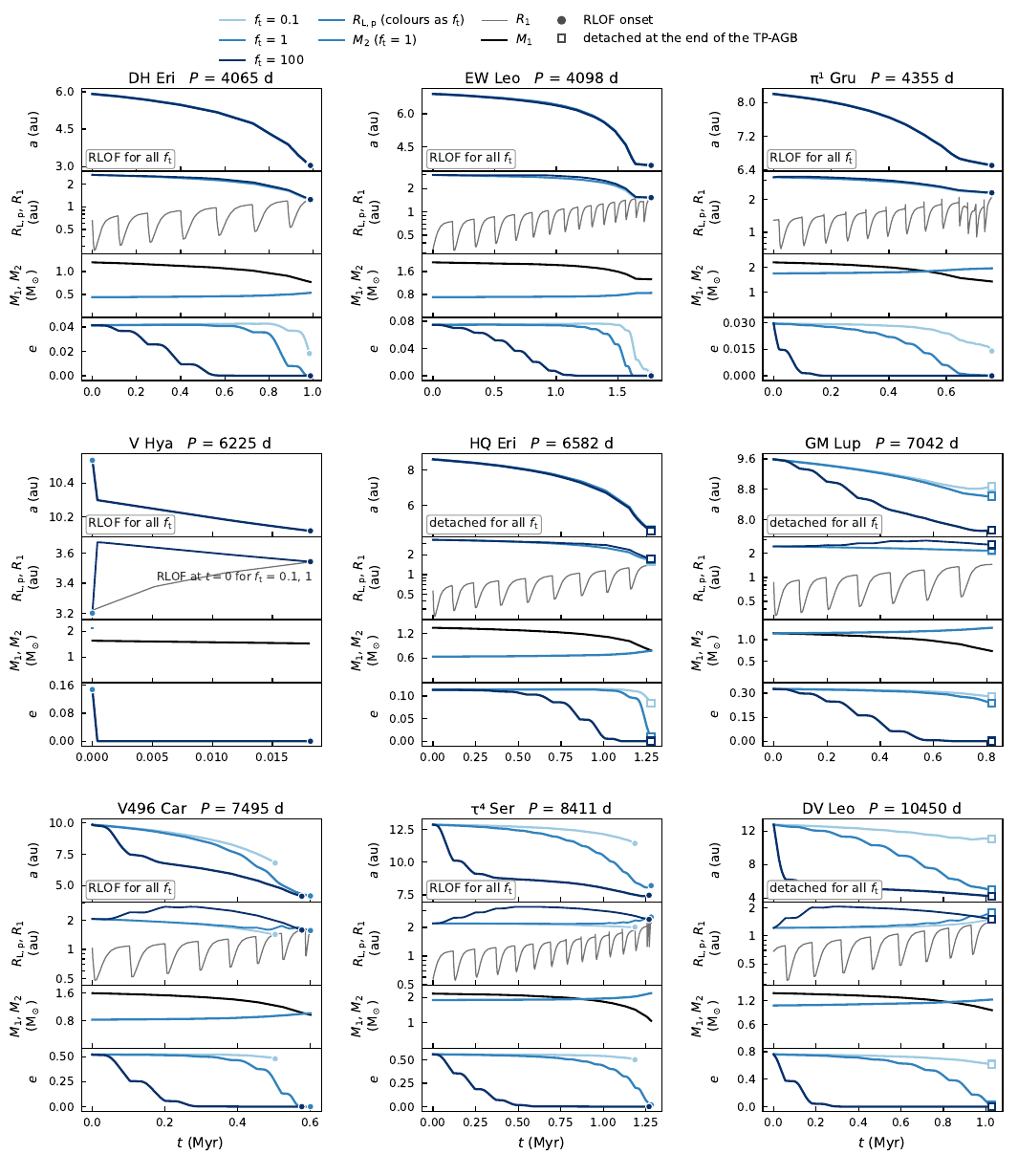}
\caption{As Fig.~\ref{fig:tides_evol1}, for the nine longest periods. V\,Hya fills its Roche lobe at $t=0$ for $\ft\le1$ (track radius 3.22\,au, observed 2.61\,au).}
\label{fig:tides_evol2}
\end{figure*}

\begin{figure*}
\centering
\includegraphics[width=\textwidth]{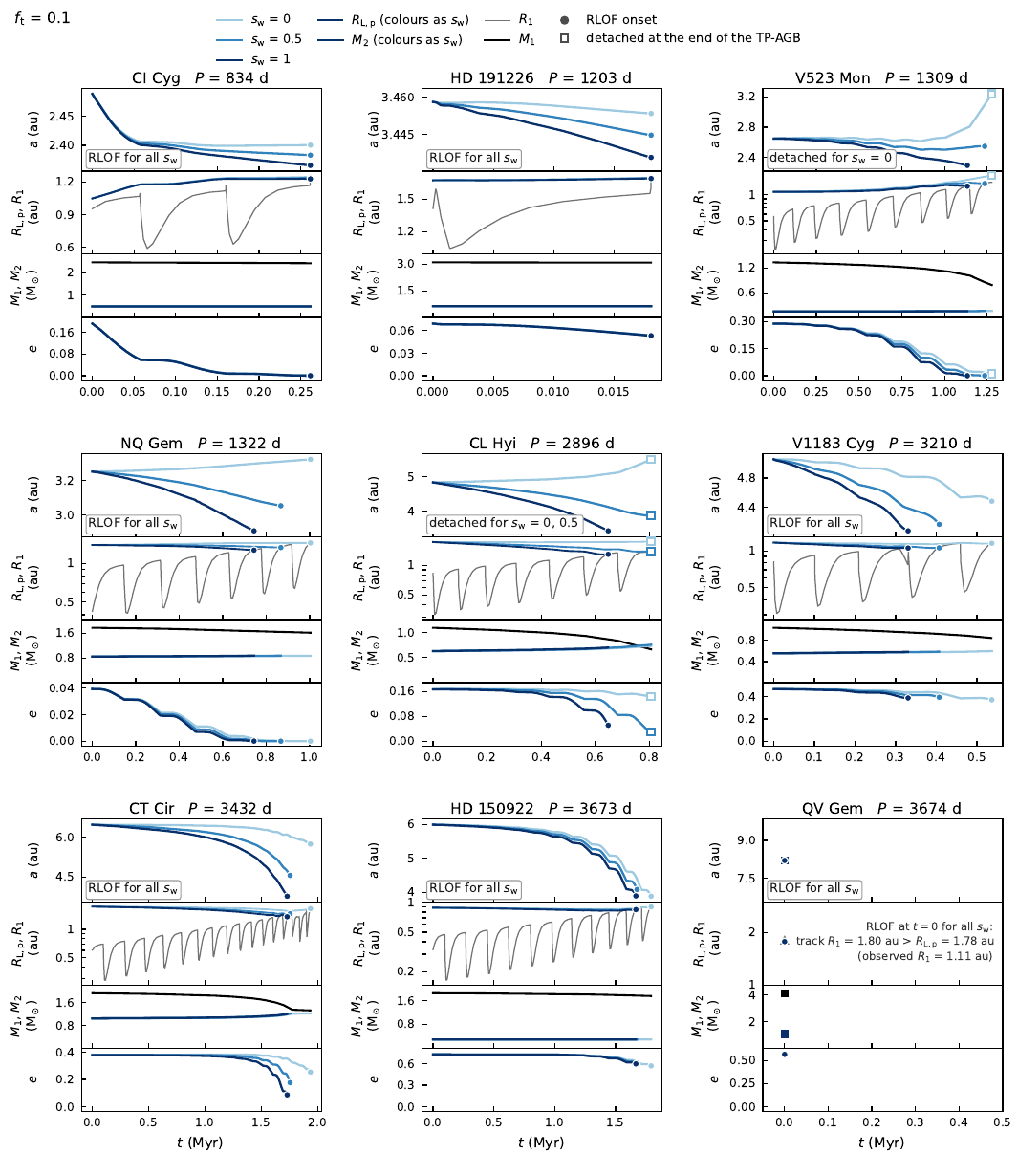}
\caption{As Fig.~\ref{fig:tides_evol1}, at $\ft=0.1$, for the strength of the wind--companion interaction $s_{\rm w}=0$
(Bondi--Hoyle--Lyttleton accretion with an otherwise isotropic wind), 0.5 and 1 (fits of \citealt{saladino2019a}; light
to dark blue); $M_2$ is shown for each $s_{\rm w}$. For $s_{\rm w}=0$ the orbits widen as the AGB star loses mass, for
$s_{\rm w}=1$ they shrink; the eccentricity hardly depends on $s_{\rm w}$, which mainly sets the final period and
whether and when the Roche lobe is filled (Table~\ref{tab:require}).}
\label{fig:tides_evol_sw1}
\end{figure*}

\begin{figure*}
\centering
\includegraphics[width=\textwidth]{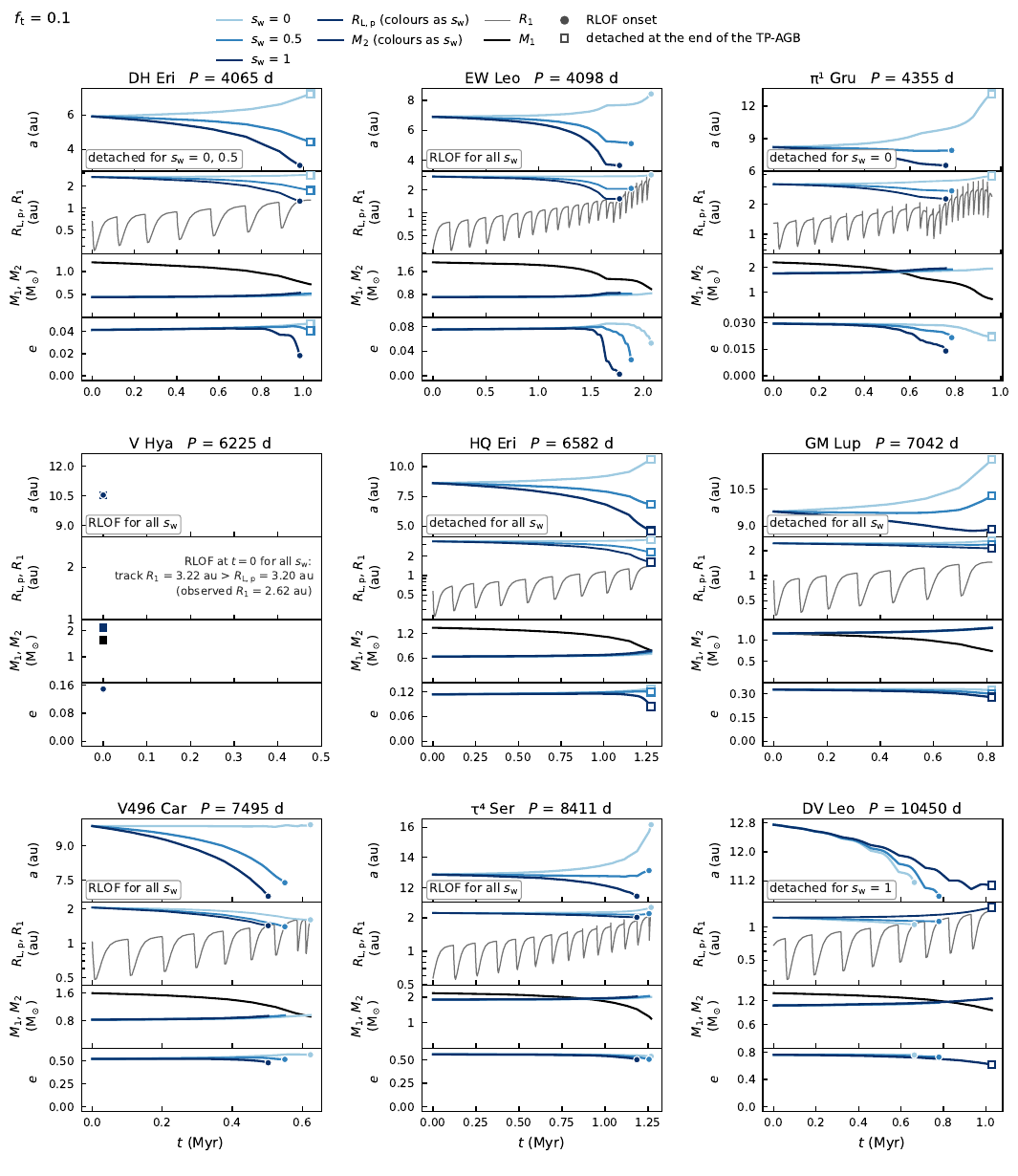}
\caption{As Fig.~\ref{fig:tides_evol_sw1}, for the nine longest periods.}
\label{fig:tides_evol_sw2}
\end{figure*}

\paragraph{At the onset of mass transfer.} When the AGB star fills its Roche lobe, $R_1/a\approx0.3$--0.55 for the
orbits that are circular by then and 0.2--0.3 for those still eccentric (QV\,Gem, V\,Hya and, for $\ft\lesssim0.3$,
V496\,Car and $\tau^4$\,Ser). The tidal $e$-folding time is then 1100--8300\,yr and 9400--170\,000\,yr, respectively
($\ft=0.3$--1), much longer than the thermal timescale of the remaining envelope, $GM_1M_{\rm env}/(R_1L)\approx2$--70\,yr,
which sets the time scale of stable mass transfer. Tides therefore cannot circularise an orbit during the mass
transfer itself: an orbit that is still eccentric when mass transfer starts largely keeps its eccentricity, which
periastron mass transfer can even increase \citep{sepinsky2007}. For the weak tides required by the descendants
($\ft\lesssim0.1$), the $e$-folding time of the orbits that are still eccentric at the onset is about three times
longer than for $\ft=0.3$, $\sim$1--5$\times10^5$\,yr. Even if the mass transfer were much slower, driven by the
expansion of the donor on its evolutionary time scale ($\gtrsim10^5$\,yr), the eccentricity would thus decrease by at
most a factor of a few.

\paragraph{Stability of the mass transfer.} Whether the mass transfer remains stable depends mainly on $M_1/M_2$ and
on the core-mass fraction of the donor. We used the critical mass ratio of condensed polytropes,
$q_{\rm crit}=0.362+[3(1-M_{\rm core}/M_1)]^{-1}$ \citep{hjellming1987}. Of the 15 systems that fill their Roche lobe,
five or six transfer mass stably: $\pi^1$\,Gru, V\,Hya, $\tau^4$\,Ser, CL\,Hyi, DH\,Eri and, for $\ft\approx1$,
V496\,Car ($M_1/M_2=0.5$--1.45, core-mass fractions 0.4--0.7). Four are marginal: CT\,Cir, V1183\,Cyg, EW\,Leo and
NQ\,Gem have $M_1/M_2=1.2$--1.9, slightly above $q_{\rm crit}\approx0.9$--1.3. They may be stable for the larger
critical ratios of detailed giant models \citep{ge2020,temmink2023}. The other five, CI\,Cyg, HD\,191226, V523\,Mon,
HD\,150922 and QV\,Gem ($M_1/M_2=3.9$--7), are unstable and enter a common envelope.

The outcome is thus set by the mass ratio rather than by the tides or the wind. Over the whole grid of
Table~\ref{tab:require}, 7--11 of the 14 long-period systems remain detached or transfer mass stably (9--12 including
the marginal cases). Their companions accrete a median of 0.09--0.14\,$\Msun$ before the onset of mass transfer. Most
of our long-period systems can therefore evolve, detached or through stable mass transfer, into systems like the Ba, CH
and extrinsic S stars. The systems with the lightest companions, including the three short-period systems CI\,Cyg,
HD\,191226 and V523\,Mon, are more likely progenitors of post-common-envelope binaries. The subsequent evolution,
including that with a circumbinary disc \citep{dermine2013,vos2015}, is not included in our orbital-evolution
models, which stop at the onset of Roche-lobe overflow at periastron.

\paragraph{Orbital period after stable mass transfer.} To estimate how stable mass transfer changes the orbits, we
followed the standard description of non-conservative mass transfer \citep{soberman1997,tauris2006}. For a circular
orbit, the orbital angular momentum is
\begin{equation}
J=\frac{M_1M_2}{M}\,a^2\Omega=\frac{M_1M_2}{M}\sqrt{GMa},
\label{eq:Jorb}
\end{equation}
with $M=M_1+M_2$ and $\Omega$ the orbital angular frequency. When the donor transfers a mass $dm$ ($dM_1=-dm$), a
fraction $\beta$ is lost from the vicinity of the accretor (isotropic re-emission), with the specific orbital angular
momentum of the accretor, $(M_1/M)^2a^2\Omega$, and a fraction $\delta$ is lost from the system with a specific angular
momentum $\gamma\,a^2\Omega$; the rest is accreted, $dM_2=(1-\beta-\delta)\,dm$. Thus
\begin{equation}
dJ=-\left[\beta\left(\frac{M_1}{M}\right)^2+\delta\,\gamma\right]a^2\Omega\,dm,
\label{eq:dJ}
\end{equation}
and $a$ follows from Eq.~(\ref{eq:Jorb}) as $a=J^2M/(GM_1^2M_2^2)$. For conservative transfer ($\beta=\delta=0$), $J$
is constant and $a\propto(M_1M_2)^{-2}$: the orbit shrinks while the donor is the more massive star and widens
afterwards. We took $\gamma=1.2$, the specific angular momentum of a Keplerian ring at $\gamma^2a=1.44a$, just outside the
outer Lagrange point, which lies at 1.2--1.3$a$ from the centre of mass for our mass ratios; material that leaves L$_2$
in corotation would carry $\gamma^2\approx1.44$ and shrink the orbit somewhat more. We integrated Eqs.~(\ref{eq:Jorb})
and (\ref{eq:dJ}) numerically, transferring the whole envelope that remains at the onset of Roche-lobe overflow
(model w, $\ft=0.1$; 0.2--0.9\,$\Msun$ for the stable and marginal systems) while the donor keeps its core, for
conservative transfer, for isotropic re-emission ($\beta=0.5$ and 1), and for $\delta=0.1$--0.5 with
$\beta=1-\delta$. This formalism assumes a circular orbit, whereas most of our systems start the mass transfer on
eccentric orbits. Mass transfer is then concentrated near periastron and changes both $a$ and $e$, and the
eccentricity can grow or decay, depending on the mass ratio, the accretion efficiency and the angular-momentum loss
\citep{sepinsky2007,parkosidis2026a,parkosidis2026b}. Mass loss through L$_2$ is moreover favoured in eccentric orbits
and tightens them \citep{parkosidis2026b}. The periods derived below therefore show how the outcome depends on the
fraction and specific angular momentum of the mass lost, rather than exact final periods.

Conservative transfer and isotropic re-emission widen the orbits, by factors of 1.0--3.5 for $M_1/M_2=1.2$--1.9 at the
onset, and of 3.8--6.5 for $\pi^1$\,Gru, V\,Hya and $\tau^4$\,Ser ($M_1/M_2\approx0.75$): the orbits shrink only while
the donor is the more massive star, and the donor becomes the less massive one after transferring only part of its
envelope. For the six systems that start mass transfer at 1100--2430\,d (NQ\,Gem, CL\,Hyi, DH\,Eri, EW\,Leo, CT\,Cir
and V1183\,Cyg), the periods become 1110--3610\,d for $\delta=0.1$, 580--2270\,d for $\delta=0.2$, 310--1430\,d for $\delta=0.3$, and 85--810\,d for
$\delta=0.5$. Shorter periods than at the onset of mass transfer thus require that 20--50\% of the transferred mass
leaves the system with a high specific angular momentum. 

With full binary-evolution models of Ba-star progenitors,
including wind Roche-lobe overflow and a circumbinary disc, \citet{krynski2025} found that Roche-lobe overflow starts on
eccentric orbits down to $\sim$3000\,d, and that non-conservative mass transfer shortens the period to $\sim$2000\,d if
at least half of the transferred mass leaves the system; below that, a common envelope appeared unavoidable. Our
estimate reaches shorter periods mainly because these six systems start the mass transfer at shorter periods.

\begin{table*}[tp]
\renewcommand{\thetable}{K.1}\renewcommand{\theHtable}{K.1}
\caption{Excerpt of the online tables: the first five rows of the table of all stars (sorted by Gaia DR4 source
identifier) and the first five of the 18 orbital solutions, for a selection of nine of its 33 columns and four of the
43 columns of the orbit table.}
\label{tab:online}
\centering\scriptsize
\setlength{\tabcolsep}{3.5pt}
\begin{tabular}{llcrrrrrccccc}
\toprule
Name & DR4 source\_id & Ch. & S/N$_{\rm PMa}$ & $\varpi_{\rm SS}$ & $\sigma_{\rm conv}$ & $\dBIC_{\rm orb}$ &
$\dBIC_{\rm ACC}$ & Model & $P_{\rm adopt}$ & $e_{\rm adopt}$ & $a_{\rm ph,adopt}$ & $M_{2,\rm dark}$\\
 & & & & [mas] & [mas] & & & & [d] & & [mas] & [$\Msun$]\\
\midrule
BR Lyn & 1003780143938148608 & M & 1.2 & 1.409 & 0.038 & 13 & 12 & SS & -- & -- & -- & -- \\
V UMa & 1016342029926802688 & M & 1.5 & 0.561 & 0.032 & 40 & 13 & SS & -- & -- & -- & -- \\
CG UMa & 1025792744683898496 & M & 1.1 & 4.285 & 0.050 & 31 & 12 & SS & -- & -- & -- & -- \\
CV Lyn & 1028483730672507264 & M & 1.1 & 2.414 & 0.060 & 32 & 1 & SS & -- & -- & -- & -- \\
TT UMa & 1039517497361063680 & M & 1.6 & 2.218 & 0.059 & 43 & 13 & SS & -- & -- & -- & -- \\
\multicolumn{13}{c}{\ldots} \\
$\tau^4$\,Ser & 1195189725172268288 & M & 18.5 & 4.385 & 1.775 & -319 & -13 & orb & 8411 & 0.56 & 27.61 & 1.90 \\
CI Cyg & 2047647756007944576 & M & 2.4 & 0.432 & 0.092 & -13 & 12 & orb & 834 & 0.19 & 0.17 & 0.49 \\
HD 191226 & 2059232451038168320 & S & 6.3 & 1.137 & 0.229 & -102 & 13 & orb & 1203 & 0.07 & 0.65 & 0.63 \\
V1183 Cyg & 2060894740811460096 & M & 11.2 & 1.388 & 0.445 & -126 & -59 & orb & 3210 & 0.47 & 2.39 & 0.56 \\
V523 Mon & 3050674352204055552 & M & 9.1 & 2.658 & 0.346 & -37 & 10 & orb & 1309 & 0.29 & 0.69 & 0.14 \\
\bottomrule
\end{tabular}
\tablefoot{Ch.: chemical type. S/N$_{\rm PMa}$: S/N of the PMa at the EDR3 epoch \citep{kervella2022}.
$\varpi_{\rm SS}$, $\sigma_{\rm conv}$: parallax and red-noise amplitude of the single-star fit. $\dBIC_{\rm orb}$,
$\dBIC_{\rm ACC}$: BIC difference of the orbital and acceleration models with respect to the single-star model
(negative values favour the more complex model). Model: preferred model (orb = orbit, SS = single star; other
values: companion, acceleration, jerk, VIMF; Sect.~\ref{sec:stats}). $P_{\rm adopt}$, $e_{\rm adopt}$, $a_{\rm ph,adopt}$: adopted orbital
solution (Table~\ref{tab:orbits}). $M_{2,\rm dark}$: companion mass for a dark companion. --: not applicable.}
\end{table*}

\section{Stars with a significant DR4 acceleration}
\label{app:acc}
Table~\ref{tab:acc} lists the 11 stars with a significant acceleration in DR4 ($\dBIC_{\rm ACC}<-10$) but without a
significant orbit (Sect.~\ref{sec:stats}). For a dark companion, the acceleration of the photocentre is that of the
AGB star, $GM_2/r^2$, of which the fit measures the projection on the sky. The projected acceleration $g$ thus bounds
the present separation, $r\le2\pi\,(M_2\,\varpi/g)^{1/2}$\,au, with $M_2$ in $\Msun$, $\varpi$ in mas and $g$ in
mas\,yr$^{-2}$. For $M_2=1\,\Msun$, the companions are within 6--25\,au of the AGB star.

\begin{table}[!t]
\caption{Stars with a significant DR4 acceleration and without a significant orbit.}
\label{tab:acc}
\centering
\small
\setlength{\tabcolsep}{2.5pt}
\begin{tabular}{lrrrrrr}
\hline\hline
Star & PMa & $g_{\alpha*}$ & $g_\delta$ & $g/\sigma_g$ & $\dBIC_{\rm ACC}$ & $r_{\rm max}$\\
 & S/N & \multicolumn{2}{c}{($\mu$as\,yr$^{-2}$)} & & & (au)\\
\hline
CT\,Dra & 19.8 & $138\pm14$ & $-65\pm14$ & 10.9 & $-28$ & 17 \\
EK\,Boo & 7.2 & $-284\pm49$ & $44\pm44$ & 5.9 & $-14$ & 25 \\
MSB\,65 & 6.1 & $109\pm10$ & $-51\pm12$ & 12.1 & $-22$ & 11 \\
T\,Dra & 3.5 & $587\pm404$ & $-1133\pm393$ & 3.2 & $-54$ & 6 \\
UY\,Leo & 13.8 & $8\pm17$ & $112\pm14$ & 8.0 & $-13$ & 22 \\
V962\,Her & 30.2 & $118\pm11$ & $24\pm12$ & 10.9 & $-24$ & 25 \\
W\,Cyg & 4.5 & $577\pm82$ & $1030\pm94$ & 12.9 & $-31$ & 14 \\
WX\,Hor & 18.4 & $-220\pm31$ & $265\pm32$ & 10.9 & $-23$ & 17 \\
Y\,Gem & 7.6 & $451\pm38$ & $76\pm29$ & 12.1 & $-35$ & 11 \\
Y\,Tau & 3.8 & $-219\pm36$ & $46\pm30$ & 6.3 & $-12$ & 16 \\
\hline
CI\,Hyi & 1.9 & $-61\pm15$ & $123\pm15$ & 9.0 & $-23$ & 21 \\
\hline
\end{tabular}
\tablefoot{Upper block: PMa binary candidates (PMa S/N\,$\ge3$); lower block: star without a PMa signal. $g_{\alpha*}$,
$g_\delta$: acceleration components of the acceleration model (DR4 alone, with red noise), defined by the term
$\frac12\vec g\,t^2$; $\dBIC_{\rm ACC}$ with respect to the
single-star model fitted to DR4 alone; $r_{\rm max}$: upper limit on the present separation for $M_2=1\,\Msun$
(scales as $M_2^{1/2}$), with the parallax of the acceleration model. MSB\,65: companion signal with undetermined period in the joint DR4 + IAD fit
(Sect.~\ref{sec:orbits}). T\,Dra: the acceleration model is strongly preferred ($\dBIC_{\rm ACC}=-54$), but the acceleration and the parallax
($\varpi=1.0\pm0.4$\,mas) are poorly determined, and an orbit within the DR4 window ($\dBIC_{\rm DR4}=-25$) did not
converge, such that $r_{\rm max}$ is uncertain. Y\,Gem also prefers the VIMF model over the single-star model
($\dBIC_{\rm VIMF}=-12$; Sect.~\ref{sec:search}), but the acceleration model by a further 24.}
\end{table}

\section{Online table}
\label{app:online}
The fit outcome is provided as two online tables (CSV and FITS), together with a ReadMe file that defines every column.
Table~\ref{tab:online} shows an excerpt. The first table has one row for each of the 635 stars of the statistical
sample and 33 columns: (i) identifiers and sample information (Gaia DR4 and DR3 source identifiers, SIMBAD name,
spectral and chemical type, PMa S/N and PMa-binary-candidate flag, $G$ magnitude); (ii) the single-star fit (parallax,
proper motion, white jitter, and the amplitude $\sigma_{\rm conv}$ and time scale $\tau_{\rm conv}$ of the red noise);
(iii) the model comparison ($\dBIC$ of the orbital solution, split into its DR4 and Hipparcos parts, and of the
acceleration, jerk, VIMF and VIML models, the latter four with respect to the single-star model fitted to DR4 alone)
and the preferred model of Sect.~\ref{sec:stats} (orbit, companion with undetermined period, acceleration, jerk, VIMF,
VIML or single star); and (iv) the stellar parameters. The second table gives, for the 18 orbital solutions (43
columns), the class of the period posterior, the probability of the adopted mode, the other period modes with their
eccentricity and probability and a warning column (\texttt{alias\_note}; see also the note to Table~\ref{tab:orbits}),
the adopted orbital elements with their uncertainties (asymmetric for $\Porb$ and $e$), the 5th percentile of $e$,
$P(e<0.05)$, the white jitter and the red noise of the orbital fit, the evidence of the nested-sampling run, the
Hipparcos jitter, the outcome of the injection tests made
with the PMa formulation, the dark-companion mass and the Roche-lobe filling factor at periastron, and the
comparison with the Gaia RVS epoch velocities of Appendix~\ref{app:rvs} (velocity amplitude, predicted
semi-amplitude, and the choice between $(\omega,\Omega)$ and $(\omega+180^\circ,\Omega+180^\circ)$ that follows
from the sign of the velocity amplitude). The adopted $\Omega$ is given modulo $180^\circ$, together with the $\omega$
that belongs to it. The orbital elements, here and in Table~\ref{tab:orbits}, follow the convention of visual
binaries, as in the Gaia NSS catalogues: $\Omega$ is the position angle of the node, measured from north through
east; $i<90^\circ$ means that the position angle of the photocentre increases with time (counter-clockwise motion on
the sky, with north up and east to the left), $i>90^\circ$ that it decreases; $\omega$ is the argument of periastron
of the photocentre orbit. The orbital elements
of the screening fit of the other stars are not given: for most of them the orbit is not significant and $e$ lies at
the upper bound of 0.95. For the 18 orbital solutions, the $\dBIC$ values in the first table refer to the joint DR4 +
IAD fit; for all other stars, to the DR4 + PMa screening fit.

\section{Gaia DR4 RVS epoch velocities}
\label{app:rvs}
The valid RVS epoch velocities of the DR4 archive (\texttt{EPOCH\_PARAMETERS\_RVS\_SINGLE}; barycentric times and
velocities) were compared with the astrometric orbits without being used in the fits. For 400 samples of the joint
DR4 + Hipparcos posterior within the adopted mode, $\Porb$, $e$, $\omega$ and the time of periastron were fixed, and
the velocities were fitted with $v=\gamma+A\,[\cos(\nu+\omega)+e\cos\omega]$, where $\nu$ is the true anomaly; the
systemic velocity $\gamma$ and the amplitude $A$ are linear parameters, and a velocity jitter, added in quadrature to
the RVS errors, was optimised. $A>0$ means that the radial-velocity star moves with the photocentre. Each sample also
gives the semi-amplitude predicted for a dark companion, $K_1=2\pi a_1\sin i/(\Porb\sqrt{1-e^2})$ with
$a_1=a_{\rm ph}/\varpi$, from its own photocentre semi-major axis, inclination and parallax. Table~\ref{tab:rvs} lists
the medians and the 16--84\% ranges, which include the fit errors and the spread of the orbits. Since the sign of $A$
fixes the direction of motion along the line of sight, it also selects one of the two astrometric orientations
$(\omega,\Omega)$ and $(\omega+180^\circ,\Omega+180^\circ)$; the table gives the selected pair (for $\omega$, of
the photocentre orbit), so that $\Omega$ is either the value of Table~\ref{tab:orbits} or that value plus $180^\circ$. For all systems except EW\,Leo, at least 97\% of the samples
have the same sign of $A$. For EW\,Leo the velocities cover only 0.46 of the adopted period, and the orbital signal is
comparable to the velocity jitter ($\Delta\ln L=7$, the smallest gain in Table~\ref{tab:rvs}). Repeating the comparison
for each of its four period modes gives $|A|/K_{1,\rm pred}=0.21$, 0.37, 0.52 and 0.75 (16--84\%: 0.55--0.93) for the
modes at 2224, 2872, 4098 and 7512\,d; only the least probable mode (3\% of the posterior) comes close to the
prediction. A luminous companion would raise $|A|/K_{1,\rm pred}$ rather than lower it. A joint fit of the astrometry
and the velocities is left to a forthcoming paper (Sect.~\ref{sec:lit}).

\begin{table*}[tp]
\caption{Gaia DR4 RVS epoch velocities compared with the astrometric orbits (Appendix~\ref{app:rvs}). The
velocities are not used in the orbital fits of Table~\ref{tab:orbits}.}
\label{tab:rvs}
\centering\small
\begin{tabular}{lrrrrcccrrrr}
\hline\hline
Star & $\Porb$ & $N_{\rm RV}$ & $\Delta t/\Porb$ & $\sigma_{\rm jit}$ & $|A|$ & $K_{1,\rm pred}$ & $|A|/K_{1,\rm pred}$ &
Diff. & $\Delta\ln L$ & $\omega$ & $\Omega$\\
 & [d] & & & [km\,s$^{-1}$] & [km\,s$^{-1}$] & [km\,s$^{-1}$] & & [$\sigma$] & & [deg] & [deg]\\
\hline
CI\,Cyg & 834 & 29 & 2.24 & 1.68 & $6.98\pm0.51$ & $5.54\pm0.60$ & $1.27^{+0.18}_{-0.17}$ & +1.8 & 34 & 141 & 272 \\
HD\,191226 & 1203 & 61 & 1.58 & 0.48 & $5.17\pm0.12$ & $4.90\pm0.13$ & $1.05^{+0.03}_{-0.04}$ & +1.5 & 114 & 202 & 172 \\
V523\,Mon & 1309 & 36 & 1.33 & 0.41 & $1.30\pm0.18$ & $1.40\pm0.32$ & $0.93^{+0.29}_{-0.19}$ & -0.3 & 24 & 298 & 129 \\
NQ\,Gem & 1322 & 59 & 1.44 & 0.12 & $6.02\pm0.24$ & $6.23\pm0.38$ & $0.97^{+0.07}_{-0.06}$ & -0.5 & 80 & 204 & 154 \\
CL\,Hyi & 2896 & 20 & 0.64 & 0.95 & $6.88\pm0.47$ & $6.43\pm0.29$ & $1.07^{+0.06}_{-0.05}$ & +0.8 & 29 & 259 & 208 \\
V1183\,Cyg & 3210 & 48 & 0.58 & 0.93 & $6.15\pm0.27$ & $6.37\pm0.18$ & $0.96^{+0.06}_{-0.05}$ & -0.7 & 60 & 264 & 70 \\
CT\,Cir & 3432 & 45 & 0.53 & 0.53 & $7.59\pm0.16$ & $7.38\pm0.15$ & $1.03^{+0.03}_{-0.04}$ & +1.0 & 102 & 318 & 126 \\
HD\,150922 & 3673 & 41 & 0.50 & 0.45 & $3.21\pm0.23$ & $3.52\pm0.36$ & $0.90^{+0.08}_{-0.08}$ & -0.7 & 49 & 253 & 281 \\
QV\,Gem & 3674 & 23 & 0.49 & 1.15 & $3.98\pm0.43$ & $3.97\pm0.32$ & $1.01^{+0.14}_{-0.14}$ & +0.0 & 18 & 124 & 199 \\
DH\,Eri & 4065 & 65 & 0.48 & 0.66 & $3.66\pm0.27$ & $3.89\pm0.21$ & $0.94^{+0.04}_{-0.05}$ & -0.7 & 75 & 47 & 250 \\
EW\,Leo & 4098 & 34 & 0.46 & 1.24 & $2.49\pm0.78$ & $4.86\pm0.53$ & $0.52^{+0.14}_{-0.14}$ & -2.5 & 7 & -- & -- \\
HQ\,Eri & 6582 & 57 & 0.29 & 0.74 & $4.95\pm0.36$ & $4.49\pm0.15$ & $1.10^{+0.07}_{-0.07}$ & +1.2 & 74 & 73 & 210 \\
V496\,Car & 7495 & 41 & 0.26 & 0.94 & $4.74\pm0.26$ & $5.08\pm0.24$ & $0.93^{+0.09}_{-0.07}$ & -1.0 & 53 & 253 & 191 \\
DV\,Leo & 10450 & 37 & 0.18 & 1.50 & $2.90\pm0.55$ & $3.77\pm0.75$ & $0.78^{+0.25}_{-0.17}$ & -0.9 & 18 & 321 & 46 \\
\hline
\end{tabular}
\tablefoot{$N_{\rm RV}$: number of valid RVS epochs. $\Delta t/\Porb$: time span of the velocities in units of the
period. $\sigma_{\rm jit}$: velocity jitter. $|A|$: velocity amplitude. $K_{1,\rm pred}$: semi-amplitude predicted from
the astrometric orbit and the parallax for a dark companion. Diff.: $(|A|-K_{1,\rm pred})$ in units of the combined
uncertainty. $\Delta\ln L$: likelihood gain with respect to a constant velocity. $\omega$, $\Omega$: argument of periastron of the photocentre orbit and position angle of the ascending node
of the pair $(\omega,\Omega)$ or $(\omega+180^\circ,\Omega+180^\circ)$ selected by the sign of $A$ (circular means);
$\Omega$ is thus the value of Table~\ref{tab:orbits} or that value plus $180^\circ$. --: sign of $A$ ambiguous (EW\,Leo).}
\end{table*}

\end{appendix}
\end{document}